\documentclass[12pt,a4paper]{article}
\usepackage{jheppub,subfigure,graphicx,amsmath,amsfonts,amssymb}
\usepackage{bbold}
\usepackage{multirow}
\usepackage[bottom]{footmisc}
\usepackage{graphicx,booktabs,array,float}
\usepackage{xcolor}
\usepackage{fmtcount}
\usepackage{caption}
\usepackage{placeins}
\usepackage{mathrsfs}
\usepackage{tikz}
\usetikzlibrary{arrows.meta,calc,positioning}
\usepackage[utf8]{inputenc}
\DeclareMathOperator{\sgn}{sgn}
\newcommand{\cT}{\mathcal{T}}
\newcommand{\cP}{\mathcal{P}}  
\title{\Large Holographic Weyl semimetals with broken time reversal or inversion}
\author[a]{Jeong-Won Seo,}
\author[b]{Sang-Jin Sin}
\emailAdd{1113dino@naver.com}
\emailAdd{sjsin@hanyang.ac.kr}
\affiliation[a]{The Research Institute for Natural Sciences, Hanyang University, Seoul 04763, Korea}
\affiliation[b]{Department of Physics, Hanyang University, Seoul 04763, Korea}
\abstract{We implement time reversal ($\cT$) and spatial inversion ($\cP$)
in a two-flavor fermion action on $\mathrm{AdS}_5$ to construct two
holographic probe models of Weyl semimetals. In the $\cT$-breaking model,
inversion relates two nodes of opposite chirality. In the $\cP$-breaking
model, a quadratic derivative coupling selects four Weyl nodes from
a nodal ring generated by a two-form source. Time reversal pairs nodes
of equal chirality. A constant scalar mixing moves the nodes along the
ring and drives pairwise annihilation.
The exact zero-temperature Green functions have continuum thresholds
in place of simple quasiparticle poles, yet each isolated Weyl node
carries a nonzero charge. This charge equals both the Green-function
winding number and the occupied Chern number of the topological
Hamiltonian.
The specific strict type-I tilts constructed here shift the thresholds
while preserving the occupied projector and Berry curvature.}
\subheader{\today}
\arxivnumber{}
\begin{document}
\maketitle

\section{Introduction}

In band theory, Weyl nodes are isolated crossings of two bands in three-dimensional
momentum space. Near a simple node, the energy splitting grows linearly
in every direction. The quantized Berry flux
through a small surface enclosing the node protects the crossing
against weak perturbations and underlies Fermi-arc surface states~\cite{wan2011topological,armitage2018weyl}.
Weyl semimetals provide a simple setting for studying how discrete
symmetries constrain band topology. Spatial inversion and time reversal
both map $\mathbf k$ to $-\mathbf k$, yet inversion pairs nodes of
opposite chirality and time reversal pairs nodes of equal chirality~\cite{vafek2014dirac,armitage2018weyl}.
For simple Weyl nodes at generic momenta, zero net chirality in a
periodic Brillouin zone permits a single inversion-related pair but
requires at least two pairs if time reversal is preserved~\cite{murakami2007phase,halasz2012time}.
Early proposals for magnetic Weyl semimetals included pyrochlore
iridates and topological-insulator multilayers~\cite{wan2011topological,burkov2011weyl}.
The noncentrosymmetric Weyl semimetal TaAs preserves time
reversal~\cite{weng2015weyl,xu2015discovery,lv2015experimental}.

Interactions can obscure band crossings. Raising the quadratic
denominator of a Weyl Green function to a noninteger power can turn
a simple pole into a branch point without changing the local
topological charge~\cite{volovik2013vacuum}. The Berry charge
may likewise survive the marginal destruction of quasiparticles by Coulomb
interactions~\cite{PhysRevLett.113.136402}. Green-function winding and
the topological Hamiltonian provide two ways to characterize topology
in interacting systems~\cite{volovik2007quantum,gurarie2011green,wang2012simplified}.
Can a single holographic prescription recover the charge of each
node in an inversion-related pair and a time-reversed quartet
when the spectrum has no simple quasiparticle poles?

Gauge/gravity duality gives a gravitational description of strongly
coupled quantum theories~\cite{maldacena1998large,gubser1998gauge,witten1998anti}.
Landsteiner and Liu used an axial gauge field and a Chern--Simons
coupling to calculate the anomalous Hall conductivity of a holographic
Weyl semimetal~\cite{landsteiner2016holographic}. Including backreaction,
Landsteiner, Liu and Sun found a zero-temperature transition at which this
conductivity vanishes~\cite{landsteiner2016weyl}. To resolve individual
nodes, one can compute the momentum-dependent boundary Green function
by solving the bulk Dirac equation~\cite{iqbal2009real,liu2011nonfermi}.

A Weyl node can retain its topological charge as the spectral
peaks broaden~\cite{song2019stability}. Liu and Sun used the topological Hamiltonian
to compute the Berry flux through a small sphere around each Weyl
node~\cite{liu2018invariants}. For a massless probe in pure AdS, embedding a tight-binding
Hamiltonian in the bulk Dirac equation yields a boundary Green function
with square-root branch points~\cite{Yuk:2024Lattice}. Analytic expressions for the Green
functions have also been derived separately for vector and two-form
sources~\cite{sukrakarn2024meanfield}. Both Weyl and $\mathbb Z_2$ charges have been computed~\cite{chen2025invariant}
in a holographic model in which spatial sources for the chiral and
$\mathbb Z_2$ currents break time reversal~\cite{ji2021weylz2}.
These models leave open how to realize a time-reversal-invariant
Weyl quartet and an inversion-related pair with a common UV
source--response pairing.

We embed inversion and time reversal in a two-flavor bulk Dirac theory
and realize the two symmetry patterns through distinct couplings.
To break time reversal, we combine
a flavor-diagonal axial coupling with a scalar Yukawa interaction
that mixes the two flavors. The axial source $B_x\,dx$ separates the
inversion-related pair when $|B_x|>|M|$, where $M$ is the mixing mass.
To break inversion, we introduce an inversion-odd tensor coupling to a
spatial two-form of amplitude $B_{xy}\ne0$. In the absence of mixing,
this coupling produces a nodal ring.
For $M_{xy}\ne0$ and vanishing constant mass $m_0$, the mixing term
$M_{xy}k_xk_y$ gaps the ring except at four Weyl nodes.

For a massless probe and prescribed bulk-field profiles, we obtain the
full $4\times4$ Green matrix at zero temperature and finite mixing.
The node charges cannot be inferred from the total spectral density
alone. In the untilted quartet at $m_0=0$, reversing the sign of
$M_{xy}$ leaves the node positions, continuum thresholds and total
spectral density unchanged but reverses all four charges and the
difference between the two spin-resolved spectral densities.

In the untilted models, each isolated Weyl node carries a nonzero
charge despite the absence of simple quasiparticle poles.
With the specified UV normalization, the winding of the full Euclidean
Green matrix around each node equals the occupied Chern number of the
topological Hamiltonian.
We also construct tilts with opposite velocities at partner nodes,
as required by the surviving symmetry. In the strict type-I regime
these tilts shift the continuum thresholds while preserving both
invariants and, away from the nodes, the occupied projector and
Berry curvature.

\section{Weyl models in 3+1 dimensions}

We construct continuum models for an inversion-related Weyl pair
and a time-reversed quartet, starting from a common Dirac Hamiltonian.

\subsection{Spinor and matrix conventions}
\label{subsec:weyl-system-new}
\label{subsec:hamiltonian-construction}

We describe both symmetry-breaking mechanisms in the continuum basis
\begin{equation}
\psi(\mathbf k)=
\bigl(\psi_{1\uparrow},\psi_{1\downarrow},
\psi_{2\uparrow},\psi_{2\downarrow}\bigr)^{\mathsf T}.
\label{eq:pseudospin4-spinor-new}
\end{equation}
Flavors $1$ and $2$ form a pseudospin doublet that can represent
orbital or sublattice degrees of freedom in a low-energy four-band model.
The Pauli matrices $\rho_i$ act on pseudospin and $\sigma_i$ on physical
spin, with $\rho_0$ and $\sigma_0$ the respective identity matrices. We use a real pseudospin basis, measure velocities in units of
the reference Fermi velocity and set $\hbar=v=1$. The coefficients in the Pauli expansion are real.

\subsection{Discrete symmetries}
\label{subsec:boundary-sym-new}

Time reversal is an antiunitary transformation that reverses momentum
and physical spin. With $K$ denoting complex conjugation, the time-reversal operator is
\begin{equation}
\cT=U_TK,
\qquad U_T=\rho_0\otimes i\sigma_y,\qquad \cT^2=-1 .
\end{equation}
Time-reversal invariance requires the Hamiltonian to satisfy
\begin{equation}
  U_TH^*(\mathbf k)U_T^\dagger=H(-\mathbf k).
\label{eq:Theta-def-new}
\end{equation}

The action of inversion on an orbital or sublattice doublet depends on
its spatial embedding and intrinsic orbital parities
\cite{fuchs2021orbital}.

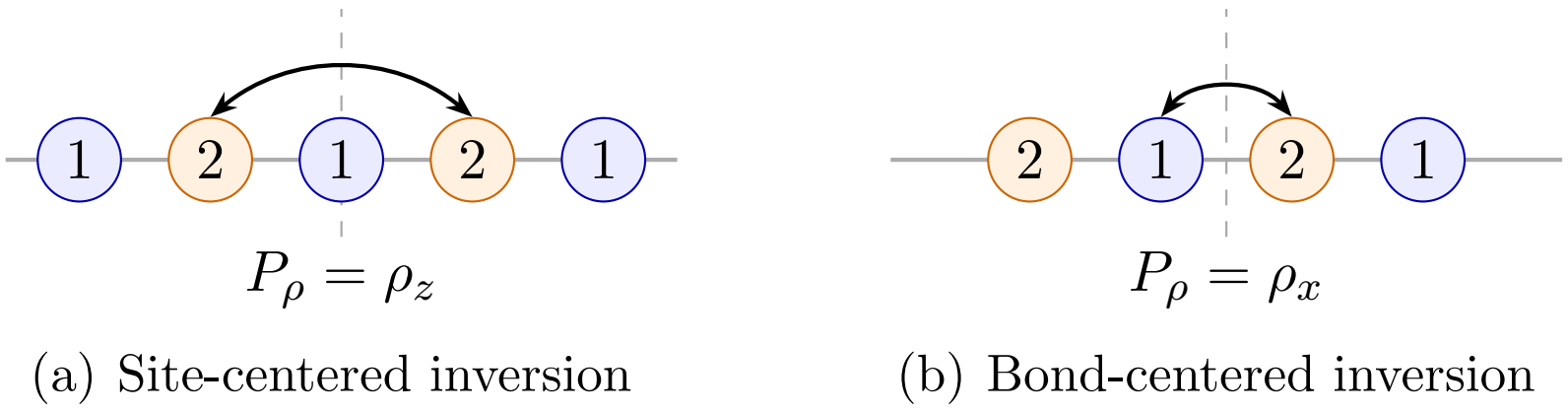
\begin{figure}[htbp]
	\centering
	\subfigure[Site-centered inversion]{
		\begin{tikzpicture}[scale=1.1,every node/.style={font=\small},
			orb1/.style={circle,draw=blue!65!black,fill=blue!8,minimum size=5.6mm,inner sep=0pt},
			orb2/.style={circle,draw=orange!80!black,fill=orange!12,minimum size=5.6mm,inner sep=0pt}]
			\path[use as bounding box] (-2.15,-.90) rectangle (2.15,1.05);
			\draw[gray!65,thick] (-2.05,0)--(2.05,0);
			\draw[dashed,gray!70] (0,-.47)--(0,.92);
			\node[orb1] at (-1.6,0) {$1$};
			\node[orb2] (left2) at (-.8,0) {$2$};
			\node[orb1] at (0,0) {$1$};
			\node[orb2] (right2) at (.8,0) {$2$};
			\node[orb1] at (1.6,0) {$1$};
			\draw[{Stealth[length=1.8mm]}-{Stealth[length=1.8mm]},thick]
			(left2.north) to[bend left=40] (right2.north);
			\node at (0,-.73) {$P_\rho=\rho_z$};
	\end{tikzpicture}}
	\hspace{.8cm}
	\subfigure[Bond-centered inversion]{
		\begin{tikzpicture}[scale=1.1,every node/.style={font=\small},
			orb1/.style={circle,draw=blue!65!black,fill=blue!8,minimum size=5.6mm,inner sep=0pt},
			orb2/.style={circle,draw=orange!80!black,fill=orange!12,minimum size=5.6mm,inner sep=0pt}]
			\path[use as bounding box] (-2.15,-.90) rectangle (2.15,1.05);
			\draw[gray!65,thick] (-2.05,0)--(2.05,0);
			\draw[dashed,gray!70] (0,-.47)--(0,.92);
			\node[orb2] at (-1.2,0) {$2$};
			\node[orb1] (left1) at (-.4,0) {$1$};
			\node[orb2] (right2) at (.4,0) {$2$};
			\node[orb1] at (1.2,0) {$1$};
			\draw[{Stealth[length=1.8mm]}-{Stealth[length=1.8mm]},thick]
			(left1.north) to[bend left=50] (right2.north);
			\node at (0,-.73) {$P_\rho=\rho_x$};
	\end{tikzpicture}}
	\caption{Inversion of sublattices~$1$ and~$2$. Dashed lines mark the
		inversion centers. Arrows show only the spatial mappings.}
	\label{fig:inversion-basis-choice}
\end{figure}
In Fig.~\ref{fig:inversion-basis-choice}(a), site-centered inversion maps
each sublattice to itself.
Assigning intrinsic parities $+1$ and $-1$ to sublattices $1$ and $2$,
respectively, gives
$P_\rho=\rho_z$. These signs do not follow from the center position
alone. Bond-centered inversion exchanges sublattices~$1$ and~$2$.
We adopt this representation, $P_\rho=\rho_x$.
Inversion leaves physical spin unchanged because spin is an axial vector.
The inversion operator and the corresponding condition on the Hamiltonian are
\begin{equation}
\cP=P_\rho\otimes\sigma_0=\rho_x\otimes\sigma_0,
\qquad \cP^2=1,
\qquad \cP H(\mathbf k)\cP^{-1}=H(-\mathbf k).
\label{eq:Pi-def-new}
\end{equation}
In momentum space, both transformations reverse the argument of the wavefunction:
\begin{equation*}
(\cT\psi)(\mathbf k)=U_T\psi^*(-\mathbf k),
\qquad
(\cP\psi)(\mathbf k)=(P_\rho\otimes\sigma_0)\psi(-\mathbf k).
\end{equation*}

If both symmetries hold, their antiunitary product $\cP\cT$ leaves
$\mathbf k$ fixed. Since $P_\rho$ is real and $U_T$ acts only on spin,
$\cP$ commutes with $\cT$, giving $(\cP\cT)^2=\cP^2\cT^2=-1$.
By Kramers' theorem, every state has an orthogonal partner at the
same energy and momentum. This degeneracy rules out a simple Weyl
node but allows two Kramers pairs to meet at a fourfold Dirac node.
A Weyl phase therefore requires breaking at least one of these symmetries~\cite{armitage2018weyl}.

If one symmetry survives, its action on the Berry flux fixes the
relative chiralities of partner nodes. For a nondegenerate band
with normalized eigenstate $|u_n(\mathbf k)\rangle$, the Berry
connection and curvature are
\begin{equation}
\mathbf A_n(\mathbf k)=-i\langle u_n(\mathbf k)|
\boldsymbol\nabla_{\mathbf k}u_n(\mathbf k)\rangle,
\qquad
\boldsymbol\Omega_n(\mathbf k)=
\boldsymbol\nabla_{\mathbf k}\times\mathbf A_n(\mathbf k).
\label{eq:band-berry-definition}
\end{equation}
The curvatures of symmetry-related nondegenerate bands obey
\begin{equation}
\cT:\ \boldsymbol\Omega(-\mathbf k)=-\boldsymbol\Omega(\mathbf k),
\qquad
\cP:\ \boldsymbol\Omega(-\mathbf k)=\boldsymbol\Omega(\mathbf k).
\label{eq:berry-TP-new}
\end{equation}
Since $\mathbf k\mapsto-\mathbf k$ reverses the outward normal to
an enclosing sphere, a node of chirality $\chi$ transforms as
\begin{equation}
\cP:\;(\mathbf k,\chi)\mapsto(-\mathbf k,-\chi),
\qquad
\cT:\;(\mathbf k,\chi)\mapsto(-\mathbf k,\chi).
\label{eq:weyl-node-TP-map-new}
\end{equation}
The total chirality in a periodic Brillouin zone vanishes~\cite{armitage2018weyl}.
For simple nodes at generic momenta ($\mathbf k\ne-\mathbf k$ modulo a
reciprocal lattice vector), the chiralities of an inversion-related
pair cancel. A time-reversed pair carries $2\chi$ and thus requires
another pair of opposite chirality. Our continuum models realize
the minimal pair and quartet.

\subsection{Symmetry-breaking Weyl phases}
\label{subsec:phases-new}

\subsubsection*{Dirac Hamiltonian}

The two models share a four-band Dirac Hamiltonian that preserves both symmetries:
\begin{equation}
\begin{aligned}
H_D(\mathbf k)
&=\rho_z\otimes(\boldsymbol\sigma\cdot\mathbf k)+m\rho_x\otimes\sigma_0\\
&=\begin{pmatrix}
\boldsymbol\sigma\cdot\mathbf k&m\sigma_0\\
m\sigma_0&-\boldsymbol\sigma\cdot\mathbf k
\end{pmatrix}.
\end{aligned}
\label{eq:dirac-parent-pauli-new}
\end{equation}
The diagonal blocks for flavors $1$ and $2$ act on physical spin and describe
Weyl fermions of opposite chirality. The mass term couples the blocks,
giving the spectrum
\begin{equation}
E_D(\mathbf k)=\pm\sqrt{|\mathbf k|^2+m^2},
\label{eq:dirac-parent-spectrum-new}
\end{equation}
with twofold degeneracy for each branch. At $m=0$, the four bands meet at a Dirac node.
A nonzero constant mass $m$ opens a gap of $2|m|$ at $\mathbf k=0$.

To describe the two-band blocks that arise in the symmetry-breaking
models below, we consider a general traceless Hermitian $2\times2$
Hamiltonian. In a chosen basis, its matrix representation and
eigenvalues are
\begin{equation}
h(\mathbf k)=
\begin{pmatrix}
d_z&d_x-id_y\\d_x+id_y&-d_z
\end{pmatrix},
\qquad E_\pm(\mathbf k)=\pm|\mathbf d(\mathbf k)|.
\label{eq:two-band-coefficient-spectrum}
\end{equation}
Here, $d_x,d_y,d_z$ are real coefficients, and $x,y,z$ label the
Pauli matrices in the chosen basis.

\subsubsection*{T-breaking Weyl phase}

Magnetic order can break time-reversal symmetry while preserving
inversion, allowing a pair of Weyl nodes with opposite chiralities
to emerge~\cite{armitage2018weyl,burkov2011weyl}.
We model this symmetry breaking by a Zeeman-like term along the $x$ axis.
For fixed real $b_T$, the term $-b_T\rho_0\otimes\sigma_x$ is odd
under $\cT$ and even under $\cP$. With Dirac mass $m_T$, the
continuum Hamiltonian is~\cite{klinkhamer2005emergent,burkov2011nodal}
\begin{equation}
\begin{aligned}
H_T(\mathbf k)
&=\rho_z\otimes(\boldsymbol\sigma\cdot\mathbf k)
+m_T\rho_x\otimes\sigma_0-b_T\rho_0\otimes\sigma_x\\
&=\begin{pmatrix}
\boldsymbol\sigma\cdot\mathbf k-b_T\sigma_x&m_T\sigma_0\\
m_T\sigma_0&-\boldsymbol\sigma\cdot\mathbf k-b_T\sigma_x
\end{pmatrix}.
\end{aligned}
\label{eq:T-full-pauli-new}
\end{equation}
To identify the two invariant blocks of $H_T$, we note that
$k_x\rho_z\otimes\sigma_0+m_T\rho_x\otimes\sigma_x$ commutes with $H_T$.
For $k_x^2+m_T^2>0$, its two doubly degenerate eigenvalues
$\tau\sqrt{k_x^2+m_T^2}$ label the blocks, with $\tau=\pm1$.
Factoring $\rho_0\otimes\sigma_x$ out of the $k_x$, mass and Zeeman
terms gives the coefficients in block $\tau$,
\begin{equation}
\mathbf d_\tau(\mathbf k)=
\bigl(\tau\sqrt{k_x^2+m_T^2}-b_T,\ k_y,\ k_z\bigr).
\label{eq:T-cm-exact-coefficients}
\end{equation}
Within each block, $\rho_0\otimes\sigma_x$,
$\rho_z\otimes\sigma_y$, and $\rho_z\otimes\sigma_z$ act as the
$x$, $y$, and $z$ Pauli matrices, respectively.
The band index $s=\pm1$ is independent of $\tau$. The energies are
\begin{equation}
E_{\tau,s}^{(T)}(\mathbf k)
=s\sqrt{k_y^2+k_z^2+
\left(\tau\sqrt{k_x^2+m_T^2}-b_T\right)^2}.
\label{eq:T-spectrum-new}
\end{equation}
This choice of basis is undefined at $m_T=k_x=0$, where the full Hamiltonian
is regular. For $m_T=0$, the eigenspaces of $\rho_z$ define a block basis
independent of momentum.

\begin{figure}[htbp]
\centering
\includegraphics[width=\textwidth]{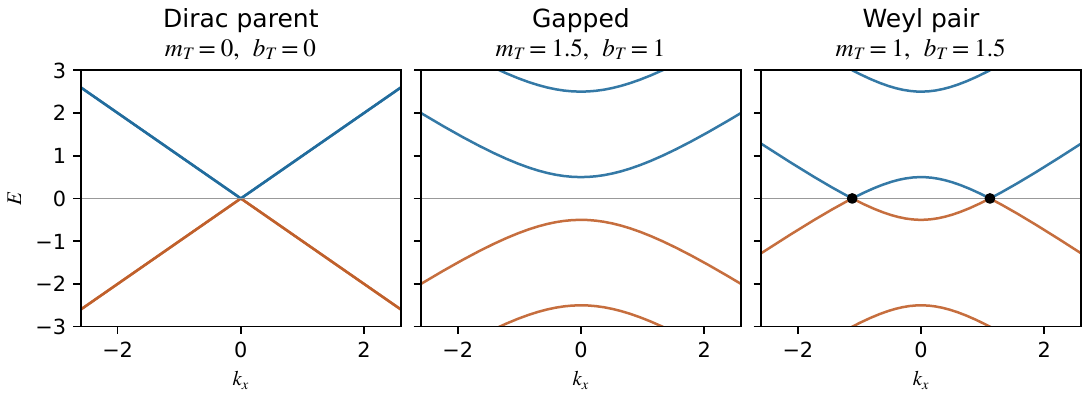}
\caption{Condensed-matter bands of the T-breaking model along $k_y=k_z=0$.
The panels show a fourfold Dirac node at $m_T=b_T=0$, a gap for
$|m_T|>|b_T|$, and two Weyl nodes (markers) for $|b_T|>|m_T|$.}
\label{fig:CM-dirac-weyl}
\end{figure}

Figure~\ref{fig:CM-dirac-weyl} shows the band dispersions along the $k_x$ axis.
The two middle bands meet at zero energy when
$k_y=k_z=0$ and $k_x^2=b_T^2-m_T^2$. For $|b_T|>|m_T|$,
both nodes belong to the block $\tau=\sgn(b_T)$ in
Eq.~\eqref{eq:T-cm-exact-coefficients}. Their momenta are
\begin{equation}
\mathbf k_\pm=(\pm k_0,0,0),\qquad k_0=\sqrt{b_T^2-m_T^2}.
\label{eq:T-node-position-new}
\end{equation}
Time reversal is broken in both the middle and right panels,
yet only the right panel shows a pair of Weyl nodes.

\subsubsection*{P-breaking Weyl phase}

In the TaAs family of Weyl semimetals, inversion symmetry is broken
while time reversal is preserved~\cite{weng2015weyl,xu2015discovery,lv2015experimental}.
To capture this symmetry pattern in a minimal continuum model, we set
$m=0$ in Eq.~\eqref{eq:dirac-parent-pauli-new} and add the $\cP$-odd,
$\cT$-even term $b_P\rho_y\otimes\sigma_z$.
For $b_P\ne0$, this term produces a nodal ring~\cite{burkov2011nodal}.
We introduce a momentum-dependent mixing amplitude $m_Pk_xk_y$
with $m_P\ne0$ to isolate four Weyl nodes on the ring.
The resulting Hamiltonian is
\begin{equation}
\begin{aligned}
H_P(\mathbf k)
&=\rho_z\otimes(\boldsymbol\sigma\cdot\mathbf k)
+b_P\rho_y\otimes\sigma_z
+m_P k_xk_y\rho_x\otimes\sigma_0\\
&=\begin{pmatrix}
\boldsymbol\sigma\cdot\mathbf k&m_Pk_xk_y\sigma_0-ib_P\sigma_z\\
m_Pk_xk_y\sigma_0+ib_P\sigma_z&-\boldsymbol\sigma\cdot\mathbf k
\end{pmatrix}.
\end{aligned}
\label{eq:P-full-pauli-new}
\end{equation}
The mixing matrix $\rho_x\otimes\sigma_0$ anticommutes with the
kinetic and inversion-breaking matrices. Its real coefficient $m_Pk_xk_y$
is even under $\mathbf k\to-\mathbf k$, so the term preserves both
symmetries and opens a gap wherever $m_Pk_xk_y\ne0$. Here $b_P$ has
energy units and $m_P$ has units of energy divided by momentum squared.
In a multilayer model, anisotropic hopping between interfaces likewise
restricts band crossings to isolated points on a circle~\cite{halasz2012time}.

To identify the two invariant blocks of $H_P$, we use the matrix
$\rho_x\otimes(k_x\sigma_y-k_y\sigma_x)$, which commutes with $H_P$.
For $k_\perp=\sqrt{k_x^2+k_y^2}>0$, the eigenvalues
$\tau k_\perp$ with $\tau=\pm1$ are each doubly degenerate.
In block $\tau$, $\rho_y\otimes\sigma_z$ reduces to
$-\tau\rho_z\otimes(k_x\sigma_x+k_y\sigma_y)/k_\perp$,
giving the coefficients
\begin{equation}
\mathbf d_\tau(\mathbf k)=
\bigl(k_\perp-\tau b_P,\ k_z,\ -\tau m_P k_xk_y\bigr).
\label{eq:P-cm-exact-coefficients}
\end{equation}
Within each block, $\rho_z\otimes(k_x\sigma_x+k_y\sigma_y)/k_\perp$,
$\rho_z\otimes\sigma_z$, and $-\tau\rho_x\otimes\sigma_0$ act as the
$x$, $y$, and $z$ Pauli matrices, respectively.
The momentum-dependent basis mixes spin and pseudospin.
It is undefined at $k_\perp=0$, where the full
Hamiltonian remains finite.

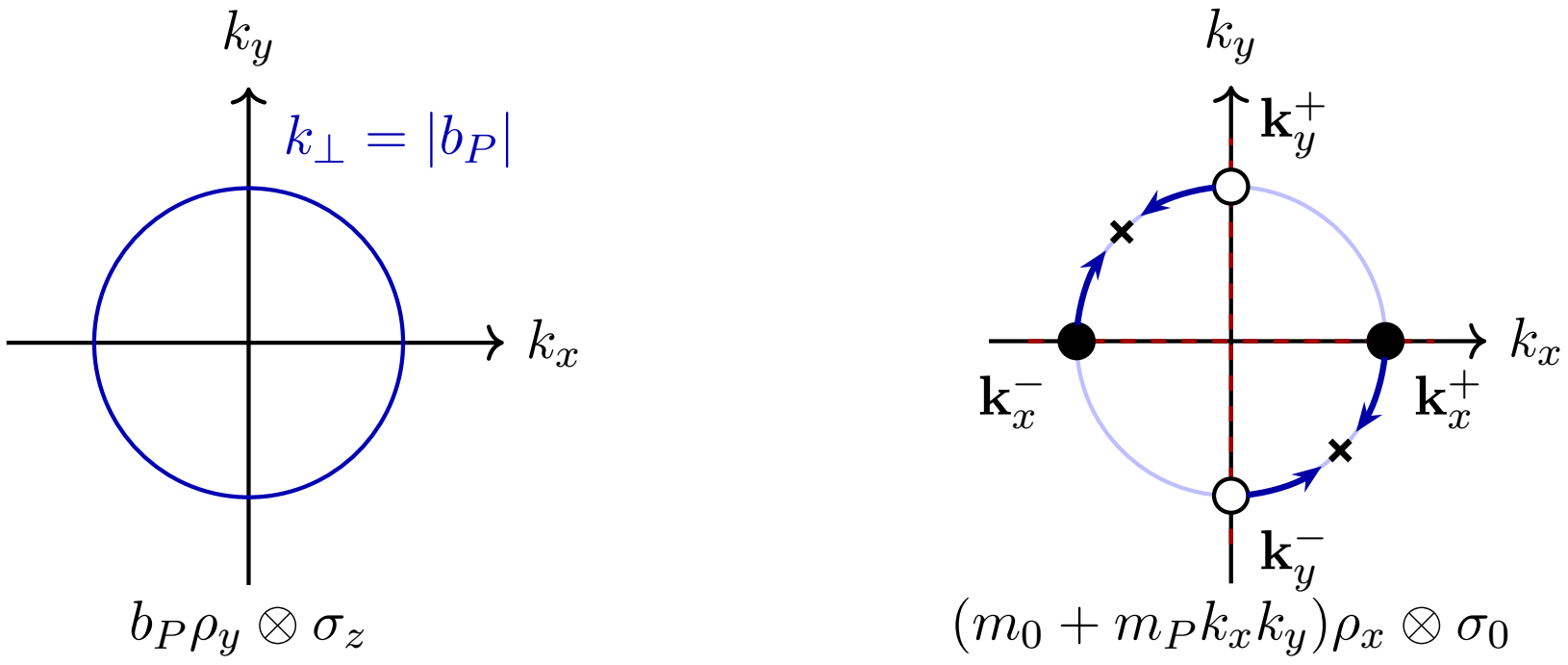
\begin{figure}[H]
\centering
\subfigure[Nodal ring at $m_P=0$]{
\begin{tikzpicture}[scale=0.9, every node/.style={font=\small}]
\draw[thick,->] (-1.85,0)--(1.95,0) node[right]{$k_x$};
\draw[thick,->] (0,-1.85)--(0,1.95) node[above]{$k_y$};
\draw[blue!70!black,thick] (0,0) circle (1.18);
\node[blue!70!black] at (1.15,1.55) {$k_\perp=|b_P|$};
\node[align=center] at (0,-2.18) {$b_P\rho_y\otimes\sigma_z$};
\end{tikzpicture}}%
\hspace{.14\linewidth}%
\subfigure[Weyl nodes]{
\begin{tikzpicture}[scale=0.9, every node/.style={font=\small}]
\draw[thick,->] (-1.85,0)--(1.95,0) node[right]{$k_x$};
\draw[thick,->] (0,-1.85)--(0,1.95) node[above]{$k_y$};
\draw[blue!25,thick] (0,0) circle (1.18);
\draw[dashed,red!65!black,thick] (-1.55,0)--(1.55,0);
\draw[dashed,red!65!black,thick] (0,-1.55)--(0,1.55);
\filldraw[fill=black,draw=black,thick] (1.18,0) circle (0.13);
\filldraw[fill=black,draw=black,thick] (-1.18,0) circle (0.13);
\filldraw[fill=white,draw=black,thick] (0,1.18) circle (0.13);
\filldraw[fill=white,draw=black,thick] (0,-1.18) circle (0.13);
\foreach \start/\finish in {-6/-36,-84/-54,174/144,96/126}{
  \draw[-{Stealth[length=2mm]},very thick,blue!65!black]
    (\start:1.18) arc[start angle=\start,end angle=\finish,radius=1.18];}
\foreach \angle in {-45,135}{
  \draw[very thick] (\angle:1.18) ++(-.075,-.075) -- ++(.15,.15);
  \draw[very thick] (\angle:1.18) ++(-.075,.075) -- ++(.15,-.15);}
\node[below right=2pt] at (1.18,0) {$\mathbf k_x^+$};
\node[below left=2pt] at (-1.18,0) {$\mathbf k_x^-$};
\node[above right=2pt] at (0,1.18) {$\mathbf k_y^+$};
\node[below right=2pt] at (0,-1.18) {$\mathbf k_y^-$};
\node[align=center] at (0,-2.18) {$(m_0+m_P k_xk_y)\rho_x\otimes\sigma_0$};
\end{tikzpicture}}
\caption{Nodes in the $k_z=0$ plane of the P-breaking model.
(a) The inversion-breaking term produces a ring of radius $|b_P|$ at zero mixing.
(b) For $b_P,m_P>0$ and $m_0=0$, the intersections with the dashed axes give
two nodes of chirality $\chi=+1$ (filled) and two of $\chi=-1$ (open).
Arrows follow the nodes as $m_0$ increases. The crosses at
$\pm |b_P|(1,-1)/\sqrt{2}$ mark the pairwise mergers at $m_0=m_Pb_P^2/2$.}
\label{fig:P-boundary-spectrum-new}
\end{figure}

From Eq.~\eqref{eq:two-band-coefficient-spectrum}, the energy spectrum of $H_P$ is
\begin{equation}
E_{\tau,s}^{(P)}(\mathbf k)
=s\sqrt{m_P^2k_x^2k_y^2+k_z^2+(k_\perp-\tau b_P)^2},
\qquad s=\pm1.
\label{eq:P-spectrum-new}
\end{equation}
At $m_P=0$ it reduces to
\begin{equation}
E_{\tau,s}^{(P)}(\mathbf k)\big|_{m_P=0}
=s\sqrt{k_z^2+(k_\perp-\tau b_P)^2}.
\label{eq:P-ring-spectrum-new}
\end{equation}
For $b_P\ne0$, the zero-energy set is then the nodal ring
$k_z=0$, $k_x^2+k_y^2=b_P^2$. Inversion breaking with time
reversal preserved therefore need not produce isolated Weyl nodes.
For $b_Pm_P\ne0$, zero energy requires the three squared terms in
Eq.~\eqref{eq:P-spectrum-new} to vanish simultaneously:
\begin{equation*}
k_xk_y=0,\qquad k_z=0,\qquad k_\perp=|b_P|.
\end{equation*}
These conditions give four nodes at
\begin{equation}
\mathbf k_x^\pm=(\pm k_0,0,0),
\qquad
\mathbf k_y^\pm=(0,\pm k_0,0),
\qquad
k_0=|b_P|.
\label{eq:P-node-position-new}
\end{equation}
Figure~\ref{fig:P-boundary-spectrum-new} locates the nodes on the ring
and follows them as a constant scalar mixing $m_0$ is increased.

Adding a constant mass $m_0\rho_x\otimes\sigma_0$ shifts
$m_Pk_xk_y$ to $m_0+m_Pk_xk_y$. For $b_Pm_P\ne0$, zero energy requires
\begin{equation}
k_z=0,\qquad k_\perp=|b_P|,\qquad k_xk_y=-\frac{m_0}{m_P} .
\label{eq:P-constant-mass-nodes}
\end{equation}
On the ring, $2k_xk_y=b_P^2\sin 2\theta$, where $\theta$ is the polar angle.
Thus four distinct nodes exist precisely when
\begin{equation}
|m_0|<\frac{|m_P|b_P^2}{2} .
\label{eq:P-constant-mass-interval}
\end{equation}
At equality, nodes of opposite chirality merge in pairs on
$k_y=-\sgn(m_0/m_P)k_x$. For larger $|m_0|$ the spectrum is gapped.
The spectral plots in Sections~\ref{sec:untilted-models}
and~\ref{sec:tilted-models} use $m_0=0$.

\subsection{Chirality of Weyl nodes}

For each zero-energy Weyl node $\mathbf K$, let $\mathbf q=\mathbf k-\mathbf K$.
The crossing block $h_{\mathbf K}(\mathbf q)=h(\mathbf K+\mathbf q)$
has the form of Eq.~\eqref{eq:two-band-coefficient-spectrum}, with
$\mathbf d(\mathbf K)=0$. Near the node,
\begin{equation}
\begin{aligned}
\mathbf d(\mathbf K+\mathbf q)&=V^{\mathsf T}\mathbf q+O(q^2),\\
V_{ia}&=\left.\frac{\partial d_a}{\partial k_i}\right|_{\mathbf K},
\qquad \chi=\sgn\det V,\quad \det V\ne0 .
\end{aligned}
\label{eq:two-band-f-new}
\end{equation}
The rows of the velocity matrix $V$ correspond to the right-handed momentum
coordinates $k_x,k_y,k_z$ and its columns to $d_x,d_y,d_z$, in that order.
A smooth local basis for the two-band subspace suffices near the node.
A calculation of the Berry curvature over the full momentum range must
also account for the momentum dependence of this basis. With the convention
of Eq.~\eqref{eq:band-berry-definition}, the Chern numbers of the two
crossing bands $E_\pm$ on a small outward-oriented sphere around $\mathbf K$ are
\begin{equation}
\frac1{2\pi}\oint\boldsymbol\Omega_\pm\cdot d\mathbf S=\pm\chi .
\label{eq:lower-band-chirality}
\end{equation}

For the T-breaking model in the Weyl regime $|b_T|>|m_T|$,
\begin{equation*}
\left.\det V\right|_{\mathbf k_\pm}
=\pm\sgn(b_T)\sqrt{1-m_T^2/b_T^2},\qquad
\chi(\mathbf k_\pm)=\pm\sgn(b_T).
\end{equation*}
Inversion relates the two nodes with opposite chiralities.
At $|b_T|=|m_T|\ne0$ the two nodes merge at $\mathbf k=0$, where
$\det V=0$ and the crossing is no longer linear in all three directions.

For the P-breaking model with $m_0=0$ and $b_Pm_P\ne0$,
\begin{equation}
\begin{aligned}
\left.\det V\right|_{\mathbf k_x^\pm}&=b_Pm_P,
&\chi(\mathbf k_x^\pm)&=\sgn(b_P m_P),\\
\left.\det V\right|_{\mathbf k_y^\pm}&=-b_Pm_P,
&\chi(\mathbf k_y^\pm)&=-\sgn(b_P m_P).
\end{aligned}
\label{eq:P-chirality-new}
\end{equation}
Time reversal preserves chirality within each pair, and the four chiralities
sum to zero. Table~\ref{tab:weyl-models} summarizes the symmetries, node
positions, and chiralities of both models, with $m_0=0$ in $H_P$.

Since $m_0$ shifts $d_z$ by a constant, it enters the Jacobian determinant
only through the node position $\mathbf k$ in Eq.~\eqref{eq:P-constant-mass-nodes},
\begin{equation}
\det V=\frac{m_P}{b_P}(k_x^2-k_y^2)
=b_Pm_P\cos2\theta .
\label{eq:P-constant-mass-jacobian}
\end{equation}
The determinant remains nonzero throughout the interval in
Eq.~\eqref{eq:P-constant-mass-interval}, so each moving node retains
its chirality up to the merger.

\begin{table}[htbp]
\centering\small
\renewcommand{\arraystretch}{1.12}
\begin{tabular*}{\linewidth}{@{\extracolsep{\fill}}lcc@{}}
\toprule
 & T-breaking model & P-breaking model \\
\midrule
Preserved symmetry
 & $\cP:(\mathbf k,\chi)\mapsto(-\mathbf k,-\chi)$
 & $\cT:(\mathbf k,\chi)\mapsto(-\mathbf k,\chi)$ \\
Symmetry-breaking term
 & $-b_T\rho_0\otimes\sigma_x\quad (+,-)$
 & $b_P\rho_y\otimes\sigma_z\quad (-,+)$ \\
Mass term
 & $m_T\rho_x\otimes\sigma_0\quad (+,+)$
 & $m_P k_xk_y\rho_x\otimes\sigma_0\quad (+,+)$ \\
Weyl regime & $|b_T|>|m_T|$ & $b_Pm_P\ne0$ \\
Nodes & $\pm\sqrt{b_T^2-m_T^2}\,\hat{\mathbf x}$
 & $\pm |b_P|\hat{\mathbf x},\quad\pm |b_P|\hat{\mathbf y}$ \\
Chirality $\chi$ & $\pm\sgn b_T$ & $\pm\sgn(b_Pm_P)$ \\
\bottomrule
\end{tabular*}
\caption{Symmetries and Weyl nodes. We set $m_0=0$ in $H_P$.
Each term is followed by its $(\cP,\cT)$ parities. In the last row,
$\pm$ labels the two nodes of $H_T$ and the two pairs of $H_P$
in the order shown.}
\label{tab:weyl-models}
\end{table}

\FloatBarrier

\begin{samepage}
\section{Holographic embedding of T and P symmetries}
In the boundary basis of Section~2, spatial inversion exchanges the
left- and right-handed Weyl spinors, while time reversal acts within
each chirality. A single Dirac field in AdS$_5$ supplies one
two-component boundary source. We therefore introduce two bulk Dirac
fields to source the two chiralities independently.
\end{samepage}

\subsection{Background geometry}
\label{subsec:tilting-background-new}
The two bulk Dirac fields propagate in the same planar
AdS$_5$--Schwarzschild geometry, which is invariant under both spatial
inversion and time reversal. Setting the AdS radius to $L=1$, we write
the metric and inverse vielbein as
\begin{align}
ds^2&=\frac1{u^2}\left[-f(u)dt^2+d\mathbf x^2+
\frac{du^2}{f(u)}\right],
&f(u)&=1-\left(\frac{u}{u_H}\right)^4,
\label{eq:vector-tilted-black-brane-new}
\\
E_{\underline A}{}^M&=u\,\operatorname{diag}
(f^{-1/2},1,1,1,\sqrt f),
&T&=\frac1{\pi u_H}.
\label{eq:vector-bulk-vielbein-new}
\end{align}
Here $u>0$ is the radial coordinate, with the AdS boundary at $u=0$
and the horizon at $u=u_H$. Underlined indices denote tangent-space
directions.
At zero temperature, $f=1$ and the metric reduces to pure AdS.

\subsection{Bulk spinors and radial decomposition}
\label{subsec:holo-fermion-new}
In the five-dimensional bulk, Dirac fermions have a four-component representation with Dirac matrices
\begin{align}
\Gamma^{\underline t}&=i\lambda_x\otimes\sigma_y,&
\Gamma^{\underline x}&=\lambda_x\otimes\sigma_x,&
\Gamma^{\underline y}&=\lambda_x\otimes\sigma_z,\nonumber\\
\Gamma^{\underline z}&=\lambda_y\otimes\sigma_0,&
\Gamma^{\underline u}&=\lambda_z\otimes\sigma_0 .
\label{eq:holo-gamma-expanded-new}
\end{align}
These satisfy the Clifford algebra
\begin{equation}
	\{\Gamma^{\underline A},\Gamma^{\underline B}\}
	=2\eta^{\underline A\underline B}\mathbf1_4,\qquad
	\eta^{\underline A\underline B}=\operatorname{diag}(-,+,+,+,+).
	\label{eq:clifford-new}
\end{equation}
We also use antisymmetrized products
\begin{equation}
\Gamma^{\underline{AB}}=\tfrac12[\Gamma^{\underline A},\Gamma^{\underline B}],
\qquad A,B=t,x,y,z,u .
\label{eq:gamma-ut-explicit-new}
\end{equation}
We combine the two bulk Dirac fields into the flavor doublet
\begin{equation}
\Psi=\begin{pmatrix}\Psi_1\\\Psi_2\end{pmatrix}_{\rho}
\in\mathbb C^2_\rho\otimes\mathbb C^2_\lambda\otimes\mathbb C^2_\sigma .
\label{eq:bulk-whole-spinor-new}
\end{equation}
Here $\rho$ labels bulk flavor, and $\lambda_z$ distinguishes the two
eigenspaces of $\Gamma^{\underline u}$. The Pauli matrices $\sigma_i$ act on
the two spinor components within each eigenspace.
Flavors $1$ and $2$ have $\rho_z$ eigenvalues $+1$ and $-1$,
respectively. Both flavors share the inverse vielbein
of Eq.~\eqref{eq:vector-bulk-vielbein-new}. We write the inverse
metric and the Dirac adjoint as
\begin{equation}
\eta^{\underline A\underline B}E_{\underline A}{}^M
E_{\underline B}{}^N=g^{MN},\qquad
\bar\Psi=\Psi^\dagger(\rho_z\otimes\Gamma^{\underline t}).
\label{eq:signed-flavor-frames}
\end{equation}
In the flavor basis of Eq.~\eqref{eq:bulk-whole-spinor-new}, we choose
the bulk gamma matrices
\begin{equation}
\rho_z\otimes\Gamma^{\underline A}
=\begin{pmatrix}
\Gamma^{\underline A}&0\\
0&-\Gamma^{\underline A}
\end{pmatrix}.
\label{eq:holo-gamma-new2}
\end{equation}
The relative sign allows spatial inversion at fixed $t$ and $u$ to
exchange the two Clifford blocks.
Both flavors use the same Lorentz connection, with generators
$\rho_0\otimes\Gamma^{\underline{AB}}/2$:
\begin{equation}
\nabla_M=\partial_M+\omega_M,\qquad
\omega_M=\frac14\omega_{\underline{AB},M}
(\rho_0\otimes\Gamma^{\underline{AB}}).
\label{eq:common-spinor-connection}
\end{equation}
Here $\omega_{\underline{AB},M}$ are the components of the spin
connection~\cite{iqbal2009real,seo2025tilted}.
Equation~\eqref{eq:untilted-spin-connection} gives $\omega_M$ for this
background. The spin connection commutes with $\rho_z$, so the factors of
$\rho_z$ in the Dirac adjoint and the bulk gamma matrices cancel
in the common kinetic term of Section~\ref{subsec:dirac-holography-new-v2}.
Since $\rho_x\otimes\mathbf1_4$ commutes with the common
Lorentz generators, $\bar\Psi(\rho_x\otimes\mathbf1_4)\Psi$ is invariant
under proper local Lorentz transformations.

The radial projectors for the flavor doublet are
\begin{equation}
\Pi_u^\pm=\tfrac12\left[\mathbf1_8\pm
(\rho_z\otimes\Gamma^{\underline u})\right].
\label{eq:Pu-single-new}
\end{equation}
Thus $\Pi_u^+$ selects $(\Psi_{1,+},\Psi_{2,-})$ and $\Pi_u^-$
selects $(\Psi_{1,-},\Psi_{2,+})$, where the second subscript denotes
the eigenvalue of $\lambda_z$.
Each single-flavor projection has two complex components, and each full
projector has rank four.

\subsection{Bulk symmetries and UV pairing}
\label{subsec:holo-sym-new}

The bulk symmetry operators must induce the transformations of Section~2
on the boundary sources and responses. On each constant-$u$ slice,
inversion reverses the three spatial coordinates at fixed time.
For the spinor fields, we require that the transformed source be
independent of the response. Together with unitarity, this requirement
implies that inversion preserves the two UV subspaces separately.
Reversing the three spatial Clifford directions at fixed $t$ and $u$
changes the sign of the central volume element. Inversion must therefore
exchange the two Clifford blocks (Appendix~\ref{app:spinor-components}).
The bulk symmetry operators are
\begin{equation}
\begin{aligned}
\cT_{\rm bulk}&=U_T^{\rm bulk}K,&
U_T^{\rm bulk}&=\rho_z\otimes\lambda_z\otimes\sigma_y,\\
\cP_{\rm bulk}&=U_P^{\rm bulk},&
U_P^{\rm bulk}&=-\rho_x\otimes\Gamma^{\underline{ut}} .
\end{aligned}
\label{eq:TP-bulk-final-new}
\end{equation}
They act on the spinor fields as
\begin{equation}
(\cP_{\rm bulk}\Psi)(t,\mathbf x,u)=U_P^{\rm bulk}\Psi(t,-\mathbf x,u),\qquad
(\cT_{\rm bulk}\Psi)(t,\mathbf x,u)=U_T^{\rm bulk}\Psi^*(-t,\mathbf x,u).
\label{eq:bulk-coordinate-symmetries}
\end{equation}
Inversion reverses the $\rho_z$ and $\Gamma^{\underline u}$ eigenvalues, preserving $\Pi_u^\pm$. In particular,
\begin{equation}
\cT_{\rm bulk}^2=-1,\qquad \cP_{\rm bulk}^2=1,\qquad
[\cT_{\rm bulk},\Pi_u^\pm]=[\cP_{\rm bulk},\Pi_u^\pm]=0 .
\label{eq:bulk-square-new}
\end{equation}

For the symmetrized fermion action of Section~4, the outward UV normal points
toward decreasing $u$. With the Dirac conjugate in
Eq.~\eqref{eq:signed-flavor-frames}, fixing $\Psi_+=\Pi_u^+\Psi$
requires
\begin{align}
S_{\rm bdy}&=\frac i2\int_{u=\epsilon}d^4x\sqrt{-h}\,\bar\Psi\Psi,
\nonumber\\
\delta S_{\rm probe}\big|_{\rm on\mbox{-}shell}
&=i\int_{u=\epsilon}d^4x\sqrt{-h}
\left(\bar\Psi_-\delta\Psi_++\delta\bar\Psi_+\Psi_-\right).
\label{eq:bulk-source-variation}
\end{align}
Here $h$ is the determinant of the induced metric at $u=\epsilon$.
We hold the bosonic coefficients fixed. Since the temporal and radial
kinetic matrices anticommute, Dirac conjugation interchanges the projectors,
\[
\Psi_\pm=\Pi_u^\pm\Psi,\qquad
\bar\Psi_\pm=\bar\Psi\Pi_u^\mp .
\]
For a bulk fermion of mass $m_\psi$, the leading near-boundary relations are
\[
\Psi\sim u^2\phi,\qquad
\left[u(\rho_z\otimes\Gamma^{\underline u})\partial_u-m_\psi\right]\phi=0,
\qquad
\Psi_\pm\sim u^{2\pm m_\psi}.
\]
We set $m_\psi=0$ throughout, so source and response both scale as $u^2$~\cite{iqbal2009real}.

For the retarded Green function we take $\omega_+=\omega+i\eta$, $\eta>0$.
At finite temperature we impose infalling boundary conditions at the
black-brane horizon. At zero temperature we select solutions regular at the
Poincar\'e horizon. Four independent rescaled solutions
$\phi^{(a)}(u)\in\mathbb C^8$ form the columns of
\begin{equation}
Y(u)=\bigl(\phi^{(1)}(u),\phi^{(2)}(u),
\phi^{(3)}(u),\phi^{(4)}(u)\bigr)\in\mathbb C^{8\times4}.
\label{eq:independent-solution-matrix}
\end{equation}
The $8\times4$ matrices $I_\pm$ in Eq.~\eqref{eq:radial-slot-isometries}
embed the boundary basis $(1{\uparrow},1{\downarrow},2{\uparrow},2{\downarrow})$
of Section~2 into the radial source and response subspaces, respectively.
Their columns form orthonormal bases of these subspaces.
In the decomposition \mbox{$Y=I_+J+I_-R$},
the source matrix $J$, response matrix $R$ and retarded Green function
$G^R$ are given by
\begin{equation}
J=I_+^\dagger Y,\qquad R=I_-^\dagger Y,\qquad
G^R=\lim_{u\to0}R(u)J(u)^{-1}.
\label{eq:physical-uv-dictionary}
\end{equation}
When $J(0)$ is invertible, the coefficients $J(0)^{-1}j$ select the
linear combination of solutions with prescribed source $j$.
The response $R(0)J(0)^{-1}j$ is independent of the choice of basis
for these solutions.
Projecting Eq.~\eqref{eq:TP-bulk-final-new} onto the source subspace
recovers the transformations of Section~2,
\begin{subequations}
\label{eq:bulk-to-boundary-new}
\begin{align}
(\cT_{\rm bdy}J)(\mathbf k)
&=I_+^\dagger U_T^{\rm bulk}I_+^*J^*(-\mathbf k)
=(\rho_0\otimes i\sigma_y)J^*(-\mathbf k),
\label{eq:Tbdy-from-bulk-new}\\
(\cP_{\rm bdy}J)(\mathbf k)
&=I_+^\dagger U_P^{\rm bulk}I_+J(-\mathbf k)
=(\rho_x\otimes\sigma_0)J(-\mathbf k).
\label{eq:Pbdy-from-bulk-new}
\end{align}
\end{subequations}
Replacing $I_+$ by $I_-$ gives the same transformations for $R$.
Time reversal relates the retarded and advanced problems by
$(\omega_+,\mathbf k)\mapsto(\omega_+^*,-\mathbf k)$.
The kinetic matrix elements between the source and response
subspaces in Eq.~\eqref{eq:interprojector-boundary-kinetic} recover the
boundary matrices $\rho_z\otimes\sigma_i$ in this physical basis.

\section{Holographic Weyl semimetal models}
\label{sec:untilted-models}

At fixed nonzero sources, the axial-vector and tensor Yukawa couplings break
time reversal and spatial inversion, respectively. For the prescribed
profiles, projecting the spatial kinetic and interaction terms onto the
UV bases of Section~3 yields $H_X/\sqrt f$ in the radial equations.
Here $X$ labels the Dirac ($D$), T-breaking Weyl ($T$) and
P-breaking Weyl ($P$) models. In each case, $H_X$ reproduces the
corresponding four-band comparison Hamiltonian of Section~2.
Its eigenvalues set the zero-temperature continuum thresholds.
No microscopic boundary Hamiltonian is assumed.

\subsection{Two-flavor Dirac model}
\label{subsec:dirac-holography-new-v2}

At zero temperature and in the absence of fermion interactions, the
two boundary Weyl operators have opposite Lorentz chiralities and
form a massless Dirac multiplet~\cite{iqbal2009real,liu2018invariants}.

\subsubsection{Action and boundary data}
\label{subsec:probe-action-data}

With the spinor conventions of Section~3, we vary the quadratic action
with respect to $\Psi,\bar\Psi$ at fixed geometry and bulk-field profiles.

At the radial cutoff $u=\epsilon$, the action is
\begin{align}
S_{\rm probe}&=S_\psi+S_{\rm int}+S_{\rm bdy},\nonumber\\
S_\psi&=-\frac i2\int_{\mathcal M_\epsilon}d^5x\sqrt{-g}\,
\bar\Psi\left[E_{\underline A}{}^M
(\rho_z\otimes\Gamma^{\underline A})
\overleftrightarrow\nabla_M-2m_\psi\mathbf1_8\right]\Psi,\nonumber\\
S_{\rm int}&=-\int_{\mathcal M_\epsilon}d^5x\sqrt{-g}\,
\bar\Psi\mathcal V\Psi,\nonumber\\
S_{\rm bdy}&=\frac i2\int_{u=\epsilon}d^4x\sqrt{-h}\,\bar\Psi\Psi .
\label{eq:complete-common-action}
\end{align}
We write $\mathcal V$ after integrating by parts in space as needed.
The Dirac adjoint in Eq.~\eqref{eq:signed-flavor-frames} gives a positive
coefficient for $i\partial_t$. We use unit normalization for the boundary operator.

At $m_\psi=0$, fixing $\Pi_u^+\Psi$ at the boundary as in
Eq.~\eqref{eq:bulk-source-variation} selects $\Psi_{1,+}$ and $\Psi_{2,-}$
as sources. This choice implements standard quantization for $\Psi_1$
and alternative quantization for $\Psi_2$ (SA).
With the external fields switched off, the projected spatial kinetic term
reproduces $H_D$ in Eq.~\eqref{eq:dirac-parent-pauli-new} at $m=0$.
Earlier holographic models use fermions of opposite boundary
chirality~\cite{liu2018invariants} or compare standard--standard (SS)
and SA quantizations~\cite{sukrakarn2024meanfield}.

The rescaling
\begin{equation}
\Psi=u^2f^{-1/4}e^{-i\omega t+i\mathbf k\cdot\mathbf x}
\phi(u;\mathbf k,\omega)
\label{eq:untilted-spinor-rescaling}
\end{equation}
removes the contracted spin connection from the first-order Dirac equation.

The bulk fermion mass fixes the UV scaling dimension of the dual
operator, which is $2$ at $m_\psi=0$.
With the canonical pairing in Eq.~\eqref{eq:canonical-uv-pairing},
we choose the source coupling and retarded convention as
\begin{align}
S_{\rm src}&=-\int d^4x\,
(j^\dagger\mathcal O+\mathcal O^\dagger j),\nonumber\\
G^R(t,\mathbf x)&=-i\theta(t)
\langle\{\mathcal O(t,\mathbf x),\mathcal O^\dagger(0)\}\rangle,
\nonumber\\
\langle\mathcal O(\mathbf k,\omega)\rangle_j
&=G^R(\mathbf k,\omega)j(\mathbf k,\omega).
\label{eq:canonical-retarded-dictionary}
\end{align}
In both models, the boundary term in Eq.~\eqref{eq:complete-common-action}
fixes the UV pairing and the source coupling in
Eq.~\eqref{eq:canonical-retarded-dictionary} fixes the sign of $G^R$.

\subsubsection{Green functions and the Dirac limit}
\label{subsec:dirac-green-function}

Varying the action at $m_\psi=0$ gives
\begin{equation}
\partial_u\phi=(\rho_z\otimes\Gamma^{\underline u})
\left[\frac{i\omega_+}{f}(\rho_z\otimes\Gamma^{\underline t})
-\frac{ik_i}{\sqrt f}(\rho_z\otimes\Gamma^{\underline i})
+\frac{i\mathcal V}{u\sqrt f}\right]\phi .
\label{eq:action-radial-generator}
\end{equation}
Projecting onto the source and response bases of
Eq.~\eqref{eq:physical-uv-dictionary} gives the radial system
\eqref{eq:common-untilted-radial-flow}. The spatial coefficient of
$R_X$ in $\partial_u J_X$ is $H_X/\sqrt f$, with
\begin{equation*}
H_X=\rho_z\otimes(\boldsymbol\sigma\cdot\mathbf k)
+\frac{i}{u}I_+^\dagger(\rho_z\otimes\Gamma^{\underline u})\mathcal V I_- ,
\qquad \mathcal V=0,\mathcal V_T,\mathcal V_P
\quad (X=D,T,P).
\end{equation*}

The spectral density summed over the four source components is
\begin{equation*}
A(\mathbf k,\omega)=-\frac1\pi\operatorname{Im}
\operatorname{Tr}G^R(\mathbf k,\omega).
\end{equation*}

At $T=m_\psi=0$, regularity at the Poincar\'e horizon selects the
decaying solution. For the prescribed profiles, all three models give
\begin{equation}
G_X^R(\mathbf k,\omega)=
-(\omega_+\mathbf1_4+H_X)
\bigl(H_X^2-\omega_+^2\mathbf1_4\bigr)^{-1/2},
\qquad X=D,T,P .
\label{eq:common-untilted-green}
\end{equation}
For $\eta>0$ the square root has eigenvalues with positive real parts.
In each invariant block $\tau=\pm1$ of the Weyl models,
$H_X^2=|\mathbf d_\tau|^2\mathbf1_2$.
The inverse square root therefore acts as $1/d_\tau^X$,
where $d_\tau^X=\sqrt{|\mathbf d_\tau|^2-\omega_+^2}$.
As $\eta\to0^+$ at fixed momentum, nonzero thresholds give at most
inverse-square-root singularities. At a nodal momentum, the retarded
response on the zero eigenspace of $H_X$ is $-i$ times the identity.
None of the three Green functions has a simple quasiparticle pole.

For $X=D$, Eq.~\eqref{eq:common-untilted-green} is block diagonal in the
$\rho_z$ basis.
\begin{equation}
\begin{aligned}
G_D^R(\mathbf k,\omega)&=
\begin{pmatrix}G_{D,+}^R(\mathbf k,\omega)&0\\
0&G_{D,-}^R(\mathbf k,\omega)\end{pmatrix},\\[3pt]
G_{D,\pm}^R(\mathbf k,\omega)&=
-\frac{1}{\sqrt{k_x^2+k_y^2+k_z^2-\omega_+^2}}
\begin{pmatrix}
\omega_+\pm k_z&\pm(k_x-ik_y)\\
\pm(k_x+ik_y)&\omega_+\mp k_z
\end{pmatrix}.
\end{aligned}
\label{eq:dirac-explicit-green-s4}
\end{equation}
Both blocks have the square-root threshold of a massless AdS$_5$
fermion~\cite{iqbal2009real,seo2025tilted} and retain their respective
spin eigenspaces.

Away from $\omega^2=\mathbf k^2$, the Dirac spectral density as $\eta\to0^+$ is
\begin{equation}
A_D(\mathbf k,\omega)=
\frac{4|\omega|}{\pi\sqrt{\omega^2-\mathbf k^2}}
\Theta(\omega^2-\mathbf k^2).
\label{eq:dirac-spectral-density}
\end{equation}
Here $\Theta$ is the Heaviside step function. The spectrum has continuum thresholds at $\omega=\pm|\mathbf k|$.
At fixed momentum and finite source amplitudes, the regular massless
zero-temperature solutions satisfy
\begin{equation*}
\lim_{|\omega|\to\infty}G^R(\mathbf k,\omega)
=-i\mathbf1_4,\qquad
\lim_{|\omega|\to\infty}A(\mathbf k,\omega)=\frac4\pi .
\end{equation*}
We impose the first limit as a renormalization condition on the full
retarded Green matrix at each momentum. The nonzero asymptotic value
of $A$ precludes the integrated spectral-weight sum rule for a
canonical electron. We therefore compare spectral line shapes at fixed
source normalization.

\subsubsection{Dirac spectrum}
\label{subsec:thermal-prescription}
\label{subsec:source-dependent-spectra}

At finite temperature the $m_\psi=0$ probe propagates in the black-brane
geometry of Section~\ref{subsec:tilting-background-new}. After removing
the common infalling factor $f^{-i\omega_+/(4\pi T)}$, the amplitudes
near the future horizon satisfy
\begin{equation*}
R=-iJ+O\!\left(\sqrt{1-u/u_H}\right).
\end{equation*}
The common factor cancels in $RJ^{-1}$, so the radial Green matrix
in Eq.~\eqref{eq:common-untilted-radial-flow} approaches
$-i\mathbf1_4$ at the horizon.

\begin{figure}[!htbp]
\centering
\includegraphics[width=.65\linewidth]{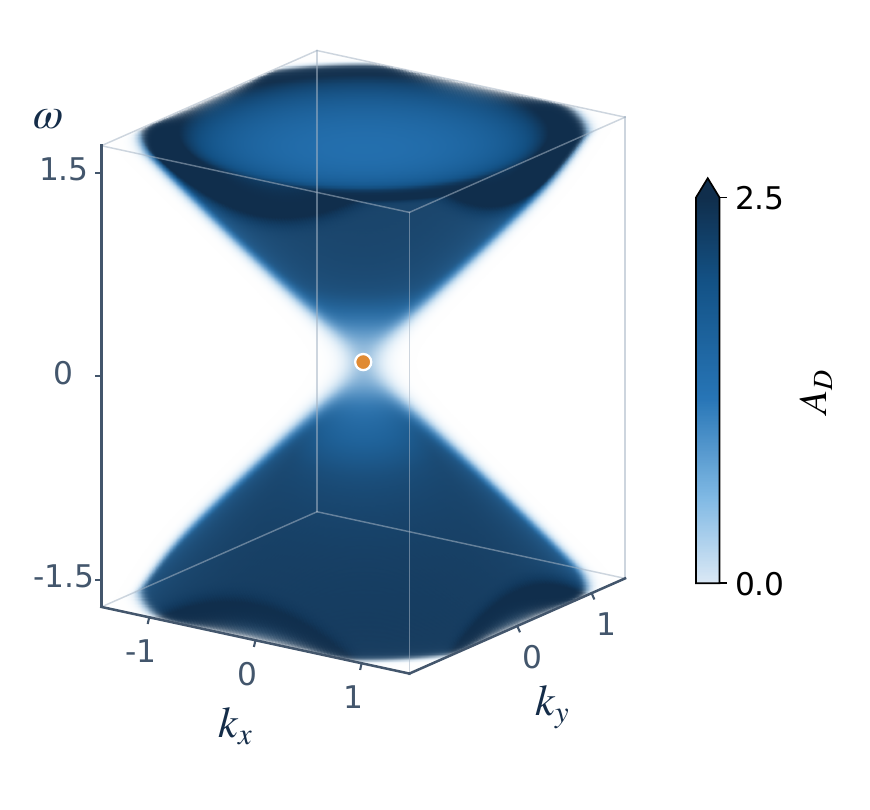}\par\medskip
\includegraphics[width=\linewidth]{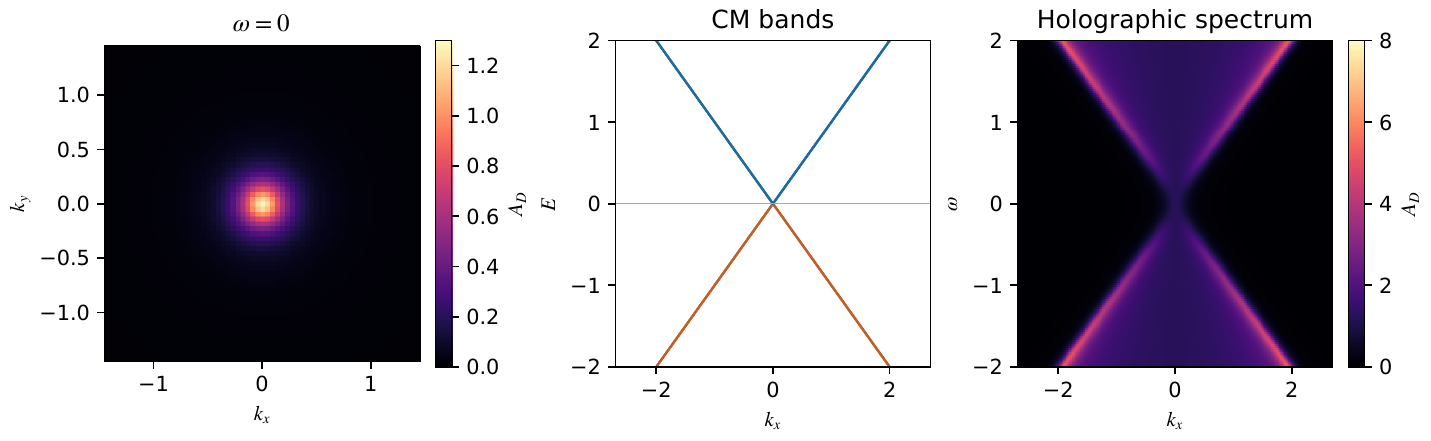}
\caption{Dirac spectral density at $S_{\rm int}=0$, $T=0.1$, and $\eta=0.02$.
The upper panel shows $A_D$ at $k_z=0$. White regions may retain finite
spectral weight. The dot marks the zero-temperature Dirac node.
The lower panels show the $\omega=0$ slice, the doubly degenerate
condensed-matter (CM) bands of $H_D$ at $m=0$, and the holographic
spectrum along $k_x$, from left to right.}
\label{fig:D-spectral-cloud}
\end{figure}

At finite $T$ and $\eta$, the spectral features near the Dirac thresholds
broaden (Fig.~\ref{fig:D-spectral-cloud}). Rotational invariance makes
the cuts along all three momentum axes equivalent.

\FloatBarrier

\subsection{T-breaking Weyl model}

\subsubsection{Axial-vector and scalar couplings}
\label{subsec:T-action-new-v2}

The real external axial one-form $B_M$ controls the magnetic splitting,
and the real scalar $\Phi$ controls the flavor-mixing mass.
We absorb the coupling constant into $B_M$. With
$B_{\underline A}=E_{\underline A}{}^M B_M$, the interaction is
\begin{equation}
S_{\rm int}^{T}=-\int d^5x\sqrt{-g}\,\bar\Psi
\left[B_{\underline A}(\rho_0\otimes\Gamma^{\underline A})
+g_M\Phi(\rho_x\otimes\mathbf1_4)\right]\Psi .
\label{eq:T-completed-order-action}
\end{equation}
The factor $\rho_z$ in the Dirac adjoint gives the axial coupling
opposite signs for the two flavors.
For real sources, multiplying either interaction vertex on the left by
$\rho_z\otimes\Gamma^{\underline t}$ gives a Hermitian matrix.
The fermions carry no gauge charge, so $B_M$ enters only through the interaction.

We prescribe the homogeneous profiles
\begin{equation}
B_M dx^M=B_x\,dx,\qquad
\Phi=\phi_su,\qquad M=g_M\phi_s .
\label{eq:T-source-orders}
\end{equation}
The scalar Yukawa coupling $g_M$ and the UV source $\phi_s$ of $\Phi$
set the mixing scale $M$.
Both $B_x$ and $M$ have energy dimension one, and
$B_{\underline x}=uB_x$. The scalar relation $\Delta_\Phi(\Delta_\Phi-4)=m_\Phi^2=-3$
gives $\Delta_\Phi=3$ in standard quantization and the leading near-boundary behavior
$\Phi\sim\phi_su$ for $L=1$~\cite[Appendix~B]{iqbal2009real}.

Under the bulk transformations in Eqs.~\eqref{eq:TP-bulk-final-new} and~\eqref{eq:bulk-coordinate-symmetries},
the fixed spatial axial source is $\cT$ odd and $\cP$ even, while the
scalar mixing is even under both. These prescribed profiles give the
interaction matrix
\begin{equation}
\mathcal V_T=u\left[B_x(\rho_0\otimes\Gamma^{\underline x})+M(\rho_x\otimes\mathbf1_4)\right].
\label{eq:T-action-vertex-s4}
\end{equation}
In the boundary basis, the $\cT$-breaking axial coupling and scalar mixing
contribute $-B_x\rho_0\otimes\sigma_x+M\rho_x\otimes\sigma_0$.
Together with the spatial kinetic term they reproduce $H_T$
in Eq.~\eqref{eq:T-full-pauli-new} for $b_T=B_x$ and $m_T=M$.

\subsubsection{Zero-temperature Green function}
\label{subsec:T-green-new-v2}

Eliminating $R_T$ gives the second-order equation
\eqref{eq:T-second-order-s4}.
The regular source solutions decay as $e^{-u d_+^T}$ and $e^{-u d_-^T}$, with
\begin{equation}
d_\pm^T(\mathbf k,\omega)=
\sqrt{k_y^2+k_z^2+
\left(\sqrt{k_x^2+M^2}\mp B_x\right)^2-\omega_+^2},
\qquad \operatorname{Re}d_\pm^T>0 .
\label{eq:T-radial-decay-roots-s4}
\end{equation}
For $k_x^2+M^2>0$, the signs on $d_\pm^T$ label the two blocks
in Eq.~\eqref{eq:T-cm-exact-coefficients}.
Reversing $B_x$ interchanges the two radial exponents.
Evaluating the inverse square root in Eq.~\eqref{eq:common-untilted-green}
in the physical $\rho\otimes\sigma$ basis gives
\begin{equation}
G_T^R(\mathbf k,\omega)
=-(\omega_+\mathbf1_4+H_T)
\left[\frac{d_+^T+d_-^T}{2d_+^T d_-^T}\mathbf1_4
+\frac{2B_x(k_x\rho_z\otimes\sigma_0+M\rho_x\otimes\sigma_x)}
{d_+^T d_-^T(d_+^T+d_-^T)}\right].
\label{eq:T-analytic-Green-new-v2}
\end{equation}
Setting $B_x=M=0$ recovers
Eq.~\eqref{eq:dirac-explicit-green-s4}.

The regulated spectral density is
\begin{equation}
A_T(\mathbf k,\omega)=\frac2\pi\operatorname{Im}
\left[\omega_+\left(\frac1{d_+^T(\mathbf k,\omega)}
+\frac1{d_-^T(\mathbf k,\omega)}\right)\right].
\label{eq:T-regulated-spectral-density}
\end{equation}
At $M=0$, the continuum thresholds form two cones centered at $k_x=\pm B_x$,
as in the spatial-vector model with SS quantization~\cite[Eq.~(4.10)]{sukrakarn2024meanfield}.
With SA quantization, a spatial polar vector coupling the two flavors
produces a flat-band pole between the cones~\cite[Eq.~(4.11)]{sukrakarn2024meanfield}.
This pole is absent for the axial coupling.
As $\eta\to0^+$, the continuum thresholds occur where either radicand
in Eq.~\eqref{eq:T-radial-decay-roots-s4} vanishes.
For $|B_x|>|M|$, the two zero-frequency nodes are
\begin{equation}
\mathbf k_\pm=(\pm k_0,0,0),\qquad k_0=\sqrt{B_x^2-M^2}.
\label{eq:T-Weyl-nodes-from-Green-new-v2}
\end{equation}
Both nodes lie in the sector $\tau=\sgn(B_x)$.
At $|B_x|=|M|\ne0$, they merge and the lower continuum threshold on
$k_y=k_z=0$ approaches zero quadratically:
\begin{equation*}
|\omega|=\sqrt{k_x^2+M^2}-|B_x|
=k_x^2/(2|B_x|)+O(k_x^4).
\end{equation*}
The limit $B_x=M=0$ instead recovers the linear Dirac node.

\subsubsection{Spectra}

\begin{figure}[!p]
\centering
\includegraphics[width=.52\linewidth]{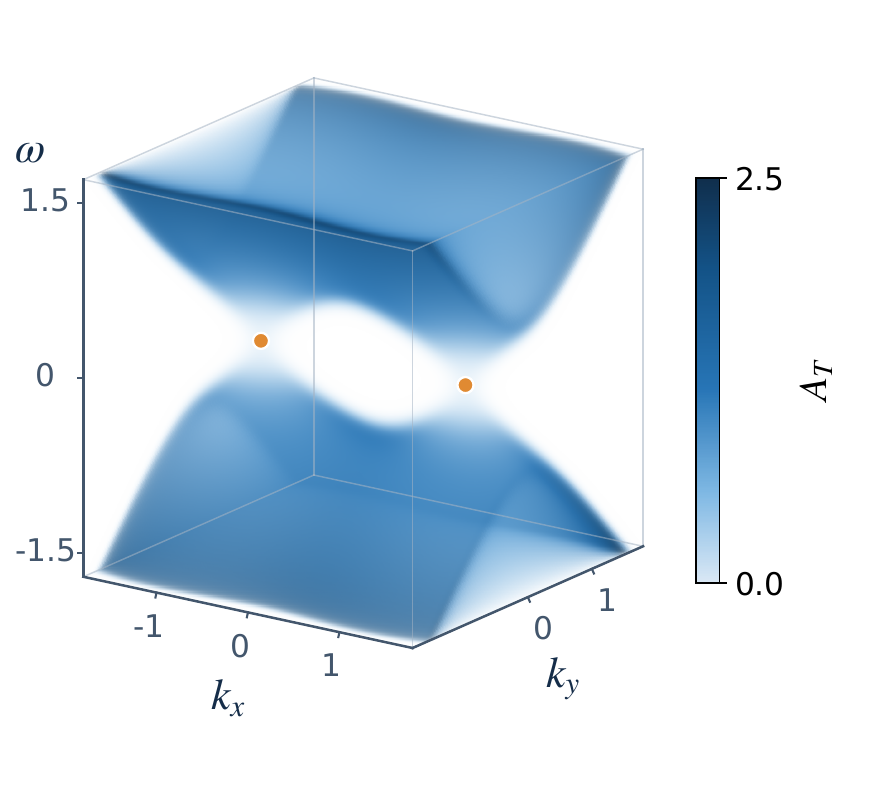}\par\smallskip
\includegraphics[width=\linewidth]{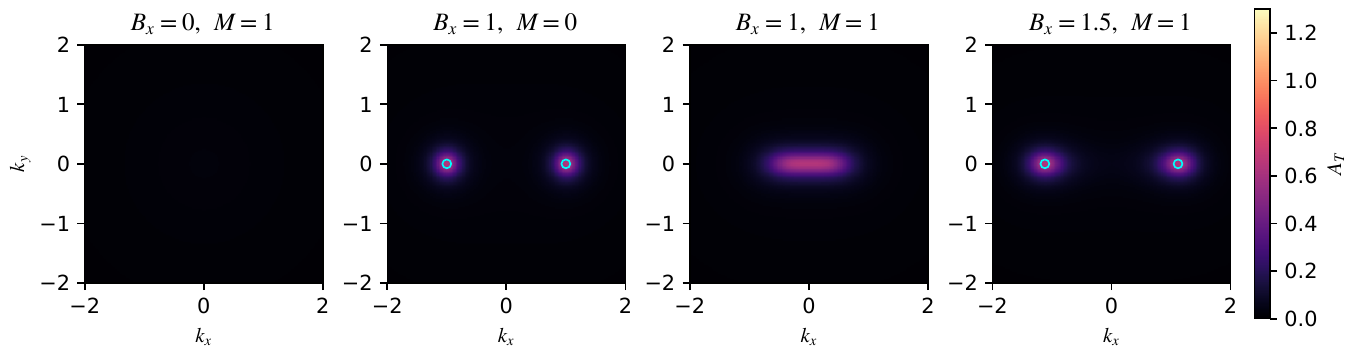}
\caption{T-breaking spectral density at $T=0.1$, $\eta=0.02$.
Top: $k_z=0$ for $B_x=1.5$, $M=1$. Bottom: zero-frequency maps
for the indicated sources. Cyan circles mark distinct Weyl nodes at $T=0$.}
\label{fig:T-spectral-cloud}\label{fig:T-source-maps}
\end{figure}

\begin{figure}[!p]
\centering
\includegraphics[width=.94\linewidth]{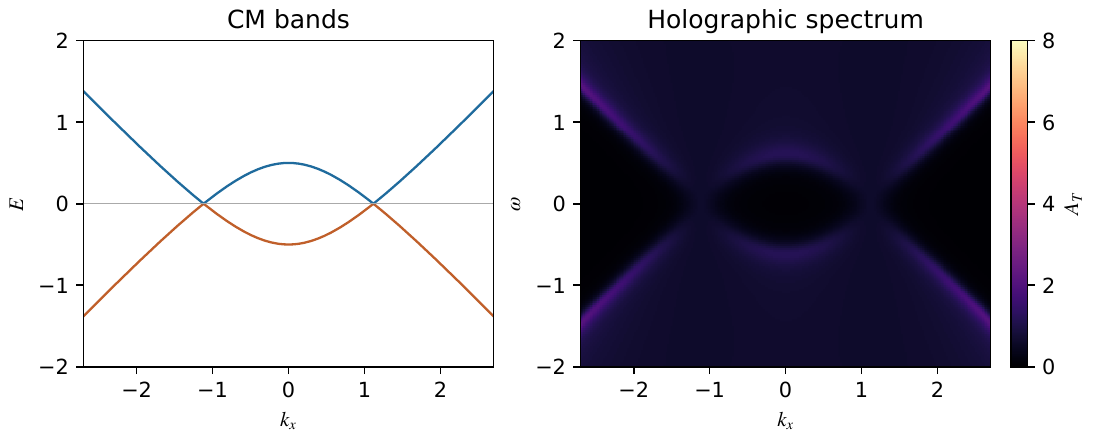}
\caption{The two middle bands of $H_T$ (left) and the holographic
spectrum at $T=0.1$, $\eta=0.02$ (right) for $B_x=1.5$, $M=1$ and
$k_y=k_z=0$.}
\label{fig:T-spectral-comparison}
\end{figure}

The zero-frequency maps in Fig.~\ref{fig:T-spectral-cloud} show the
suppression of low-energy weight by the scalar and the separation of
two inversion-related nodes by the axial source.
At finite temperature, spectral weight extends across the zero-temperature
thresholds set by the two middle bands of $H_T$, as seen along the
$k_x$ axis in Fig.~\ref{fig:T-spectral-comparison}.

\FloatBarrier

\subsection{P-breaking Weyl model}

\subsubsection{Two-form coupling and \texorpdfstring{$k_xk_y$}{kx ky} mixing}
\label{subsec:P-action-new-v5}

We take a real massive two-form $\mathcal B_{MN}$ with intrinsic
inversion parity $-1$. Its spatial source $\mathcal B^{(s)}_{xy}=b_s\ne0$
breaks inversion and preserves time reversal.
\begin{samepage}
With only the $xy$ component and its antisymmetric partner, the
tensor coupling in Eq.~\eqref{eq:explicit-covariant-tensor-action} reduces to
\begin{equation}
S_{\mathcal B}=ig_B\int d^5x\sqrt{-g}\,
\mathcal B_{\underline{xy}}\bar\Psi
(\rho_y\otimes\Gamma^{\underline{xy}})\Psi .
\label{eq:P-completed-order-action}
\end{equation}
\end{samepage}
This interaction is Hermitian with the Dirac adjoint of
Eq.~\eqref{eq:signed-flavor-frames}.

We prescribe a real massive two-form with a second-order field
equation~\cite{lyi1999holographic,rodgers2021nodal}, without imposing
the self-duality constraint associated with the boundary tensor
bilinears~\cite{liu2021improved}.
We choose $m_{\mathcal B}^2=1$. The relation
$m_{\mathcal B}^2=(\Delta_{\mathcal B}-2)^2$ gives the standard
dimension $\Delta_{\mathcal B}=3$. Near the boundary, the coordinate
and tangent components obey
\begin{equation}
\mathcal B_{xy}=\frac{b_s}{u}+O(u\log u),\qquad
\mathcal B_{\underline{xy}}=u^2\mathcal B_{xy}
=b_su+O(u^3\log u),\qquad B_{xy}=g_Bb_s .
\label{eq:P-tensor-source-orders}
\end{equation}
The source amplitude $B_{xy}$ has energy dimension one, as does $b_P$
in the condensed-matter Hamiltonian.

A real scalar $Q$, even under both discrete symmetries, generates the
$k_xk_y$ mixing through a derivative coupling. On the homogeneous background,
the material directions~\cite{alberte2016solid} defined in
Eq.~\eqref{eq:material-translation-definition} coincide with the spatial
translations $\xi_i=\partial_i$. These are commuting Killing vectors.
In our coframe, their spinorial Lie derivatives
$\mathcal L_i^K\equiv\mathcal L^K_{\xi_i}$~\cite{ortin2002lie}
reduce to $\partial_i$ on both $\Psi$ and $\bar\Psi$
by Eq.~\eqref{eq:explicit-kosmann-completion}.
The normalization factors $n_i=u$ remain outside the derivatives
because $u\partial_i$ is not a Killing vector.
The coupling to $Q$ is
\begin{align}
S_Q=-\frac{g_Q}{2}\int d^5x\sqrt{-g}\,Q n_xn_y
\bigl[&(\mathcal L_x^K\bar\Psi)(\rho_x\otimes\mathbf1_4)(\mathcal L_y^K\Psi)
\nonumber\\
&+(\mathcal L_y^K\bar\Psi)(\rho_x\otimes\mathbf1_4)(\mathcal L_x^K\Psi)\bigr].
\label{eq:P-completed-derivative-action}
\end{align}
The total interaction is $S_{\rm int}^{P}=S_{\mathcal B}+S_Q$.
The coupling $g_Q$ absorbs the fixed scale of the derivative interaction.
We hold the metric, material coordinates and $Q$ fixed in the fermion
variation. For periodic or decaying spatial variations, homogeneity and
$\nabla_M\xi_i^M=0$ permit integration by parts.
The two derivative orderings give
$\partial_x\partial_y+\partial_y\partial_x\mapsto-2k_xk_y$,
canceling the factor $1/2$ in Eq.~\eqref{eq:P-completed-derivative-action}.
With $n_xn_y=u^2$, the interaction matrix in
Eq.~\eqref{eq:action-radial-generator} is
\begin{equation}
\mathcal V_Q=g_QQu^2k_xk_y(\rho_x\otimes\mathbf1_4).
\label{eq:P-derivative-action-variation}
\end{equation}
Since the derivatives are tangent to surfaces of constant $u$,
the variation produces no radial boundary term.

For $m_Q^2=5$, standard quantization gives $\Delta_Q=5$ and
\begin{equation}
Q=\frac{q_s}{u}+O(u^3),\qquad M_{xy}=g_Qq_s .
\label{eq:P-Q-source-order}
\end{equation}
The mixing coefficient $M_{xy}$ has units of inverse energy.
For the prescribed profile $Q=q_s/u$, the factors $n_x=n_y=u$ give
$g_QQn_xn_y=M_{xy}u$ exactly. At fixed momentum, the resulting
coefficient in the rescaled radial equation remains bounded near the
boundary and leaves the $m_\psi=0$ source and response powers unchanged.
A dynamical treatment of the source for this dimension-five operator
would require UV renormalization and a backreacted
solution~\cite{vanrees2011irrelevant}.

At zero and finite temperature, the prescribed profiles
$\mathcal B_{xy}=B_{xy}/(g_Bu)$ and $Q=M_{xy}/(g_Qu)$ give the interaction matrix
\begin{equation}
\mathcal V_P=u\left[-iB_{xy}(\rho_y\otimes\Gamma^{\underline{xy}})
+M_{xy}k_xk_y(\rho_x\otimes\mathbf1_4)\right].
\label{eq:P-action-vertex-s4}
\end{equation}
In the boundary basis, the $\cP$-breaking tensor coupling and the
symmetry-even mixing contribute
$B_{xy}\rho_y\otimes\sigma_z+M_{xy}k_xk_y\rho_x\otimes\sigma_0$.
Together with the spatial kinetic term they reproduce $H_P$
in Eq.~\eqref{eq:P-full-pauli-new} for $b_P=B_{xy}$, $m_P=M_{xy}$ and $m_0=0$.

\subsubsection{Zero-temperature Green function}
\label{subsec:P-green-new-v5}

Eliminating $R_P$ gives Eq.~\eqref{eq:P-second-order-s4}.
The regular source solutions decay
as $e^{-u d_+^P}$ and $e^{-u d_-^P}$, where
\begin{equation}
d_\pm^P(\mathbf k,\omega)=
\sqrt{k_z^2+M_{xy}^2k_x^2k_y^2+(k_\perp\mp B_{xy})^2
-\omega_+^2},\qquad \operatorname{Re}d_\pm^P>0 .
\label{eq:P-radial-decay-roots-s4}
\end{equation}
For $k_\perp>0$, the signs on $d_\pm^P$ label the two blocks in
Eq.~\eqref{eq:P-cm-exact-coefficients}.
For $m_0=0$, evaluating Eq.~\eqref{eq:common-untilted-green} gives
\begin{equation}
G_P^R(\mathbf k,\omega)
=-(\omega_+\mathbf1_4+H_P)
\left[\frac{d_+^P+d_-^P}{2d_+^P d_-^P}\mathbf1_4
+\frac{2B_{xy}\rho_x\otimes(k_x\sigma_y-k_y\sigma_x)}
{d_+^P d_-^P(d_+^P+d_-^P)}\right].
\label{eq:P-full-Green-new-v5}
\end{equation}
The full matrix is regular at $k_\perp=0$ for $\eta>0$.

The regulated spectral density is
\begin{equation}
A_P(\mathbf k,\omega)=\frac2\pi\operatorname{Im}
\left[\omega_+\left(\frac1{d_+^P(\mathbf k,\omega)}
+\frac1{d_-^P(\mathbf k,\omega)}\right)\right].
\label{eq:P-regulated-spectral-density}
\end{equation}
At $M_{xy}=0$, the spectral density agrees up to normalization with
that of the spatial two-form model with SA quantization~\cite[Eq.~(4.15)]{sukrakarn2024meanfield}.
As $\eta\to0^+$, the zeros of $d_\pm^P$ in
Eq.~\eqref{eq:P-radial-decay-roots-s4} determine the continuum thresholds.
For $B_{xy}M_{xy}\ne0$, the $k_xk_y$ mixing leaves four zero-frequency
nodes on the ring $k_z=0$, $k_\perp=|B_{xy}|$,
\begin{equation}
\mathbf k_x^\pm=(\pm|B_{xy}|,0,0),\qquad
\mathbf k_y^\pm=(0,\pm|B_{xy}|,0).
\label{eq:P-global-nodes}
\end{equation}
All four nodes lie in the sector $\tau=\sgn(B_{xy})$.
At each node the noncrossing sector
has zero-frequency radial decay rate $2|B_{xy}|$.
For $M_{xy}=0$ and $B_{xy}\ne0$, the spectrum has a nodal ring.
For $B_{xy}=0$, it has a Dirac node at the origin.

The symmetry-even scalar coupling of Eq.~\eqref{eq:T-completed-order-action}
realizes the constant mass $m_0$ through the additional action
\begin{equation}
\delta S=-\int d^5x\sqrt{-g}\,g_M\Phi\,
\bar\Psi(\rho_x\otimes\mathbf1_4)\Psi,
\qquad g_M\Phi=m_0u .
\label{eq:P-constant-scalar-deformation}
\end{equation}
Projection with Eq.~\eqref{eq:radial-slot-isometries} adds
$m_0\rho_x\otimes\sigma_0$ to both spatial kernels and preserves the
boundary pairing and UV powers. The same Green matrix thus applies
with $M_{xy}k_xk_y\to m_0+M_{xy}k_xk_y$ in each conserved sector.
Equations~\eqref{eq:P-constant-mass-nodes} and~\eqref{eq:P-constant-mass-jacobian}
give the nodes and their Jacobians with the parameters in
Eq.~\eqref{eq:bulk-comparison-parameter-dictionary}. At each node the
other sector retains its decay rate $2|B_{xy}|$.

\clearpage
\subsubsection{Spectra}

\begin{figure}[!htbp]
\centering
\includegraphics[width=.65\linewidth]{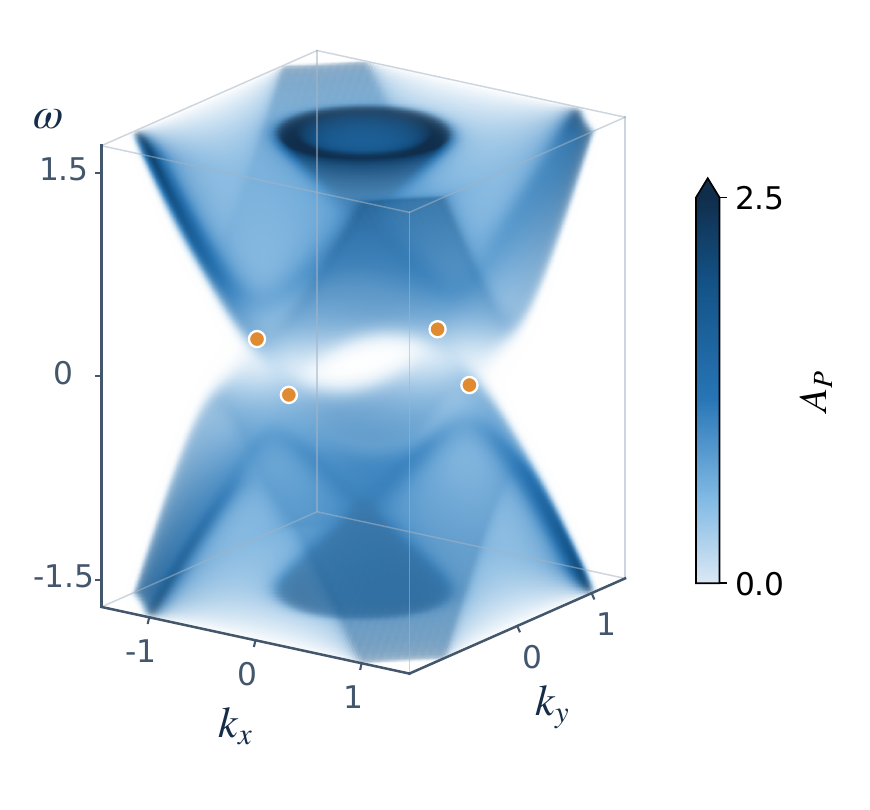}\par\medskip
\includegraphics[width=\linewidth]{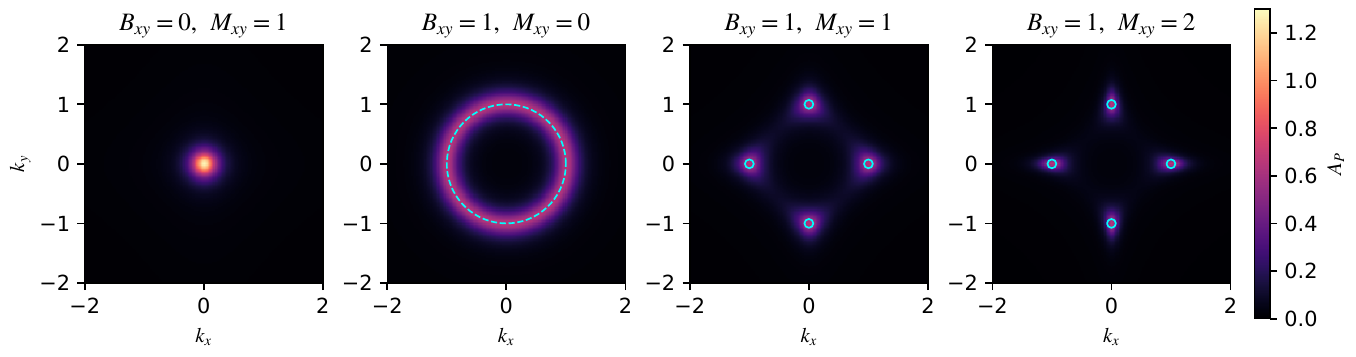}
\caption{P-breaking Weyl spectral density at $T=0.1$ and $\eta=0.02$.
Top: volume rendering on $k_z=0$ for $B_{xy}=1$ and $M_{xy}=1$.
Bottom: zero-frequency maps for the indicated sources, including the
tensor-only nodal ring. Cyan guides mark the zero-temperature ring
or Weyl nodes.}
\label{fig:P-spectral-cloud}\label{fig:P-source-maps}
\end{figure}

\begin{figure}[!htbp]
\centering
\includegraphics[width=\linewidth]{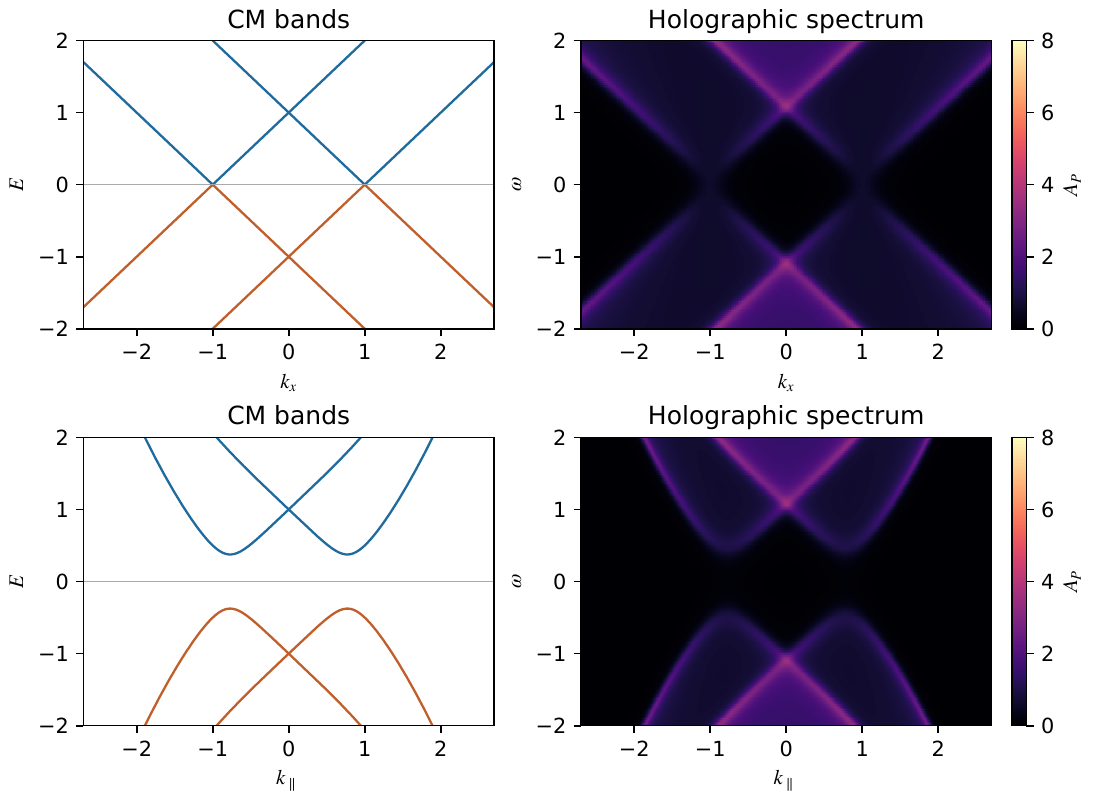}
\caption{Bands of $H_P$ (left) and holographic spectra at $T=0.1$ and
$\eta=0.02$ (right) for $B_{xy}=1$ and $M_{xy}=1$. The cuts follow the
$k_x$ axis (top) and the diagonal $k_x=k_y=k_\parallel/\sqrt2$ (bottom)
in the $k_z=0$ plane.}
\label{fig:P-spectral-comparison}
\end{figure}

With only the two-form source, the low-frequency weight in
Fig.~\ref{fig:P-spectral-cloud} follows the zero-temperature ring.
Derivative mixing suppresses the weight between the axes, leaving four
regions near the zero-temperature nodes.
In Fig.~\ref{fig:P-spectral-comparison}, the $k_x$ cut passes through
two nodes, whereas the diagonal cut misses all four because the mixing
$M_{xy}k_\parallel^2/2$ vanishes only at the origin.

\FloatBarrier

\subsection{Spin-resolved spectra}
\label{subsec:thermal-spectral-response}

The total spectral density is even under $\mathbf k\to-\mathbf k$ in
both Weyl models. Resolving the spin distinguishes the two surviving
symmetries. Spin-resolved photoemission has probed the spin texture of
surface Fermi arcs in TaAs~\cite{Lv2015SpinTexture,Xu2016SpinPolarization}
and spin-polarized Weyl bands in ferromagnetic $\mathrm{Co}_2\mathrm{MnGa}$
films~\cite{Sumida2020Heusler}.

For a fixed spin axis $a$ in the laboratory, we sum over both flavors
and resolve the boundary spectral density into two spin channels,
\begin{equation}
\begin{aligned}
A_{\pm a}&=-\frac1\pi\operatorname{Im}\operatorname{Tr}\!\left[
\left(\rho_0\otimes\frac{\sigma_0\pm\sigma_a}{2}\right)G^R
\right],\\
A&=A_{+a}+A_{-a},\qquad A^{(a)}=A_{+a}-A_{-a}.
\end{aligned}
\label{eq:thermal-spin-spectrum}
\end{equation}
The difference $A^{(a)}$ is the spin component of the spectral
function~\cite{ZhangNagaosa2024Spectroscopy}. The corresponding spin
polarization is $A^{(a)}/A$ wherever $A>0$.

Inversion preserves spin, so $A_T^{(a)}$ is even in momentum.
Since $H_P^*=H_P^{\mathsf T}$ by Hermiticity, time reversal gives
$U_TH_P(-\mathbf k)^{\mathsf T}U_T^\dagger=H_P(\mathbf k)$.
Transposition preserves the Riccati equation~\eqref{eq:common-untilted-radial-flow},
the frequency $\omega_+$ and the infalling value $-i\mathbf1_4$.
The unique infalling solution for $\eta>0$ therefore satisfies
\begin{equation*}
G_P^R(\mathbf k,\omega)=U_T[G_P^R(-\mathbf k,\omega)]^{\mathsf T}U_T^\dagger .
\end{equation*}
Since $\sigma_y\sigma_a^{\mathsf T}\sigma_y=-\sigma_a$, momentum reversal
exchanges $A_{+a}$ and $A_{-a}$. Their difference $A_P^{(a)}$ is odd.

At $m_0=0$, changing the sign of $M_{xy}$ at fixed $B_{xy}$,
$\mathbf k$ and $\omega$ gives
\begin{equation*}
G_P^R(-M_{xy})=U[G_P^R(M_{xy})]^{\mathsf T}U^\dagger,
\qquad U=\rho_y\otimes\sigma_y .
\end{equation*}
The same transpose argument applies because $H_P$ obeys this relation.
Thus $A_P$ is even and $A_P^{(a)}$ is odd in $M_{xy}$. We choose
$k_{*x}k_{*y}\ne0$ because the mixing and hence $A_P^{(a)}$ vanish on either axis.

\begin{figure}[!htbp]
\centering
\includegraphics[width=.825\linewidth]{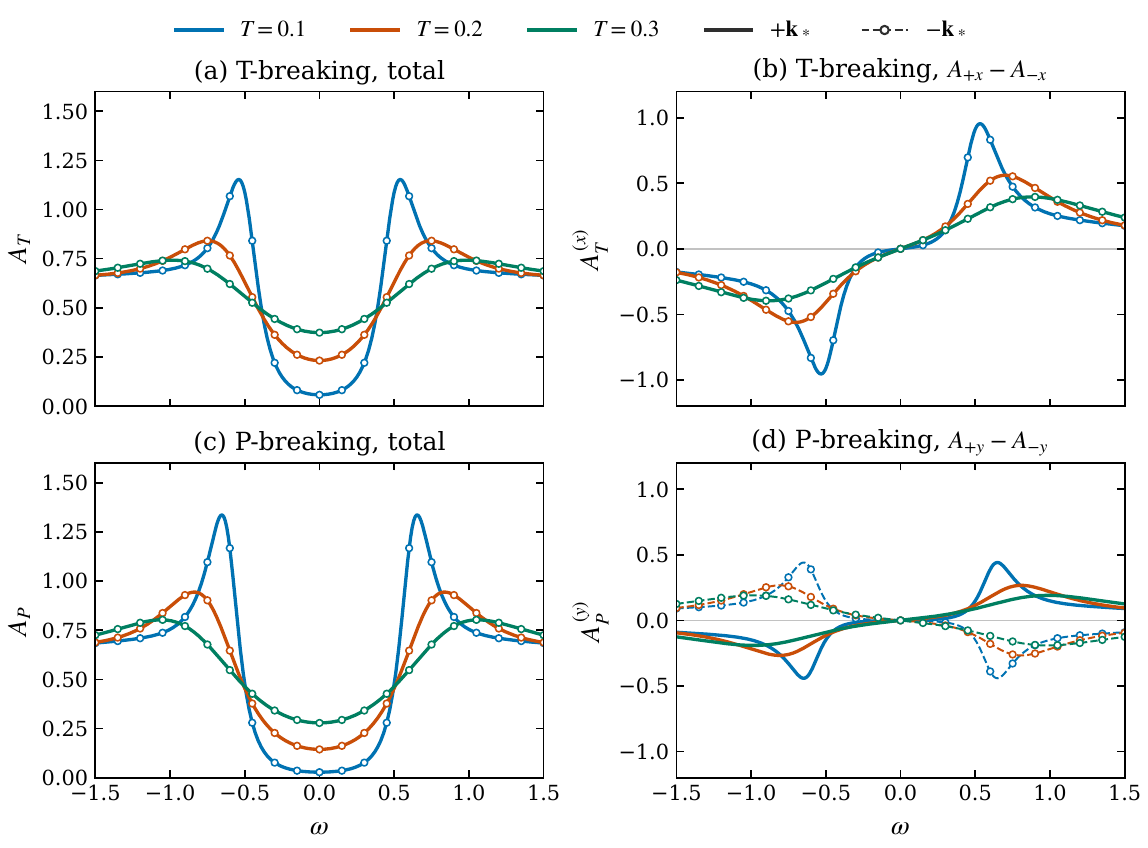}
\caption{Total spectral density $A$ (left) and spin difference $A^{(a)}$ (right)
at $\mathbf k_*=(k_0+0.5,0.1,0)$ (solid) and $-\mathbf k_*$ (dashed)
for $\eta=0.01$. The T-breaking model (top) has $a=x$, $B_x=1.5$, $M=1$,
$k_0=\sqrt{B_x^2-M^2}$. The P-breaking model (bottom) has $a=y$, $B_{xy}=1.5$,
$M_{xy}=1$, $m_0=0$, $k_0=|B_{xy}|$.}
\label{fig:thermal-spin-response}
\end{figure}

In Fig.~\ref{fig:thermal-spin-response} the total spectra at $\pm\mathbf k_*$
coincide in both models. Inversion leaves the $x$ spin difference unchanged
in the T-breaking model, whereas time reversal gives opposite signs for
the $y$ spin difference in the P-breaking model. A similar sign change
occurs in bulk TaAs for the measured $x$ spin polarization at opposite
$k_y$ and fixed $k_x$~\cite{Unzelmann2021TaAs}.

At fixed $\eta$, the maximum absolute values of both spin differences
in the plotted frequency range decrease as $T$ increases from $0.1$
to $0.3$.
\FloatBarrier

\subsection{Berry curvature and Weyl charge}
\label{subsec:continuum-green-topology}

Wang and Zhang related the Green-function winding of a two-dimensional
interacting insulator to its zero-frequency Chern number~\cite{wang2012simplified}.
The two calculations also agree
for a single holographic cone~\cite{seo2025tilted}.
Here we show that the winding of the full two-flavor Green function
at each isolated node equals the Chern number of the topological
Hamiltonian on an enclosing momentum sphere.

We use the source--response pairing of Sec.~\ref{subsec:holo-sym-new}
and the high-frequency normalization $G^R\to-i\mathbf1_4$ at fixed
momentum (Sec.~\ref{subsec:dirac-green-function}). At $T=m_\psi=0$,
the Matsubara continuation in
Eqs.~\eqref{eq:explicit-matsubara-continuation}
and~\eqref{eq:full-euclidean-positive-dressing} gives
$G_E(\mathbf k,0)=-\sgn H_X(\mathbf k)$ away from the nodes.
The topological Hamiltonian~\cite{wang2013topological} and the
projector onto its negative eigenspace are therefore
\begin{equation}
H_{\rm top}(\mathbf k)=-G_E(\mathbf k,0)^{-1}
=\sgn H_X(\mathbf k),\qquad
P_{\rm occ}(\mathbf k)=\frac{\mathbf1_4-H_{\rm top}(\mathbf k)}2 .
\label{eq:common-topological-hamiltonian}
\end{equation}

On a sufficiently small sphere $S^2$ about $\mathbf K$ in momentum space,
we take the outward orientation and use a local orthonormal basis $\{|n_a\rangle\}$ of the occupied
subspace to compute the Berry curvature and Chern number~\cite{wang2012gapless}
\begin{align}
\mathcal A_i^{\rm occ}
&=-i\sum_{a\in{\rm occ}}\langle n_a|\partial_i n_a\rangle,
&C_{\rm occ}&=\frac1{2\pi}\oint_{S^2}
\boldsymbol\Omega^{\rm occ}\cdot\mathrm d\mathbf S,\nonumber\\
\Omega_i^{\rm occ}
&=(\boldsymbol\nabla\times\boldsymbol{\mathcal A}^{\rm occ})_i
=-\frac i2\epsilon_{ijk}\operatorname{Tr}
\bigl(P_{\rm occ}[\partial_jP_{\rm occ},\partial_kP_{\rm occ}]\bigr).
\label{eq:occupied-projector-curvature}
\end{align}

In $(\nu,\mathbf k)$ space, let $\Sigma^3$ be a closed, outward-oriented
surface enclosing only $(0,\mathbf K)$. If $G_E$ is finite, smooth
and invertible on $\Sigma^3$, its winding is~\cite{volovik2007quantum}
\begin{equation}
N_3[G_E]=\frac1{24\pi^2}\int_{\Sigma^3}
\operatorname{Tr}\left[(G_E^{-1}\mathrm dG_E)^3\right].
\label{eq:green-three-form-definition}
\end{equation}
Here products of differential forms denote wedge products.
For the two holographic models, integrating over frequency gives
the occupied Berry curvature pointwise
(Appendix~\ref{app:node-winding}). For cyclic $(i,j,\ell)$,
\begin{equation}
\Omega_i^{\rm occ}(\mathbf k)=-\frac{1}{4\pi}
\int_{-\infty}^{\infty}\!\mathrm d\nu\,
\operatorname{Tr}\!\left[
G_E^{-1}\partial_\nu G_E
\left[G_E^{-1}\partial_j G_E,G_E^{-1}\partial_\ell G_E\right]\right].
\label{eq:full-frequency-curvature}
\end{equation}
Integrating over $S^2$ gives the winding as the Berry flux divided by $2\pi$.

Within each model all nodes lie in the same two-dimensional sector
of $H_X$, which can mix the two flavors. The occupied state in the
other sector extends smoothly through $\mathbf K$ and contributes
no net flux. In a smooth basis for the crossing sector,
Eq.~\eqref{eq:full-euclidean-positive-dressing} reduces to
\begin{equation*}
\left.G_E(\mathbf k,i\nu)\right|_{\rm sector}
=-\frac{i\nu\mathbf1_2+h(\mathbf k)}
{\sqrt{\nu^2+|\mathbf d(\mathbf k)|^2}},
\qquad \mathbf d(\mathbf K)=0 .
\end{equation*}
At fixed $\nu>0$ the denominator is stationary at $\mathbf K$.
The velocity matrix in Eq.~\eqref{eq:two-band-f-new} follows directly,
\begin{equation*}
-\nu\left.\partial_{k_i}
\bigl(\left.G_E(\mathbf k,i\nu)\right|_{\rm sector}\bigr)\right|_{\mathbf k=\mathbf K}
=\left.\partial_{k_i}h\right|_{\mathbf K}
=\begin{pmatrix}
V_{iz}&V_{ix}-iV_{iy}\\
V_{ix}+iV_{iy}&-V_{iz}
\end{pmatrix}.
\end{equation*}
On $S^2$ the crossing block of $H_{\rm top}$ is $h/|\mathbf d|$.
At a simple node the Jacobian of $\mathbf k\mapsto\mathbf d$ is
$V^{\mathsf T}$, so $\mathbf d/|\mathbf d|$ has degree $\sgn\det V$
on $S^2$. Equation~\eqref{eq:lower-band-chirality} then gives the same
charge as for a linear Weyl cone~\cite{elbistan2016numbers},
\begin{equation}
N_3=C_{\rm occ}=-\sgn\det V=-\chi .
\label{eq:local-weyl-charge}
\end{equation}
Away from the nodes the curvature is locally a curl. The flux $2\pi C_j$
through a sphere around each $\mathbf k_j$ fixes its divergence,
\begin{equation}
\nabla_{\mathbf k}\cdot\boldsymbol\Omega_X^{\rm occ}(\mathbf k)
=2\pi\sum_j C_j\,\delta^{(3)}(\mathbf k-\mathbf k_j),
\qquad X=T,P .
\label{eq:weyl-flux-sources}
\end{equation}

Both sectors contribute to the curvature away from the nodes.
Their momentum-dependent bases are treated in Appendix~\ref{app:node-winding}.

\subsubsection{T-breaking Weyl pair}
\label{subsec:T-topology-new-v2}

\begin{figure}[!htbp]
\centering
\includegraphics[width=.852\textwidth]{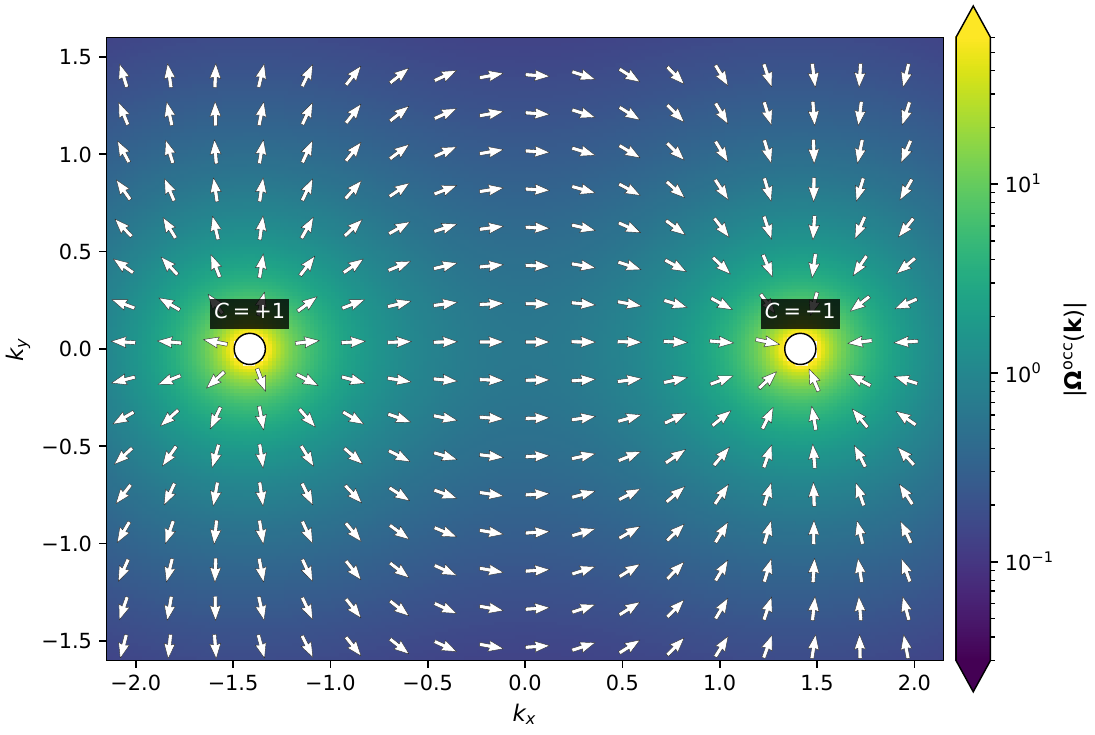}
\caption{Berry curvature of the occupied subspace in the T-breaking
Weyl model at $k_z=0$, $B_x=1.5$ and $M=0.5$. Color shows the magnitude
in inverse-square momentum units on a logarithmic scale. Arrows show
the in-plane direction. White circles mark the nodes. The Chern number
$C_{\rm occ}$ on a small sphere around each node is $+1$ on the left
and $-1$ on the right.}
\label{fig:T-Berry-vector-new-v2}
\end{figure}

For $|B_x|>|M|$, the two sectors in Eq.~\eqref{eq:T-analytic-Green-new-v2}
have $\mathbf d_\tau$ given by Eq.~\eqref{eq:T-cm-exact-coefficients}
with $b_T=B_x$ and $m_T=M$. The full projector gives the curvature
shown in Fig.~\ref{fig:T-Berry-vector-new-v2},
\begin{equation}
\boldsymbol\Omega_T^{\rm occ}(\mathbf k)
=-\frac12\sum_{\tau=\pm1}\frac{1}{|\mathbf d_\tau|^3}
\begin{pmatrix}
\tau\sqrt{k_x^2+M^2}-B_x\\[2pt]
\tau k_x k_y/\sqrt{k_x^2+M^2}\\[2pt]
\tau k_x k_z/\sqrt{k_x^2+M^2}
\end{pmatrix}.
\label{eq:T-occupied-curvature}
\end{equation}
At $k_x=M=0$ the sum is understood by continuity.

Both nodes $\mathbf k_\pm=\pm k_0\hat{\mathbf x}$ lie in the sector
$\tau=\sgn B_x$. Inversion relates them and reverses their charges,
\begin{equation}
V_\pm=\operatorname{diag}\bigl(\pm\sgn(B_x)v_x,1,1\bigr),
\qquad v_x=\sqrt{1-M^2/B_x^2},\qquad C_\pm=\mp\sgn B_x .
\label{eq:T-Berry-curvature-new-v2}
\end{equation}

\FloatBarrier

\subsubsection{P-breaking Weyl quartet}
\label{subsec:P-topology-new-v5}

\begin{figure}[!htbp]
\centering
\includegraphics[width=.835\textwidth]{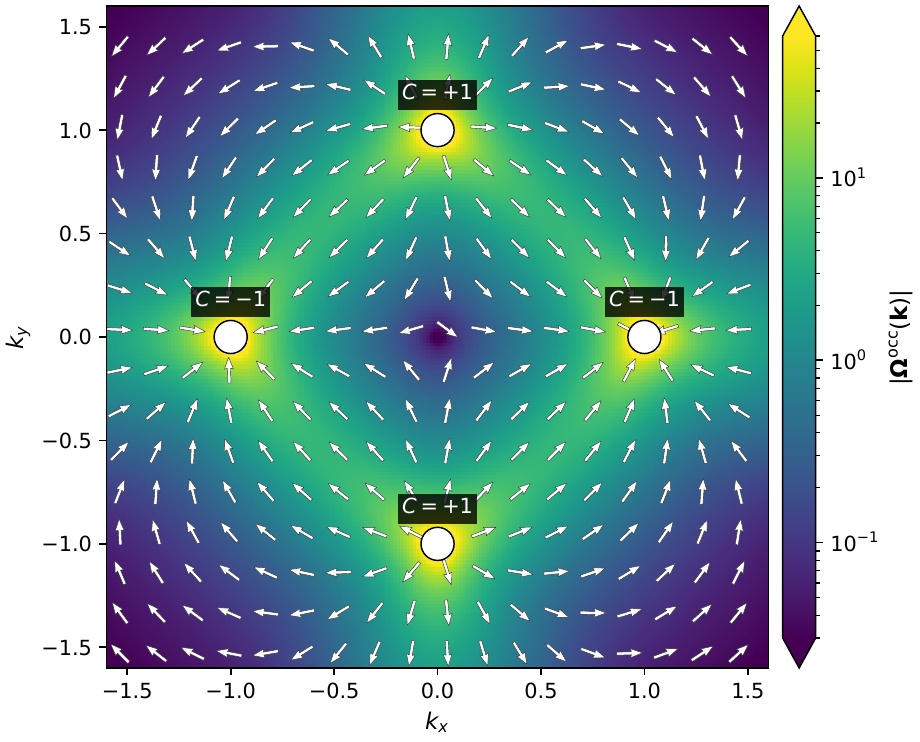}
\caption{Berry curvature of the occupied subspace in the P-breaking
Weyl model at $k_z=0$, $B_{xy}=M_{xy}=1$ and $m_0=0$. Color shows the
magnitude in inverse-square momentum units on a logarithmic scale.
Arrows show the in-plane direction. White circles mark the nodes.
The Chern number $C_{\rm occ}$ on a small sphere around each node is
$-1$ on the $k_x$ axis and $+1$ on the $k_y$ axis.}
\label{fig:full-projector-berry}
\end{figure}

For $m_0=0$ and $B_{xy}M_{xy}\ne0$, we use $\mathbf d_\tau$ in
Eq.~\eqref{eq:P-cm-exact-coefficients} with $b_P=B_{xy}$ and $m_P=M_{xy}$.
Summing both sectors of Eq.~\eqref{eq:P-full-Green-new-v5} gives
the curvature shown in Fig.~\ref{fig:full-projector-berry},
\begin{equation}
\boldsymbol\Omega_P^{\rm occ}(\mathbf k)
=-\frac{M_{xy}}2\sum_{\tau=\pm1}\frac{1}{|\mathbf d_\tau|^3}
\begin{pmatrix}
k_x(\tau k_x^2/k_\perp-B_{xy})\\[2pt]
k_y(B_{xy}-\tau k_y^2/k_\perp)\\[2pt]
\tau k_z(k_x^2-k_y^2)/k_\perp
\end{pmatrix}.
\label{eq:P-occupied-curvature}
\end{equation}
The curvature vanishes by continuity at $k_\perp=0$.

All four nodes lie in the sector $\tau=\sgn B_{xy}$. Differentiating
$\mathbf d_\tau$ at $\mathbf k_x^\pm$ and $\mathbf k_y^\pm$ gives
\begin{equation*}
V_{x,\pm}=\begin{pmatrix}
\pm1&0&0\\0&0&\mp M_{xy}B_{xy}\\0&1&0
\end{pmatrix},\qquad
V_{y,\pm}=\begin{pmatrix}
0&0&\mp M_{xy}B_{xy}\\\pm1&0&0\\0&1&0
\end{pmatrix}.
\end{equation*}
For both partners $\det V_{x,\pm}=-\det V_{y,\pm}=B_{xy}M_{xy}$.
Time reversal pairs nodes of equal charge on each axis,
\begin{equation}
C_{x,\pm}=-C_{y,\pm}=-\sgn(B_{xy}M_{xy}).
\label{eq:P-signed-charges}
\end{equation}
The net flux through a surface enclosing all four nodes vanishes.

Reversing $M_{xy}$ reverses the curvature and all four charges.
The node positions, thresholds and total spectral density are unchanged
because only $M_{xy}^2$ enters Eqs.~\eqref{eq:P-radial-decay-roots-s4}
and~\eqref{eq:P-regulated-spectral-density}. A nonzero spin difference
distinguishes the two signs (Sec.~\ref{subsec:thermal-spectral-response}).
A continuous sign change passes through the nodal ring at $M_{xy}=0$,
where a surface can no longer isolate a single node.
\FloatBarrier

\section{Tilt deformations and topological stability}
\label{sec:tilted-models}

In the strict type-I regime, the tilts constructed here preserve the
occupied projector pointwise away from the nodes.
The symmetry-preserving scalar mixing $m_0$ can change the projector
and the local Berry curvature while the nodes retain their charges
until they merge.

\subsection{Tilt and the surviving symmetry}
\label{subsec:tilt-symmetry}

For either comparison Hamiltonian of Section~2, the simplest tilt
comes from an even scalar shift of all four bands,
\begin{equation}
H_X(\mathbf k)\longmapsto H_X(\mathbf k)+d_0(\mathbf k)\mathbf1_4,
\qquad d_0(-\mathbf k)=d_0(\mathbf k).
\label{eq:cm-scalar-tilt-reference}
\end{equation}
Each block has energies $E_\pm=d_0\pm|\mathbf d|$. The shifts in
Section~\ref{subsec:tilt-completions} are common to both bands within
each sector but can differ between sectors.
A real $d_0\mathbf1_4$ preserves eigenspaces and node
momenta~\cite{soluyanov2015type,seo2025tilted}. It shifts the crossing
energy at $\mathbf K$ by $d_0(\mathbf K)$ and induces a tilt
$\boldsymbol\zeta_{\mathbf K}=\boldsymbol\nabla_{\mathbf k}d_0|_{\mathbf K}$.
Since $d_0$ is even, partner nodes have equal energies, but the two
pairs in the P-breaking quartet can have different energies.

More generally, the surviving symmetry relates states of equal energy
at $\mathbf k$ and $-\mathbf k$. The partner nodes therefore have the
same principal velocities and opposite tilts,
$\boldsymbol\zeta_{-\mathbf K}=-\boldsymbol\zeta_{\mathbf K}$. Inversion pairs opposite
chiralities and time reversal pairs equal chiralities, so chirality
alone does not fix the sign of the tilt. The bulk couplings below
keep the common crossing energy at zero.

\subsection{Local dispersion and fermion frames}
\label{subsec:weyl-tilting-new}

\begin{figure}[htbp]
\centering
\includegraphics[width=\textwidth]{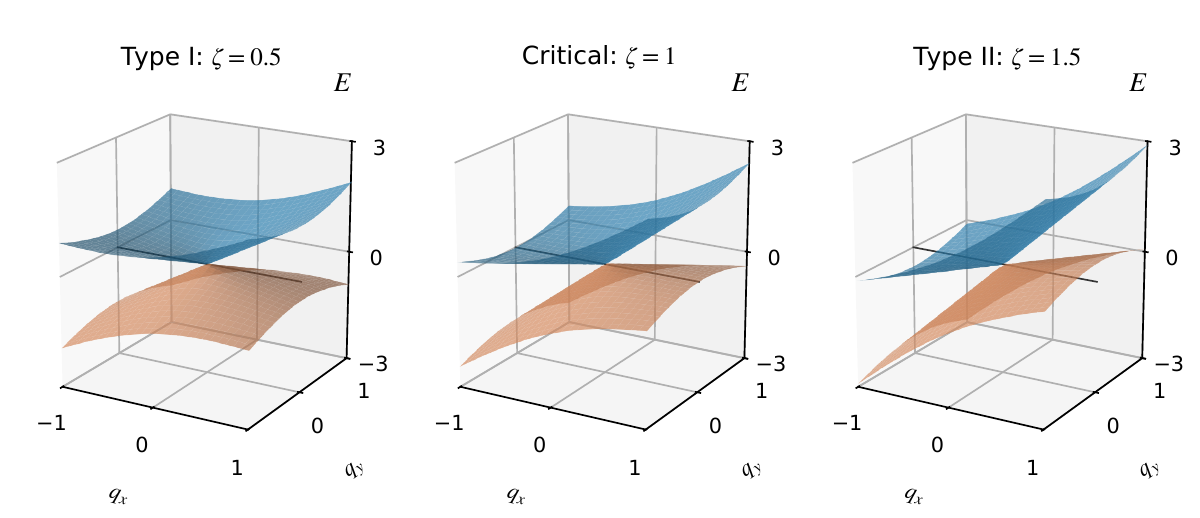}
\caption{Local bands $E_\pm=\zeta q_x\pm\sqrt{q_x^2+q_y^2}$ in the
$q_z=0$ plane for an isotropic cone with
$\boldsymbol\zeta_{\mathbf K}=\zeta\hat{\mathbf x}$.}
\label{fig:local-tilt-types}
\end{figure}

At a node $\mathbf K$ with crossing energy $\omega_\star$, a scalar term
$\boldsymbol\zeta_{\mathbf K}\cdot\mathbf q\,\mathbf1_2$ tilts the
crossing in Eq.~\eqref{eq:two-band-f-new}. The dimensionless vector
$\boldsymbol\zeta_{\mathbf K}$ is the tilt velocity in units of the
reference Fermi velocity $v$~\cite{seo2025tilted}. The dispersion is
\begin{equation}
E_\pm(\mathbf K+\mathbf q)=\omega_\star+
\boldsymbol\zeta_{\mathbf K}\cdot\mathbf q\pm|V^{\mathsf T}\mathbf q|+O(q^2).
\label{eq:axial-vielbein-local-H-new}
\end{equation}
The node type is determined by the maximum ratio of the absolute
projected tilt velocity to the slope of the untilted upper band in
the same direction~\cite{soluyanov2015type,tchoumakov2016magnetic},
\begin{equation}
\max_{\mathbf q\ne0}
\frac{|\boldsymbol\zeta_{\mathbf K}\cdot\mathbf q|}{|V^{\mathsf T}\mathbf q|}
=\sqrt{\boldsymbol\zeta_{\mathbf K}^{\mathsf T}(VV^{\mathsf T})^{-1}\boldsymbol\zeta_{\mathbf K}}
\begin{cases}<1,&\text{type I},\\=1,&\text{critical},\\>1,&\text{type II}.
\end{cases}
\label{eq:tilt-strength-general-new}
\end{equation}
Figure~\ref{fig:local-tilt-types} illustrates the isotropic limit.

Let $e_{\mathbf K}$ denote the effective inverse vielbein at the Weyl
node $\mathbf K$, with components $e_{\underline a}{}^\mu$.
Near the node, the two-component spinor $\psi$ obeys~\cite{volovik2021type,nissinen2018tetrads}
\begin{equation}
\begin{gathered}
\left[e_{\underline t}{}^\mu q_\mu\mathbf1_2+
\begin{pmatrix}
e_{\underline z}{}^\mu q_\mu&
(e_{\underline x}{}^\mu-ie_{\underline y}{}^\mu)q_\mu\\
(e_{\underline x}{}^\mu+ie_{\underline y}{}^\mu)q_\mu&
-e_{\underline z}{}^\mu q_\mu
\end{pmatrix}\right]\psi=0,\\
e_{\mathbf K}=
\begin{pmatrix}1&\boldsymbol\zeta_{\mathbf K}^{\mathsf T}\\0&V^{\mathsf T}\end{pmatrix},
\qquad q_\mu=(-(\omega-\omega_\star),\mathbf q).
\end{gathered}
\label{eq:tilted-boundary-vielbein-new}
\end{equation}
Rows label tangent directions and columns label coordinates.
The determinant $\det e_{\mathbf K}=\det V$ has sign $\chi$ and
remains nonzero at critical tilt and in the type-II regime.

The surviving symmetry equates the squared band splittings at opposite
momenta, so $V_+V_+^{\mathsf T}=V_-V_-^{\mathsf T}$.
The two nodes thus share the positive-definite square root
$S=(VV^{\mathsf T})^{1/2}$. Appendix~\ref{app:local-boundary-controls}
factors out the chirality sign to obtain the partner vielbeins
$e_\pm=e\pm e^{(5)}$ with spatial block $S$.
The inverse vielbein in Eq.~\eqref{eq:tilted-boundary-vielbein-new}
determines the characteristic metric of the Weyl equation~\cite{volovik2021type,nissinen2018tetrads}
\begin{align}
g_{\mathrm{bdy}}^{\mu\nu}(\boldsymbol\zeta_{\mathbf K})
&=e_{\mathbf K}^{\mathsf T}\eta e_{\mathbf K}
=\begin{pmatrix}-1&-\boldsymbol\zeta_{\mathbf K}^{\mathsf T}\\
-\boldsymbol\zeta_{\mathbf K}&S^2-
\boldsymbol\zeta_{\mathbf K}\boldsymbol\zeta_{\mathbf K}^{\mathsf T}\end{pmatrix},\nonumber\\
ds_{\mathrm{bdy}}^2(\boldsymbol\zeta_{\mathbf K})
&=-dt^2+(d\mathbf x-\boldsymbol\zeta_{\mathbf K}dt)^{\mathsf T}
S^{-2}(d\mathbf x-\boldsymbol\zeta_{\mathbf K}dt).
\label{eq:sector-boundary-metrics}
\end{align}
Here $\eta=\operatorname{diag}(-1,1,1,1)$ acts on the boundary tangent space.
The null condition $g_{\mathrm{bdy}}^{\mu\nu}q_\mu q_\nu=0$ gives
$(\omega-\omega_\star-\boldsymbol\zeta_{\mathbf K}\cdot\mathbf q)^2
=|S\mathbf q|^2$.
Chirality drops out of this quadratic form. At the partner node the tilt
reverses, so $g_{\mathrm{bdy}}^{ti}$ changes sign in the same laboratory
coordinates. Each node thus has its own characteristic cone on the
common gravitational background. Since $g_{\mathrm{bdy}}^{tt}=-1$ for every tilt,
constant-time slices remain spacelike even in the type-II regime.

A common boundary tilt can be extended into an AdS
metric~\cite{moradpouri2023holographic}. Probe fermion Green functions
on a tilted AdS background have been obtained for a Dirac
cone~\cite{seo2025tilted}.

The axial coframe is half the difference between the left- and
right-handed coframes~\cite{ferreiros2019mixed}. Here $e^{(5)}=(e_+-e_-)/2$
is the part of the effective inverse vielbein that changes sign under
exchange of the two partner nodes. In the P-breaking model the partners
have the same chirality.

Both spatial inversion and time reversal in
Eq.~\eqref{eq:bulk-coordinate-symmetries} reverse the sign of $dt\,dx^i$.
Either symmetry therefore requires $g_{ti}=0$ for the common stationary,
homogeneous gravitational background in the laboratory frame.
The opposite tilts thus arise from the fermion couplings in our models.

\FloatBarrier
\subsection{Bulk couplings for tilted Weyl nodes}
\label{subsec:tilt-completions}

For both tilted models we work in pure AdS at $T=m_\psi=0$ and retain
the gravitational inverse vielbein, Dirac adjoint and canonical UV
pairing of Section~3. We denote the signed dimensionless tilt parameter
in the bulk action by $\zeta$. For the couplings chosen here, the maximum
ratio in Eq.~\eqref{eq:tilt-strength-general-new} is $|\zeta|$ in both models.

\subsubsection{T-breaking model}
\label{subsec:global-T-action}

The kinetic inverse vielbeins are
\begin{equation}
E_{\pm\,\underline A}{}^M=E_{\underline A}{}^M
\pm E^{(5)}_{\underline A}{}^M,\qquad
E^{(5)}_{\underline t}{}^x=-\zeta u,
\label{eq:bulk-axial-vielbein-new}
\end{equation}
with all other components of $E^{(5)}$ zero. The upper and lower signs
correspond to flavors $1$ and $2$, respectively.
For $M\ne0$, each node involves both flavors.
With the adjoint of Eq.~\eqref{eq:signed-flavor-frames}, the two
Clifford blocks $\Gamma^{\underline A}$ and $-\Gamma^{\underline A}$
give the matrix multiplying $i\partial_M$ in the kinetic operator,
$(\rho_z\otimes\Gamma^{\underline A})E_{\underline A}{}^M
+(\rho_0\otimes\Gamma^{\underline A})E^{(5)}_{\underline A}{}^M$.
Both inverse vielbeins have determinant $u^5$ for real $\zeta$ and $u>0$.

For each flavor we contract the external axial one-form $B=B_x\,dx$
with the inverse vielbein in its kinetic term. The relative sign of
the axial coupling cancels that of the kinetic Clifford block, giving
\begin{equation}
\Gamma^{\underline A}E_{\pm\,\underline A}{}^M B_M
=uB_x(\Gamma^{\underline x}\mp\zeta\Gamma^{\underline t}).
\label{eq:T-axial-yukawa-same-frame}
\end{equation}

This contraction fixes the temporal term proportional to $\zeta B_x$.
The scalar vertex has no spacetime index to contract and remains
unchanged. At finite flavor mixing, we add a compensating tensor term
to keep both nodes at their original momenta and at zero energy.
The tilted action is
\begin{align}
S_T^{\zeta}={}&S_\psi+S_{\rm int}^{T}+S_{\rm bdy}
+\frac{i\zeta}{2}\int d^5x\sqrt{-g}\,u\,
\bar\Psi(\rho_0\otimes\Gamma^{\underline t})
\overleftrightarrow{\mathcal L}{}^K_x\Psi\nonumber\\
&+\zeta\int d^5x\sqrt{-g}\,u\,
\bar\Psi\left[iM\rho_y\otimes\Gamma^{\underline{tx}}
+B_x\rho_z\otimes\Gamma^{\underline t}\right]\Psi .
\label{eq:global-tilted-action}
\end{align}
On this coframe $\mathcal L_x^K=\partial_x$, so the derivative term
implements the opposite shifts in Eq.~\eqref{eq:bulk-axial-vielbein-new}.

The kinetic inverse vielbeins in Eq.~\eqref{eq:bulk-axial-vielbein-new}
give the line elements
\begin{equation}
ds_\pm^2=\frac1{u^2}\left[-dt^2+(dx\pm\zeta dt)^2
+dy^2+dz^2+du^2\right].
\label{eq:tilted-T-propagation-metric}
\end{equation}
The two flavors share a gravitational background, and inversion
exchanges their characteristic metrics, both nonsingular for real $\zeta$.
The rescaling $\Psi=u^2\phi$ removes the contracted spin connection
from the kinetic term.

Varying Eq.~\eqref{eq:global-tilted-action} with the same canonical source--response pairing
gives the projected radial equations
\eqref{eq:global-tilted-T-radial-flow}.

The associated condensed-matter Hamiltonian in the laboratory axes,
with the parameters of Eq.~\eqref{eq:bulk-comparison-parameter-dictionary}, is
\begin{align}
H_T^\zeta(\mathbf k)={}&\rho_z\otimes\boldsymbol\sigma\cdot\mathbf k
+m_T\rho_x\otimes\sigma_0-b_T\rho_0\otimes\sigma_x\nonumber\\
&-\zeta\left(k_x\rho_z\otimes\sigma_0
+m_T\rho_x\otimes\sigma_x-b_T\mathbf1_4\right).
\label{eq:T-global-linear-tilt-new}
\end{align}
All three tilt terms preserve $\cP=\rho_x\otimes\sigma_0$. Inversion
relates the two tilts but leaves the coefficient of the compensating
term undetermined. The axial source and the tilt break time reversal.

\subsubsection{P-breaking model}
\label{subsec:global-P-tilt}

For the quartet at $m_0=0$, we retain the two-form coupling and the
derivative interaction that generates the $M_{xy}k_xk_y$ mixing.
The tilted action is
\begin{align}
S_P^\zeta={}&S_\psi+S_{\rm int}^{P}+S_{\rm bdy}
+\frac{\zeta}{2}\int d^5x\sqrt{-g}\,u\,\bar\Psi
\Bigl[(\rho_y\otimes\Gamma^{\underline{ty}})
\overleftrightarrow{\mathcal L}{}^K_x
-(\rho_y\otimes\Gamma^{\underline{tx}})
\overleftrightarrow{\mathcal L}{}^K_y\Bigr]\Psi\nonumber\\
&+\zeta\int d^5x\sqrt{-g}\,uB_{xy}
\bar\Psi(\rho_z\otimes\Gamma^{\underline t})\Psi .
\label{eq:global-tilted-P-action}
\end{align}
The spatial derivatives of Section~4 reduce to $\partial_x$ and
$\partial_y$ on this coframe. Their matrix coefficients
$\rho_y\otimes\Gamma^{\underline{ty}}$ and
$-\rho_y\otimes\Gamma^{\underline{tx}}$ couple spin and flavor.
Flavor-diagonal inverse vielbeins cannot generate this mixing.
We choose the coefficient of the temporal coupling to be $\zeta B_{xy}$
to keep the node energies at zero. The metric does not fix this coefficient.
The spatial derivatives leave the boundary variation and the
source--response pairing unchanged.
Appendix~\ref{app:P-pair-free-limit} gives the covariant form and its
time-reversal transformation.

With $\Psi=u^2\phi$, the same UV projection gives
the radial equations~\eqref{eq:global-tilted-P-radial}.

In the same laboratory coordinates, the comparison Hamiltonian is
\begin{align}
H_P^\zeta(\mathbf k)={}&
\rho_z\otimes\boldsymbol\sigma\cdot\mathbf k
+b_P\rho_y\otimes\sigma_z
+m_P k_xk_y\rho_x\otimes\sigma_0\nonumber\\
&-\zeta\left[\rho_x\otimes(k_x\sigma_y-k_y\sigma_x)
-b_P\mathbf1_4\right].
\label{eq:P-pair-tilt-comparison}
\end{align}
The parameters follow Eq.~\eqref{eq:bulk-comparison-parameter-dictionary}.
Every term in $H_P^\zeta$ preserves $\cT=(\rho_0\otimes i\sigma_y)K$.
The tilt term linear in momentum is odd under spatial inversion $\cP$,
so setting $b_P=0$ does not restore inversion for $\zeta\ne0$.

\subsection{Green functions and spectra}
\label{subsec:tilted-responses}

The comparison Hamiltonians in Eqs.~\eqref{eq:T-global-linear-tilt-new}
and~\eqref{eq:P-pair-tilt-comparison} act in the original boundary source
space. The tilted radial equations~\eqref{eq:global-tilted-T-radial-flow}
and~\eqref{eq:global-tilted-P-radial} preserve the two sectors
$\tau=\pm1$ of Section~2, with projectors $\Pi_\tau$ in the T-breaking
model and $\Pi_\tau^P$ in the P-breaking model.
Within each sector the tilt shifts both band energies by $-a$ and
replaces $\omega_+$ by $\omega_++a$ in the radial equations.
The frequency shift $a$ and the magnitude $b=|\mathbf d_\tau|$ of
the untilted band energy are
\begin{align}
T:\quad a&=\zeta(\tau\sqrt{k_x^2+M^2}-B_x),&
b^2&=k_y^2+k_z^2+(\sqrt{k_x^2+M^2}-\tau B_x)^2,\nonumber\\
P:\quad a&=\zeta(\tau k_\perp-B_{xy}),&
b^2&=k_z^2+M_{xy}^2k_x^2k_y^2+(k_\perp-\tau B_{xy})^2 .
\label{eq:tilt-sector-sign-data}
\end{align}
The spatial block $h(\mathbf k)$ in Eq.~\eqref{eq:two-band-coefficient-spectrum}
satisfies $h^2=b^2\mathbf1_2$. The product of the two radial coefficient
matrices is $[b^2-(\omega_++a)^2]\mathbf1_2$ in each sector.
With the UV pairing of Section~4, the regular solution gives
\begin{equation}
\left.G_X^R(\mathbf k,\omega;\zeta)\right|_\tau
=-\frac{(\omega_++a)\mathbf1_2+h(\mathbf k)}
{\sqrt{b^2-(\omega_++a)^2}},
\qquad X=T,P .
\label{eq:common-tilted-sector-green}
\end{equation}
The square root has positive real part for $\eta>0$. For $b>0$, the
continuum thresholds as $\eta\to0^+$ coincide with the comparison
band energies $\omega=-a+s b$ in Eqs.~\eqref{eq:T-physical-zeta-bands}
and~\eqref{eq:P-pair-tilt-comparison-bands}. Here $s=\pm1$ labels the two
bands within sector $\tau$. The other sector may already carry spectral
weight at these energies. At $b=0$ the sector response reduces to
$-i\mathbf1_2$.

At a node the energy shift $-a$ vanishes in the crossing sector,
where its momentum gradient gives the tilt velocity. In the noncrossing
sector the shift is $2\zeta b_X$, with $b_T=B_x$ and $b_P=B_{xy}$.

Omitting only $+\zeta b_X\mathbf1_4$ shifts all comparison bands by
$-\zeta b_X$ without changing the eigenvectors or tilt velocities.
Removing the corresponding bulk temporal term replaces $\omega$ by
$\omega+\zeta b_X$ in the Green function. For an isolated type-I
Weyl node, the local winding is unchanged when the frequency origin
follows the shifted crossing energy. At fixed chemical potential,
the zero-frequency contours can change.

\subsubsection{T-breaking Weyl Green function}
\label{subsec:global-T-green}

For $k_x^2+M^2>0$, the orthogonal projectors onto the two sectors
of Eq.~\eqref{eq:global-tilted-T-radial-flow} are
\begin{equation}
\Pi_\pm(k_x)=\frac12\left[\mathbf1_4\pm
\frac{k_x\rho_z\otimes\sigma_0+M\rho_x\otimes\sigma_x}
{\sqrt{k_x^2+M^2}}\right].
\label{eq:T-tilted-sector-projectors}
\end{equation}
At either node of
Eq.~\eqref{eq:T-Weyl-nodes-from-Green-new-v2}, $k_x^2=B_x^2-M^2>0$
and $k_y=k_z=0$. Let
$\Pi=\Pi_{\sgn B_x}(k_x)$ project onto the crossing doublet.
Projecting the tilt terms of Eq.~\eqref{eq:T-global-linear-tilt-new}
onto this doublet gives
\begin{equation*}
\begin{aligned}
\Pi(\zeta B_x\mathbf1_4-\zeta k_x\rho_z\otimes\sigma_0)\Pi
&=\zeta\left(B_x-\frac{k_x^2}{B_x}\right)\Pi
=\frac{\zeta M^2}{B_x}\Pi,\\
\Pi(-\zeta M\rho_x\otimes\sigma_x)\Pi
&=-\frac{\zeta M^2}{B_x}\Pi .
\end{aligned}
\end{equation*}
The tensor term cancels the first-order energy shift produced jointly
by the kinetic tilt and the temporal term. By Eq.~\eqref{eq:T-tilted-sector-projectors},
the full perturbation is scalar in each sector and annihilates the
crossing doublet exactly. Omitting the tensor term preserves inversion
but mixes the sectors for $\zeta M k_x\ne0$. For $M\ne0$ and
$0<|\zeta|<1$, neither radial exponent then vanishes at the original
nodes at zero frequency (Appendix~\ref{app:tilted-action}).

For the action in Eq.~\eqref{eq:global-tilted-action}, regularity at
$\eta>0$ selects the decay rates with positive real part,
\begin{align}
d_\pm^T(\mathbf k,\omega;\zeta)=\Bigl[&k_y^2+k_z^2
+(\sqrt{k_x^2+M^2}\mp B_x)^2\nonumber\\
&-[\omega_++\zeta(\pm\sqrt{k_x^2+M^2}-B_x)]^2\Bigr]^{1/2},
\qquad\operatorname{Re}d_\pm^T>0 .
\label{eq:T-physical-zeta-decay}
\end{align}
Summing the sector responses in Eq.~\eqref{eq:common-tilted-sector-green}
in the boundary basis gives $R_TJ_T^{-1}$,
\begin{equation}
G_T^R(\mathbf k,\omega;\zeta)=-\sum_{\tau=\pm1}\Pi_\tau(k_x)
\frac{\bigl[\omega_++\zeta(\tau\sqrt{k_x^2+M^2}-B_x)\bigr]\mathbf1_4
+H_T(\mathbf k)}{d_\tau^T(\mathbf k,\omega;\zeta)} .
\label{eq:global-tilted-Green}
\end{equation}
At $\zeta=0$ we recover Eq.~\eqref{eq:T-analytic-Green-new-v2}.
At $B_x=M=0$ the two flavors decouple. Each Dirac block has the
frequency dependence of a single tilted cone~\cite{seo2025tilted}.
For flavors~$1$ and~$2$, Eq.~\eqref{eq:global-tilted-T-radial-flow}
in Appendix~\ref{app:tilted-action} gives the blocks $G_{D,+}^R$ and $G_{D,-}^R$ of
Eq.~\eqref{eq:dirac-explicit-green-s4} with $\omega_+$ replaced by
$\omega_++\zeta k_x$ and $\omega_+-\zeta k_x$, respectively.

Since $H_T$ is traceless in each sector, the spectral density is
\begin{equation}
A_T(\mathbf k,\omega;\zeta)=\frac2\pi\operatorname{Im}
\sum_{\tau=\pm1}
\frac{\omega_++\zeta(\tau\sqrt{k_x^2+M^2}-B_x)}
{d_\tau^T(\mathbf k,\omega;\zeta)} .
\label{eq:T-physical-zeta-spectrum}
\end{equation}
The comparison bands in sector $\tau$ have energies
\begin{equation}
E_{\tau,s}^{(T)}(\mathbf k;\zeta)=
-\zeta\bigl(\tau\sqrt{k_x^2+m_T^2}-b_T\bigr)
+s\sqrt{k_y^2+k_z^2+
\bigl(\tau\sqrt{k_x^2+m_T^2}-b_T\bigr)^2}.
\label{eq:T-physical-zeta-bands}
\end{equation}
For $B_x>M>0$, the two bands in the $\Pi_+$ sector retain their
zero-energy crossings at $\mathbf k_\pm=\pm k_0\hat{\mathbf x}$ as in
Eq.~\eqref{eq:T-Weyl-nodes-from-Green-new-v2}. With the longitudinal
velocity $v_x$ of Section~\ref{subsec:T-topology-new-v2}, we find
\begin{equation}
\boldsymbol\zeta_{\mathbf k_\pm}=\mp\zeta v_x\,\hat{\mathbf x},\qquad
V_\pm V_\pm^{\mathsf T}=\operatorname{diag}(v_x^2,1,1).
\label{eq:T-tilted-nodes}
\end{equation}
The mixing dependence of the tilt velocity cancels in the ratio
$|\boldsymbol\zeta_{\mathbf k_\pm}|/v_x=|\zeta|$ in
Eq.~\eqref{eq:tilt-strength-general-new}. The pair is type I for
$|\zeta|<1$ and type II for $|\zeta|>1$. In both regimes the crossings
of the comparison Hamiltonian retain their momenta, energies and
chiralities $\chi_\pm=\pm1$. We establish the local Green-function
winding only for $|\zeta|<1$.
At $|\zeta|=1$ a $\Pi_-$ band reaches zero energy at both nodes,
so they are no longer isolated. We follow the crossing states in
$\Pi_+$ as the band ordering changes.

\begin{figure}[htbp]
\centering
\includegraphics[width=\textwidth]{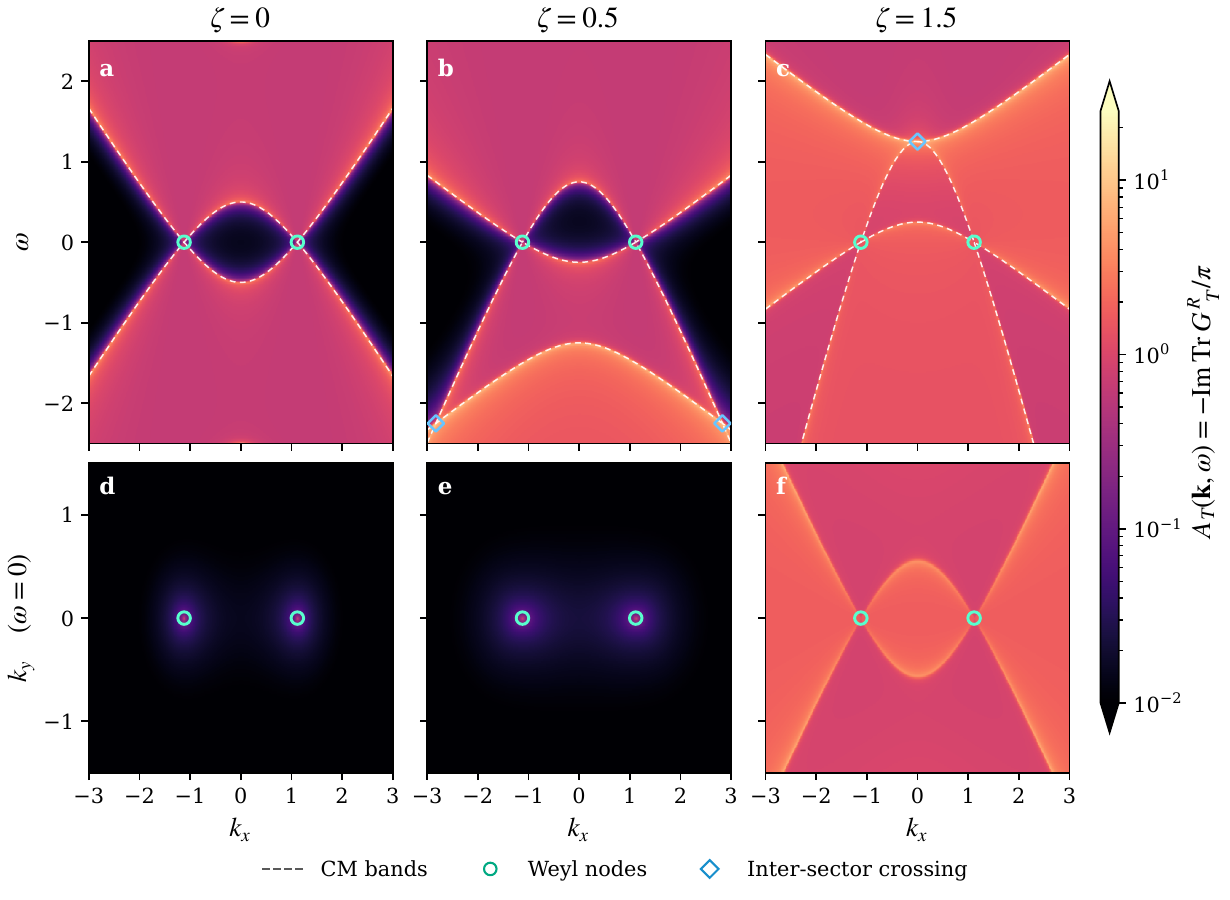}
\caption{T-breaking spectral density at $T=0$, $B_x=1.5$, $M=1$
and $\eta=0.01$. The top row shows the $k_x$ cut at $k_y=k_z=0$,
and the bottom row shows the $\omega=0$ slice at $k_z=0$.
All panels share a logarithmic color scale.}
\label{fig:global-tilted-T-spectrum}
\end{figure}

At $\zeta=1.5$ the zero-frequency threshold surfaces meet at
$\mathbf k_\pm$ in Fig.~\ref{fig:global-tilted-T-spectrum}(f).
For $\zeta>1$, the noncrossing $\Pi_-$ sector also contributes
a smooth continuum at these momenta. At either node and $\omega=0$,
its contribution tends to $2\zeta/(\pi\sqrt{\zeta^2-1})$ as $\eta\to0^+$.

\FloatBarrier

\subsubsection{P-breaking Weyl Green function}
\label{subsec:global-P-green}

For $k_\perp>0$, the projectors onto the two sectors of
Eq.~\eqref{eq:global-tilted-P-radial} are
\begin{equation}
\Pi_\pm^P(\mathbf k)=\frac12\left[\mathbf1_4\pm
\frac{\rho_x\otimes(k_x\sigma_y-k_y\sigma_x)}{k_\perp}\right].
\label{eq:P-tilted-sector-projectors}
\end{equation}
These momentum-dependent projectors act jointly on spin and flavor.

For $\eta>0$, the regular branch of Eq.~\eqref{eq:common-tilted-sector-green}
gives the radial decay rates and the retarded Green function
$R_PJ_P^{-1}$ in the fixed boundary basis,
\begin{align}
d_\pm^P(\mathbf k,\omega;\zeta)
={}&\Bigl[k_z^2+(k_\perp\mp B_{xy})^2+M_{xy}^2k_x^2k_y^2\nonumber\\
&-[\omega_++\zeta(\pm k_\perp-B_{xy})]^2\Bigr]^{1/2},
\quad\operatorname{Re}d_\pm^P>0,\label{eq:P-physical-zeta-decay}\\
G_P^R(\mathbf k,\omega;\zeta)
={}&-\sum_{\tau=\pm1}\Pi_\tau^P(\mathbf k)
\frac{\bigl[\omega_++\zeta(\tau k_\perp-B_{xy})\bigr]\mathbf1_4
+H_P(\mathbf k)}{d_\tau^P(\mathbf k,\omega;\zeta)} .
\label{eq:global-tilted-P-Green}
\end{align}
As $k_\perp\to0$, the two matrix fractions multiplying $\Pi_\pm^P$
in Eq.~\eqref{eq:global-tilted-P-Green} have the same limit.
The projectors depend on the direction of approach and are undefined
on the axis. Since $\Pi_+^P+\Pi_-^P=\mathbf1_4$ for $k_\perp>0$,
the full retarded Green matrix has the regular limit
\eqref{eq:P-tilt-axis-green} on the $k_z$ axis for $\eta>0$.
As $\eta\to0^+$ this limit remains regular away from the continuum
thresholds.

At $\zeta=0$ we recover Eq.~\eqref{eq:P-full-Green-new-v5}.
Even at $B_{xy}=M_{xy}=0$, a nonzero tilt preserves time reversal and
mixes the two flavors for $k_\perp>0$. The frequency shifts act in
momentum-dependent sectors (Appendix~\ref{app:P-pair-free-limit}),
whereas a constant flavor rotation diagonalizes the symmetric-tensor
coupling of Byun et al.~\cite{Byun:2026Tensor}.

The total spectral density is
\begin{equation}
A_P(\mathbf k,\omega;\zeta)=\frac2\pi\operatorname{Im}
\sum_{\tau=\pm1}\frac{\omega_++\zeta(\tau k_\perp-B_{xy})}
{d_\tau^P(\mathbf k,\omega;\zeta)} .
\label{eq:P-physical-zeta-spectrum}
\end{equation}
The comparison bands in sector $\tau$ have energies
\begin{equation}
E_{\tau,s}^{(P)}(\mathbf k;\zeta)=-\zeta(\tau k_\perp-b_P)
+s\sqrt{k_z^2+(k_\perp-\tau b_P)^2
+m_P^2k_x^2k_y^2}.
\label{eq:P-pair-tilt-comparison-bands}
\end{equation}
For $B_{xy},M_{xy}>0$ and $|\zeta|\ne1$, the four zero-energy Weyl
crossings of the comparison Hamiltonian remain at
$\mathbf k_x^\pm=\pm B_{xy}\hat{\mathbf x}$ and
$\mathbf k_y^\pm=\pm B_{xy}\hat{\mathbf y}$.
For $|\zeta|>1$, a doubly degenerate band also reaches zero energy at
$k_z=\pm B_{xy}\sqrt{\zeta^2-1}$ on the $k_z$ axis.
The degeneracy extends along the entire axis, so neither point is an
isolated Weyl crossing.
At the four Weyl crossings, the tilt velocities and velocity matrices satisfy
\begin{align}
\boldsymbol\zeta_{\mathbf k_x^\pm}&=\mp\zeta\hat{\mathbf x},&
V_{x,\pm}V_{x,\pm}^{\mathsf T}
&=\operatorname{diag}(1,M_{xy}^2B_{xy}^2,1),\nonumber\\
\boldsymbol\zeta_{\mathbf k_y^\pm}&=\mp\zeta\hat{\mathbf y},&
V_{y,\pm}V_{y,\pm}^{\mathsf T}
&=\operatorname{diag}(M_{xy}^2B_{xy}^2,1,1).
\label{eq:P-pair-tilt-comparison-slopes}
\end{align}
\begin{figure}[p]
\centering
\includegraphics[width=.97\textwidth,height=.76\textheight,keepaspectratio]{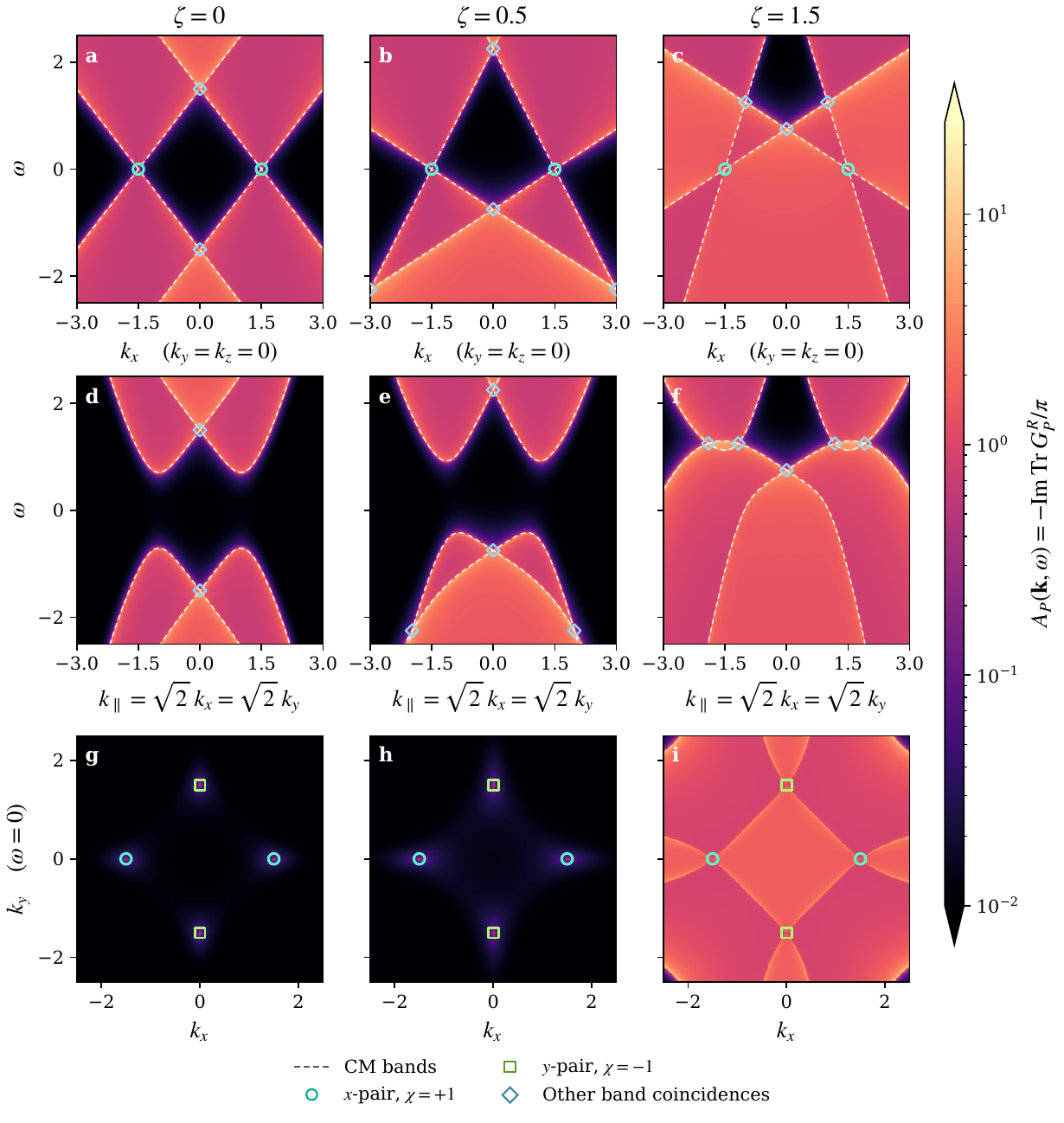}
\caption{P-breaking spectral density at $T=0$, $B_{xy}=1.5$, $M_{xy}=1$
and $\eta=0.01$. At $k_z=0$, the rows show the $k_x$ axis, the
diagonal $k_x=k_y=k_\parallel/\sqrt2$ and the $\omega=0$ slice.
All panels share a logarithmic color scale.}
\label{fig:global-tilted-P-spectrum}
\end{figure}

For both type-I and type-II tilts at $B_{xy},M_{xy}>0$, the
comparison bands cross with chiralities $\chi_{x,\pm}=+1$ and
$\chi_{y,\pm}=-1$.
At each node $\mathbf K$,
$\boldsymbol\zeta_{\mathbf K}^{\mathsf T}(VV^{\mathsf T})^{-1}
\boldsymbol\zeta_{\mathbf K}=\zeta^2$, independently of the two source amplitudes.

Equation~\eqref{eq:P-physical-zeta-spectrum} gives identical spectra
along the $k_x$ and $k_y$ axes. As in
Fig.~\ref{fig:P-spectral-comparison}, the diagonal cut in
Fig.~\ref{fig:global-tilted-P-spectrum} misses all four nodes.
At $\zeta=1.5$ the zero-frequency threshold surfaces meet at each
node, where the noncrossing sector also contributes continuum weight.

\FloatBarrier
\subsection{Weyl-charge stability}
\label{subsec:deformation-topology}

For the tilted actions in Eqs.~\eqref{eq:global-tilted-action}
and~\eqref{eq:global-tilted-P-action}, we take $\eta\to0^+$ away from
the nodes. The real frequency shifts in
Eqs.~\eqref{eq:global-tilted-Green} and~\eqref{eq:global-tilted-P-Green}
move the continuum thresholds and preserve their square-root form.
The tilted Green functions therefore have no simple quasiparticle poles.

For $|\zeta|<1$ and away from the nodes, we evaluate
$H_{\rm top}(\mathbf k)=-G_E(\mathbf k,0)^{-1}$ using
Eqs.~\eqref{eq:global-tilted-Green} and~\eqref{eq:global-tilted-P-Green}.
Where the individual sector projectors are undefined, at $M=k_x=0$
in the T-breaking model or $k_\perp=0$ in the P-breaking model, we take
the following sums by continuity.
\begin{subequations}
\label{eq:full-tilted-topological-Hamiltonians}
\begin{align}
H_{{\rm top},T}(\mathbf k;\zeta)
={}&\sum_\pm\frac{\Pi_\pm(k_x)}{d_\pm^T(\mathbf k,0;\zeta)}
\Bigl[\rho_z\otimes\boldsymbol\sigma\cdot\mathbf k
+M\rho_x\otimes\sigma_0\nonumber\\
&\hspace{13mm}-B_x\rho_0\otimes\sigma_x
-\zeta(\pm\sqrt{k_x^2+M^2}-B_x)\mathbf1_4\Bigr],
\label{eq:full-tilted-topological-Hamiltonian-T}\\
H_{{\rm top},P}(\mathbf k;\zeta)
={}&\sum_\pm\frac{\Pi_\pm^P(\mathbf k)}{d_\pm^P(\mathbf k,0;\zeta)}
\Bigl[\rho_z\otimes\boldsymbol\sigma\cdot\mathbf k
+B_{xy}\rho_y\otimes\sigma_z\nonumber\\
&\hspace{13mm}+M_{xy}k_xk_y\rho_x\otimes\sigma_0
-\zeta(\pm k_\perp-B_{xy})\mathbf1_4\Bigr].
\label{eq:full-tilted-topological-Hamiltonian-P}
\end{align}
\end{subequations}
In $-G_E^{-1}(0)$ the scalar shifts appear with the opposite sign to
those in the numerators of the Green functions, while the spatial terms
retain their signs. At zero frequency the squared radial decay rates are
\begin{align}
[d_\pm^T(\mathbf k,0;\zeta)]^2
&=k_y^2+k_z^2+(1-\zeta^2)(\sqrt{k_x^2+M^2}\mp B_x)^2,
\nonumber\\
[d_\pm^P(\mathbf k,0;\zeta)]^2
&=k_z^2+M_{xy}^2k_x^2k_y^2
+(1-\zeta^2)(k_\perp\mp B_{xy})^2 .
\label{eq:berry-tilt-positive-roots}
\end{align}
They are real and positive in strict type I, $|\zeta|<1$, away from
the nodal set.
At $|\zeta|=1$, the zero-frequency radicands above can vanish away
from the nodes. For $|\zeta|>1$, they can also become negative.
For $C_{\rm occ}$, $H_{\rm top}$ must be Hermitian and gapped at zero
on a momentum sphere enclosing one node. For $N_3$, $G_E$ must be
finite, smooth and invertible on $\Sigma^3$.

For the couplings in Eqs.~\eqref{eq:global-tilted-action}
and~\eqref{eq:global-tilted-P-action}, Eq.~\eqref{eq:tilt-sector-sign-data}
gives $|a|\leq|\zeta|b$ at every momentum because $a^2$ is $\zeta^2$
times one nonnegative term in $b^2$ in each sector.
The sector projectors and the spatial blocks $h$
are independent of $\zeta$. For $|\zeta|<1$ we have $|a|<b$ away
from the nodes, and the topological Hamiltonian and its eigenvalues
in sector $\tau$ are
\begin{equation}
\left.H_{\rm top}\right|_\tau
=\frac{h(\mathbf k)-a\mathbf1_2}{\sqrt{b^2-a^2}},
\qquad
\lambda_{\tau,\pm}=\frac{\pm b-a}{\sqrt{b^2-a^2}}.
\label{eq:tilted-topological-eigenvalue-signs}
\end{equation}
The scalar shift and positive rescaling preserve the eigenspaces of
$h$. Since $\sgn\lambda_{\tau,\pm}=\pm1$, the negative eigenspace of
$h$ remains occupied in each sector.

The projector onto the negative eigenspace of $H_{\rm top}$ is
$P_{\rm occ}=(\mathbf1_4-\sgn H_{\rm top})/2$. In both models,
\begin{equation}
P_{\rm occ}(\mathbf k;\zeta)=P_{\rm occ}(\mathbf k;0),
\qquad |\zeta|<1 .
\label{eq:berry-tilt-projector-equality}
\end{equation}
By continuity, this equality for the full four-component projector
also holds where the sector basis is singular. Substituting it into
Eq.~\eqref{eq:occupied-projector-curvature} gives
\begin{equation}
\boldsymbol\Omega^{\rm occ}(\mathbf k;\zeta)
=\boldsymbol\Omega^{\rm occ}(\mathbf k;0) .
\label{eq:tilt-curvature-cancellation}
\end{equation}

For $|\zeta|<1$ the flux sources in Eq.~\eqref{eq:weyl-flux-sources}
therefore remain unchanged in both models.
Equations~\eqref{eq:T-completed-topology-bound}
and~\eqref{eq:completed-green-singular-value-bound} ensure that the full
Green matrix remains invertible on $\Sigma^3$ throughout the tilt
deformation, so its winding retains the value in Eq.~\eqref{eq:local-weyl-charge}.
At $|\zeta|=1$ one band of the noncrossing sector reaches the node energy.
For $|\zeta|>1$, the Weyl crossings tracked from
Eqs.~\eqref{eq:T-Weyl-nodes-from-Green-new-v2} and~\eqref{eq:P-global-nodes}
retain their band chiralities.
Along the $k_x$ or $k_y$ axis containing the node, Eq.~\eqref{eq:tilt-sector-sign-data} gives
$|a|=|\zeta|b>b$ in the crossing sector at nearby points on either
side of the node. Increasing $|k_z|$ raises $b$ at fixed $a$.
The zero-frequency thresholds $b=|a|>0$ therefore extend from the node
and intersect every sufficiently small enclosing surface $\Sigma^3$.
At these intersections one eigenvalue of $G_E$ diverges and another
vanishes, so Eq.~\eqref{eq:green-three-form-definition} no longer
defines a local winding number.

By Eq.~\eqref{eq:winding-deformation-invariance}, the winding is
conserved if $G_E$ remains regular and invertible on a closed surface
that encloses only the tracked zero-energy node throughout the
deformation. The surviving symmetry alone cannot exclude a node
merger, a shift in node energy or a Green-function zero on the surface.

In the untilted P-breaking model, the scalar coupling in
Eq.~\eqref{eq:P-constant-scalar-deformation}
gives $H_{\rm top}=\sgn(H_P+m_0\rho_x\otimes\sigma_0)$. For
$B_{xy}M_{xy}\ne0$ and $|m_0|<|M_{xy}|B_{xy}^2/2$, the four nodes
remain distinct. At each node the noncrossing block of the comparison
Hamiltonian has eigenvalues $\pm 2|B_{xy}|$ relative to the node
energy. Along
$m_0\mapsto t m_0$, $0\leq t\leq1$, the Green matrix is unitary and
smooth on a surface following each node. Each node retains
$C_{\rm occ}=-\chi$ even though the projector and Berry curvature
generally change pointwise. At the critical value of $|m_0|$, the
Jacobian determinant $\det V$ vanishes and nodes of opposite
chirality merge.

\FloatBarrier
\newpage
\section{Conclusion}

We constructed two holographic models in which spatial inversion
and time reversal act on the boundary fermions as they do in
low-energy theories of Weyl semimetals. Embedding both symmetries
in a two-flavor bulk Dirac theory allowed us to break either one
through the bulk couplings while keeping the boundary source--response
pairing fixed.

The exact zero-temperature Green functions show that the unbroken
symmetry fixes the relative signs of the Weyl charges even in the
absence of simple quasiparticle poles. In the time-reversal-breaking
model, inversion relates two nodes of opposite charge for $|B_x|>|M|$.
In the inversion-breaking model, the mixing term $M_{xy}k_xk_y$ gaps
the nodal ring produced by the two-form coupling except at four nodes.
Time reversal pairs nodes of equal charge, and the two pairs carry
opposite charges.

With our UV normalization, the winding of the full $4\times4$ Euclidean
Green matrix around each node equals the occupied Chern number of the
topological Hamiltonian. The total spectral density alone cannot
determine the sign of this charge. In the untilted quartet at $m_0=0$,
changing the sign of $M_{xy}$ reverses all four charges and the
spin difference at fixed momentum while leaving the node positions
and total spectral density unchanged.

Each charge is stable under continuous deformations that keep the
Green matrix regular and invertible on a closed surface enclosing
that node alone. A constant scalar mixing $m_0$ moves the nodes along
the ring and generally changes the Berry curvature, yet each charge
persists until pairwise annihilation. In both models, the strict
type-I tilts constructed here shift the continuum thresholds while
preserving the occupied projector and Berry curvature pointwise
away from the nodes.

This approach to embedding discrete symmetries in the bulk provides
a foundation for extending holographic fermion models to the ten
Altland--Zirnbauer symmetry classes~\cite{ryu2010topological}.

\acknowledgments
This work was supported by the National Research Foundation of Korea (NRF)
grant funded by the Korea government (MSIT) (RS-2026-25472139).

\appendix
\section{Spinors and UV pairing}
\label{app:matrix-details}

\subsection{Spatial inversion and time reversal in the bulk}
\label{app:spinor-components}

In a single irreducible representation of the five-dimensional Clifford
algebra, a spinor matrix implementing Eq.~\eqref{eq:bulk-coordinate-symmetries}
while preserving the UV source and response subspaces separately would
have to satisfy
\begin{equation}
[U_P^{(4)},\Gamma^{\underline t}]=[U_P^{(4)},\Gamma^{\underline u}]=0,
\qquad \{U_P^{(4)},\Gamma^{\underline i}\}=0\quad(i=x,y,z),
\label{eq:single-copy-parity-obstruction-new}
\end{equation}
where $t$ and $u$ are fixed. In this representation the central volume element is
\begin{equation}
\Gamma^{\underline t}\Gamma^{\underline x}
\Gamma^{\underline y}\Gamma^{\underline z}\Gamma^{\underline u}
=i\mathbf1_4.
\label{eq:AdS5-volume-element-new}
\end{equation}
Conjugation by $U_P^{(4)}$ would reverse the sign of this product,
which is impossible for a multiple of the identity.
In the doubled representation, flavor exchange reverses the sign of
the volume element $i\rho_z\otimes\mathbf1_4$.
The bulk operators of Eq.~\eqref{eq:TP-bulk-final-new} act
on the doubled kinetic matrices with component signs
$p_A=(1,-1,-1,-1,1)$ and $t_A=(-1,1,1,1,1)$ in the order
$(t,x,y,z,u)$:
\begin{align}
U_P^{\rm bulk}(\rho_z\otimes\Gamma^{\underline A})U_P^{{\rm bulk}\dagger}
&=p_A(\rho_z\otimes\Gamma^{\underline A}),
\label{eq:bulk-parity-gamma-action-new}\\
U_T^{\rm bulk}(\rho_z\otimes\Gamma^{\underline A})^*U_T^{{\rm bulk}\dagger}
&=t_A(\rho_z\otimes\Gamma^{\underline A}).
\label{eq:bulk-time-gamma-action}
\end{align}
There is no sum on $A$. The $A=t$ components determine how the
Dirac adjoint $\bar\Psi=\Psi^\dagger(\rho_z\otimes\Gamma^{\underline t})$
transforms. Together with the coordinate action in
Eq.~\eqref{eq:bulk-coordinate-symmetries}, these rules give,
on the real homogeneous coframe and with no sum on $M$,
\begin{align}
U_P^{\rm bulk}\omega_MU_P^{{\rm bulk}\dagger}&=p_M\omega_M,\nonumber\\
U_T^{\rm bulk}\omega_M^*U_T^{{\rm bulk}\dagger}&=t_M\omega_M.
\label{eq:bulk-connection-adjoint-covariance}
\end{align}
At fixed real sources and $m_\psi=0$, spatial inversion leaves both the
Dirac kinetic operator in Eq.~\eqref{eq:complete-common-action} and
$\mathcal V_T$ in Eq.~\eqref{eq:T-action-vertex-s4} invariant.
Time reversal, including $i\mapsto-i$, reverses the signs of both the
kinetic operator and $\mathcal V_P$ in Eq.~\eqref{eq:P-action-vertex-s4}.
This common sign leaves the P-breaking Dirac equation invariant.
The additional minus sign from the Dirac adjoint takes the bulk action
and $S_{\rm bdy}$ to their complex conjugates.
Both transformations preserve each radial subspace.

\begin{samepage}
In bulk row order $(\rho,\lambda,\sigma)$ and boundary column order
$(1{\uparrow},1{\downarrow},2{\uparrow},2{\downarrow})$, the embeddings are
\begin{equation}
\begin{aligned}
I_+&=\frac1{\sqrt2}
\begin{pmatrix}
i&i&0&0\\1&-1&0&0\\0&0&0&0\\0&0&0&0\\
0&0&0&0\\0&0&0&0\\0&0&1&-1\\0&0&-i&-i
\end{pmatrix},&
I_-&=\frac1{\sqrt2}
\begin{pmatrix}
0&0&0&0\\0&0&0&0\\-i&i&0&0\\-1&-1&0&0\\
0&0&1&1\\0&0&-i&i\\0&0&0&0\\0&0&0&0
\end{pmatrix},\\
I_\pm I_\pm^\dagger&=\Pi_u^\pm,&
I_\pm^\dagger I_\pm&=\mathbf1_4 .
\end{aligned}
\label{eq:radial-slot-isometries}
\end{equation}
\end{samepage}
The matrix elements of the spatial kinetic operator between the radial
source and response bases satisfy
\begin{equation}
iI_-^\dagger(\rho_z\otimes\Gamma^{\underline i})I_+
=\rho_z\otimes\sigma_i .
\label{eq:interprojector-boundary-kinetic}
\end{equation}
On the left $\rho_z$ acts on bulk flavor. On the right $\rho_z$ and
$\sigma_i$ act on boundary pseudospin and physical spin, respectively.
The corresponding time-component matrix elements obey
\begin{equation}
I_\pm^\dagger(\rho_z\otimes\Gamma^{\underline t})I_\mp=i\mathbf1_4 .
\label{eq:canonical-uv-pairing}
\end{equation}
With $J,R$ evaluated at the UV boundary, the coefficient of
$\delta j^\dagger$ in Eq.~\eqref{eq:bulk-source-variation} is therefore
$-RJ^{-1}j$. The source convention of Eq.~\eqref{eq:canonical-retarded-dictionary}
then gives $\langle\mathcal O\rangle_j=RJ^{-1}j$ for the retarded
solution of Section~\ref{subsec:holo-sym-new}~\cite{iqbal2009real}.

\subsection{Radial equations}
\label{app:untilted-green-components}

\begin{samepage}
In the basis of Eq.~\eqref{eq:physical-uv-dictionary}, the spatial
kinetic term in Eq.~\eqref{eq:action-radial-generator} gives
$H_D/\sqrt f$ with $m=0$. For the prescribed profiles, projecting
$\mathcal V_T$ or $\mathcal V_P$ adds the corresponding interaction
terms with the same radial factor. The resulting spatial matrices
reproduce those of Section~2 with
\begin{equation}
\begin{aligned}
b_T&=B_x,&m_T&=M=g_M\phi_s,\\
b_P&=B_{xy}=g_Bb_s,&m_P&=M_{xy}=g_Qq_s .
\end{aligned}
\label{eq:bulk-comparison-parameter-dictionary}
\end{equation}
The amplitudes follow from the profiles in
Eqs.~\eqref{eq:T-source-orders}, \eqref{eq:P-tensor-source-orders}
and~\eqref{eq:P-Q-source-order}.
For $X=D,T,P$ the radial equations are
\begin{align}
\partial_uJ_X&=\left(\frac{H_X}{\sqrt f}
-\frac{\omega_+}{f}\mathbf1_4\right)R_X,\nonumber\\
\partial_uR_X&=\left(\frac{H_X}{\sqrt f}
+\frac{\omega_+}{f}\mathbf1_4\right)J_X,\nonumber\\
\partial_uG_X&=\frac{H_X}{\sqrt f}+\frac{\omega_+}{f}\mathbf1_4
-G_X\left(\frac{H_X}{\sqrt f}
-\frac{\omega_+}{f}\mathbf1_4\right)G_X,
\qquad G_X=R_XJ_X^{-1}.
\label{eq:common-untilted-radial-flow}
\end{align}
\end{samepage}
The last line is the matrix Riccati equation for the radial Green
function~\cite{Yuk:2023Flow,Seo:2022ABC}.

At $T=0$, $f=1$ and eliminating $R_X$ gives
$\partial_u^2J_X=(H_X^2-\omega_+^2\mathbf1_4)J_X$.
In all three models, regularity at the Poincar\'e horizon selects
the square root with positive real part in each channel for $\eta>0$.
For the Dirac parent, $H_D^2=|\mathbf k|^2\mathbf1_4$, so
$J_D(u)=e^{-u\sqrt{|\mathbf k|^2-\omega_+^2}}J_D(0)$.
This gives
Eq.~\eqref{eq:dirac-explicit-green-s4}, with the massless AdS$_5$
square-root structure~\cite{iqbal2009real,seo2025tilted}.
For the two Weyl models the second-order equations are
\begin{align}
\partial_u^2J_T=\Bigl[&
(|\mathbf k|^2+M^2+B_x^2-\omega_+^2)\mathbf1_4\nonumber\\
&-2B_x(k_x\rho_z\otimes\sigma_0
+M\rho_x\otimes\sigma_x)\Bigr]J_T,
\label{eq:T-second-order-s4}\\
\partial_u^2J_P=\Bigl[&
(|\mathbf k|^2+B_{xy}^2+M_{xy}^2k_x^2k_y^2-\omega_+^2)\mathbf1_4
\nonumber\\
&+2B_{xy}\rho_x\otimes(k_y\sigma_x-k_x\sigma_y)\Bigr]J_P .
\label{eq:P-second-order-s4}
\end{align}
Taking the UV limit of $R_XJ_X^{-1}$ gives the retarded Green matrices
in Eqs.~\eqref{eq:T-analytic-Green-new-v2} and~\eqref{eq:P-full-Green-new-v5}.

At $k_x=M=0$ in the T-breaking model, the matrix under the square root
in Eq.~\eqref{eq:common-untilted-green} reduces to
$[k_y^2+k_z^2+B_x^2-\omega_+^2]\mathbf1_4$.
In the P-breaking model at $k_\perp=0$, it reduces to
$[k_z^2+B_{xy}^2-\omega_+^2]\mathbf1_4$.
At these momenta the individual sector projectors are undefined,
but the full Green matrices remain regular for $\eta>0$.

\section{Two-form coupling}
\label{app:bulk-source-details}

\label{app:covariant-sources}

The spin connection enters both the kinetic term and the spinorial
Lie derivative along spatial translations. For the coframe
$E^{\underline t}=\sqrt f\,dt/u$, $E^{\underline i}=dx^i/u$,
$E^{\underline u}=du/(u\sqrt f)$, its components are
\begin{equation}
\begin{aligned}
\omega_t&=\left(\frac f{2u}-\frac{f'}4\right)
(\rho_0\otimes\Gamma^{\underline t}\Gamma^{\underline u}),\\
\omega_i&=-\frac{\sqrt f}{2u}
(\rho_0\otimes\Gamma^{\underline i}\Gamma^{\underline u}),
\qquad \omega_u=0 .
\end{aligned}
\label{eq:untilted-spin-connection}
\end{equation}
Its contraction with the kinetic matrices is
$(uf'/(4\sqrt f)-2\sqrt f)(\rho_z\otimes\Gamma^{\underline u})$.

Summing over both tangent indices, the fermion coupling to the two-form is
\begin{equation}
S_{\mathcal B}=\frac{ig_B}{2}\int d^5x\sqrt{-g}\,
\mathcal B_{\underline{AB}}\,
\bar\Psi(\rho_y\otimes\Gamma^{\underline{AB}})\Psi .
\label{eq:explicit-covariant-tensor-action}
\end{equation}
With the reflection signs of
Eqs.~\eqref{eq:bulk-parity-gamma-action-new} and
\eqref{eq:bulk-time-gamma-action},
the two-form of intrinsic inversion parity $-1$ transforms as
$\mathcal B_{\underline{AB}}\mapsto-p_Ap_B\mathcal B_{\underline{AB}}$
under $\cP$ and as
$\mathcal B_{\underline{AB}}\mapsto t_At_B\mathcal B_{\underline{AB}}$
under $\cT$.

The flavor matrix commutes with every Lorentz generator. Since both
$\mathcal B_{\underline{AB}}$ and $\Gamma^{\underline{AB}}$ are antisymmetric,
the $xy$ and $yx$ terms add to give $ig_B$ in Eq.~\eqref{eq:P-completed-order-action}.

To specify the material directions in the derivative coupling, we use
five prescribed scalar coordinates $(X^0,X^1,X^2,X^3,X^{\rm rad})$
with linearly independent differentials. We identify $1,2,3$ with $x,y,z$.
The spatial vectors $\xi_i$ of the dual basis and their inverse norms
$n_i$ satisfy
\begin{equation}
dX^0(\xi_i)=dX^{\rm rad}(\xi_i)=0,\qquad dX^j(\xi_i)=\delta_i^j,
\qquad n_i=[g(\xi_i,\xi_i)]^{-1/2}.
\label{eq:material-translation-definition}
\end{equation}
There is no sum on $i$ in the definition of $n_i$.
On the homogeneous background the coordinates are $(t,x,y,z,u)$, so
$\xi_i=\partial_i$ and $n_i=u$.

The spinorial Lie derivative along a Killing vector is
\begin{equation}
\mathcal L_\xi^K\Psi=\xi^M\nabla_M\Psi
+\frac14(\nabla_{\underline A}\xi_{\underline B})
(\rho_0\otimes\Gamma^{\underline{AB}})\Psi .
\label{eq:explicit-kosmann-completion}
\end{equation}
The tangent indices in the last term are summed over both orderings.
For $\xi_i=\partial_i$ on this coframe the second term is
$\sqrt f(\rho_0\otimes\Gamma^{\underline i}\Gamma^{\underline u})\Psi/(2u)
=-\omega_i\Psi$. It cancels the spin connection, giving
$\mathcal L_i^K\Psi=\partial_i\Psi$. The correction acts on the
adjoint from the right with the opposite sign, so the same cancellation
holds for $\bar\Psi$.

\section{Green-function winding}
\label{app:green-topology}

\subsection{Matsubara Green function}
\label{app:frequency-topology}

At zero temperature the Matsubara frequency $\nu$ is continuous.
The Euclidean Green function follows from the retarded solution,
\begin{equation}
G_E(\mathbf k,i\nu)=
\begin{cases}
G^R(\mathbf k,i\nu),&\nu>0,\\
\bigl[G^R(\mathbf k,-i\nu)\bigr]^\dagger,&\nu<0 .
\end{cases}
\label{eq:explicit-matsubara-continuation}
\end{equation}
For the two Weyl models of Sec.~\ref{sec:untilted-models} at $m_\psi=0$, the branch fixed by
regularity in Eq.~\eqref{eq:common-untilted-green} gives
\begin{equation}
G_E(\mathbf k,i\nu)
=-(i\nu\mathbf1_4+H_X)
\bigl(\nu^2\mathbf1_4+H_X^2\bigr)^{-1/2} .
\label{eq:full-euclidean-positive-dressing}
\end{equation}
This matrix is unitary wherever the inverse exists, including
$\nu=0$ away from the nodes.

The three-form in Eq.~\eqref{eq:green-three-form-definition} is closed
where $G_E$ is smooth and invertible. For a smooth deformation
$G_{E,t}$ through invertible matrices,
\begin{equation}
\partial_t\operatorname{Tr}[(G_{E,t}^{-1}\mathrm dG_{E,t})^3]
=3\,\mathrm d\operatorname{Tr}\!\left[
(G_{E,t}^{-1}\partial_tG_{E,t})(G_{E,t}^{-1}\mathrm dG_{E,t})^2\right].
\label{eq:winding-deformation-invariance}
\end{equation}
Integration over a closed $\Sigma^3$ gives $\partial_t N_3=0$.
For a moving node, we take $\partial_t$ at fixed $\nu$ and
$\mathbf q=\mathbf k-\mathbf K(t)$.

\subsection{Winding and Berry flux}
\label{app:node-winding}

Let $B^3$ be a momentum ball containing only the node $\mathbf K$
and $S^2=\partial B^3$. Evaluate $N_3$ on the boundary of
$[-\Lambda,\Lambda]\times B^3$. On the caps $\nu=\pm\Lambda$,
Eq.~\eqref{eq:full-euclidean-positive-dressing} gives
$G_E\to\mp i\mathbf1_4$ and $\partial_{k_i}G_E\to0$ uniformly as
$\Lambda\to\infty$, so both cap integrals vanish.
The orientation $\mathrm d\nu\wedge\mathrm d^3k$ induces
$-\mathrm d\nu\wedge\mathrm dS$ on the side, giving the minus sign in
Eq.~\eqref{eq:full-frequency-curvature}.

To retain all three momentum derivatives, work on a compact shell
around $S^2$ where $H_X$ is gapped. In both factors of
Eq.~\eqref{eq:full-euclidean-positive-dressing}, replace $H_X$ by
\begin{equation}
H_t=(1-t)H_X+t E_* H_{\rm top},\qquad 0\leq t\leq1,\quad E_*>0 .
\label{eq:green-flattening}
\end{equation}
Since $H_{\rm top}=\sgn H_X$, the gap stays open. For this deformation
$G_{E,t}^{-1}\partial_tG_{E,t}$ and $G_{E,t}^{-1}\partial_\nu G_{E,t}$
commute as functions of $H_X$. By cyclicity, the two-form on the right
of Eq.~\eqref{eq:winding-deformation-invariance} has no $\mathrm d\nu$
component. The variation of the frequency integrand is thus a total
$\nu$ derivative. Since $H_t$ and its derivatives are bounded on
the shell, the momentum and $t$ derivatives of $G_{E,t}$ vanish
uniformly as $|\nu|\to\infty$. The frequency integral
is therefore unchanged at each momentum.

At $t=1$, set $\nu=E_*\cot\theta$, so $\theta$ runs from $0$ to $\pi$
in the boundary orientation. Substituting
$iG_{E,1}=\cos\theta\,\mathbf1_4-i\sin\theta\,H_{\rm top}$ and
$H_{\rm top}=\mathbf1_4-2P_{\rm occ}$ gives
\begin{equation}
\begin{aligned}
\operatorname{Tr}\!\left[(G_{E,1}^{-1}\mathrm dG_{E,1})^3\right]
&=-24i\sin^2\theta\,\mathrm d\theta\wedge
\operatorname{Tr}\!\left[P_{\rm occ}(\mathrm dP_{\rm occ})^2\right]\\
&=24\sin^2\theta\,\mathrm d\theta\wedge
\bigl(\boldsymbol\Omega^{\rm occ}\cdot\mathrm d\mathbf S\bigr).
\end{aligned}
\label{eq:full-green-three-form}
\end{equation}
The integral $\int_0^\pi\sin^2\theta\,\mathrm d\theta=\pi/2$
leaves $\boldsymbol\Omega^{\rm occ}\cdot\mathrm d\mathbf S/(2\pi)$
after division by $24\pi^2$. The side orientation and the three cyclic terms in the trace give
the coefficient $-1/(4\pi)$ in Eq.~\eqref{eq:full-frequency-curvature}.

For the T- and P-breaking models, respectively, the local rotations
$U$ from fixed bases to the sector bases of
Eqs.~\eqref{eq:T-cm-exact-coefficients} and~\eqref{eq:P-cm-exact-coefficients}
are
\begin{equation*}
\exp\!\left[-\tfrac i2\arg(k_x+iM)\,\rho_y\otimes\sigma_x\right],
\qquad
\exp\!\left[-\tfrac i2\arg(k_x+ik_y)\,\rho_0\otimes\sigma_z\right].
\end{equation*}
The generators anticommute with the respective fixed sector operators
$\rho_z\otimes\sigma_0$ and $\rho_x\otimes\sigma_y$. Thus each rotation
contributes only off-diagonal sector blocks to $U^\dagger\mathrm dU$.
The occupied Berry curvature is the sum of the two lower-band curvatures,
\begin{equation*}
\Omega_i^{\rm occ}
=-\frac12\sum_{\tau=\pm1}
\frac{\mathbf d_\tau\cdot
(\partial_j\mathbf d_\tau\times\partial_\ell\mathbf d_\tau)}
{|\mathbf d_\tau|^3},
\qquad (i,j,\ell)\ \text{cyclic}.
\end{equation*}
This yields Eqs.~\eqref{eq:T-occupied-curvature}
and~\eqref{eq:P-occupied-curvature}. Where a rotation is undefined,
the full projector fixes the limit.

\subsection{Type-I tilt}
\label{app:deformation-invariance}

For the Weyl pair and quartet of Secs.~\ref{subsec:T-topology-new-v2}
and~\ref{subsec:P-topology-new-v5}, vary $\zeta$ continuously from zero
within $|\zeta|<1$, keeping the prescribed axes and
$\boldsymbol\zeta_{-\mathbf K}=-\boldsymbol\zeta_{\mathbf K}$.
In each sector $\tau$, the shift $a$ and energy $b$ in
Eq.~\eqref{eq:tilt-sector-sign-data} satisfy $|a|\leq|\zeta|b$.
Thus for $(\nu,b)\ne(0,0)$,
\begin{equation}
\operatorname{Re}\!\left[b^2-(i\nu+a)^2\right]
=\nu^2+b^2-a^2\geq\nu^2+(1-\zeta^2)b^2>0 .
\label{eq:T-completed-topology-bound}
\end{equation}
At $(0,\mathbf K)$ the noncrossing sector has squared radial decay
rate $4B_x^2(1-\zeta^2)$ or $4B_{xy}^2(1-\zeta^2)$, respectively,
by Eq.~\eqref{eq:berry-tilt-positive-roots}. It extends smoothly through
the node and has zero local winding. In the crossing sector $b$ vanishes
only at the isolated nodes. On a sufficiently small enclosing $\Sigma^3$,
the bound is therefore uniform along the path to any fixed type-I endpoint.

The orthogonal sectors in Eq.~\eqref{eq:common-tilted-sector-green}
have Hermitian spatial blocks, so $G_E$ is normal. Its eigenvalues
and their smaller modulus in each sector are
\begin{align}
g_{\tau,\pm}&=-\frac{i\nu+a\pm b}{\sqrt{b^2-(i\nu+a)^2}},
\qquad g_{\tau,+}g_{\tau,-}=-1 ,
\label{eq:paired-green-channel-lemma}\\
\min_\pm|g_{\tau,\pm}|
&=\left[\frac{\nu^2+(b-|a|)^2}{\nu^2+(b+|a|)^2}\right]^{1/4}.
\label{eq:paired-green-channel-moduli}
\end{align}
The root has positive real part by Eq.~\eqref{eq:T-completed-topology-bound}.
For $b>0$ the minimum occurs at $\nu=0$. For $b=0$ and $\nu\ne0$
both moduli are one. Since the singular values are the eigenvalue moduli,
\begin{equation}
\sigma_{\min}(G_E)=\min_{\tau,\pm}|g_{\tau,\pm}|
\geq\sqrt{\frac{1-|\zeta|}{1+|\zeta|}},
\qquad |\zeta|<1 .
\label{eq:completed-green-singular-value-bound}
\end{equation}
Reciprocal pairing gives $\|G_E\|=1/\sigma_{\min}(G_E)$.
Both bounds extend by continuity wherever the sector basis is singular
but the full Green function is regular.

\section{Tilted Weyl models}
\label{app:tilted-model-details}

\subsection{Effective vielbeins near Weyl nodes}
\label{app:local-boundary-controls}

For each symmetry pair we use the signed polar decomposition
$V_\pm=\chi_\pm S O_\pm$ with $S$ from
Section~\ref{subsec:weyl-tilting-new} and $O_\pm\in SO(3)$.
A proper rotation of the Pauli basis takes the spatial block in
Eq.~\eqref{eq:tilted-boundary-vielbein-new} to
$O_\pm V_\pm^{\mathsf T}=\chi_\pm S$ and leaves the time coefficient
$\mathbf1_2$ unchanged. Since $\det O_\pm=1$, the rotated block
retains the signed determinant $\det V_\pm=\chi_\pm\det S$.
After factoring out $\chi_\pm$, we decompose the inverse vielbeins
$e_\pm$ into their even and odd parts under exchange of the nodes,
\begin{equation}
e=\operatorname{diag}(1,S),\qquad
e^{(5)}=\begin{pmatrix}0&\boldsymbol\zeta_{\mathbf K}^{\mathsf T}\\0&0\end{pmatrix},
\qquad e_\pm=e\pm e^{(5)}.
\label{eq:boundary-vector-axial-vielbein-new}
\end{equation}
The signs $+$ and $-$ label the nodes at $\mathbf K$ and $-\mathbf K$,
respectively. Both inverse vielbeins
have determinant $\det e_\pm=\det S=|\det V_\pm|$. The chirality
enters the Weyl equations through the Pauli term,
\begin{equation}
\left[\left(-\omega+\omega_{\star,\pm}
+\boldsymbol\zeta_{\pm\mathbf K}\cdot\mathbf q\right)\mathbf1_2
+\chi_\pm(S\mathbf q)\cdot\boldsymbol\sigma\right]\psi_\pm=0 .
\label{eq:positive-frame-weyl-operator}
\end{equation}
The Pauli matrices act on the local crossing doublet. At a given node,
factoring out $\chi_\pm$ leaves the characteristic metric unchanged
because the tilt row is unchanged and $(\chi_\pm S)^{\mathsf T}(\chi_\pm S)=S^2$.
For the quartet this construction applies separately to each
time-reversed pair.

\subsection{T-breaking model}
\label{app:tilted-action}

The axial source contracted with the tilted inverse vielbein in
Eq.~\eqref{eq:T-axial-yukawa-same-frame} and the compensating tensor
term in Eq.~\eqref{eq:global-tilted-action} admit a covariant
description on the common pure-AdS geometry. We denote the two
additional terms without derivatives in the Dirac operator by
$\Delta\mathcal V_T$. Their contribution to the action is
$-\int d^5x\sqrt{-g}\,\bar\Psi\Delta\mathcal V_T\Psi$.
In pure AdS the prescribed time direction $u\partial_t$ and axial
direction $N=u\partial_x$ are orthogonal unit vectors. The metric
dual of $u\partial_t$ is $u g_{Mt}\,dx^M=-dt/u$.
The direction $N$ transforms as a vector under proper local Lorentz
transformations and has axial parity under boundary inversion.
It is distinct from the polar translation $\xi_x=\partial_x$
used in $\mathcal L_x^K$. The scalar amplitude is the original
$g_M\Phi=Mu$. Since $B_M$ is axial, the contraction
$B_MN^M=uB_x$ is parity even.

The flavor matrix $\rho_y\otimes\mathbf1_4$ commutes with the common
Lorentz generators. Contracting the antisymmetric Clifford matrix
with the time direction $u\partial_t$ and the axial direction $N$ gives
\begin{align}
\Delta\mathcal V_T={}&
i\zeta g_M\Phi\,E_{\underline A}{}^M E_{\underline B}{}^N
u g_{Mt} N_N
(\rho_y\otimes\Gamma^{\underline{AB}})\nonumber\\
&+\zeta(B_MN^M)u E_{\underline A}{}^N g_{Nt}
(\rho_z\otimes\Gamma^{\underline A}).
\label{eq:T-tilt-covariant-yukawa}
\end{align}
The contraction transforms by spin conjugation under a local Lorentz
transformation. In the static orthonormal frame $uE_{\underline t}{}^M g_{Mt}=-1$
and $E_{\underline x}{}^M N_M=1$, so
\begin{equation}
\Delta\mathcal V_T=-\zeta u
\left[iM\rho_y\otimes\Gamma^{\underline{tx}}
+B_x\rho_z\otimes\Gamma^{\underline t}\right].
\label{eq:T-tilt-component-yukawa}
\end{equation}
The matrix multiplying $uM$ in the sum of the scalar
vertex and the compensating term satisfies
$[\rho_x\otimes\mathbf1_4-i\zeta\rho_y\otimes
\Gamma^{\underline{tx}}]^2=(1-\zeta^2)\mathbf1_8$.
A spinor similarity transformation preserves the square of the scalar
vertex and thus cannot generate this combination for $\zeta\ne0$.

In pure AdS the matrix $u^2E_{\underline A}{}^M g_{Mt}
(\rho_0\otimes\Gamma^{\underline A})$ in the spatial derivative term
reduces to $-u\rho_0\otimes\Gamma^{\underline t}$.
By Eq.~\eqref{eq:explicit-kosmann-completion},
$\mathcal L_x^K=\partial_x$ on this coframe. Symmetrizing the
derivative in the action gives the first added term in
Eq.~\eqref{eq:global-tilted-action}.

For the bulk inversion $U_P^{\rm bulk}=-\rho_x\otimes\Gamma^{\underline{ut}}$,
both terms in Eq.~\eqref{eq:T-tilt-component-yukawa} are even.
The time direction $u\partial_t$ and the scalar contraction $B_MN^M$
are even. In the compensating tensor term the flavor matrix
$\rho_y\otimes\mathbf1_4$ and the Clifford matrix
$\rho_0\otimes\Gamma^{\underline{tx}}$ are both odd.
In the kinetic tilt, $\rho_0\otimes\Gamma^{\underline t}$ and
$\mathcal L_x^K$ are likewise both odd. The added terms therefore
preserve inversion on this background. The boundary matrix
$\rho_x\otimes\sigma_x$ in the compensating term is odd under time
reversal, as is the kinetic tilt.

Multiplying either new algebraic vertex by the Dirac-adjoint matrix
$\rho_z\otimes\Gamma^{\underline t}$ gives a Hermitian matrix.
No added term contains a time or radial derivative. The radial
normal, UV boundary term and source projector consequently remain
those of Section~3. The algebraic vertices are $O(u)$, so the
$m_\psi=0$ source and response powers are unchanged as well.
After $\Psi=u^2\phi$, the Fourier-space equation is
\begin{align}
\partial_u\phi=(\rho_z\otimes\Gamma^{\underline u})
\Bigl[&i\omega_+(\rho_z\otimes\Gamma^{\underline t})
-ik_i(\rho_z\otimes\Gamma^{\underline i})+i\mathcal V_T/u\nonumber\\
&+i\zeta k_x(\rho_0\otimes\Gamma^{\underline t})
-i\zeta\{iM\rho_y\otimes\Gamma^{\underline{tx}}
+B_x\rho_z\otimes\Gamma^{\underline t}\}\Bigr]\phi .
\label{eq:T-tilt-full-bulk-equation}
\end{align}
Here $\mathcal V_T$ is given by Eq.~\eqref{eq:T-action-vertex-s4}.
With the parameters in Eq.~\eqref{eq:bulk-comparison-parameter-dictionary},
the projected radial equations are
\begin{align}
\partial_uJ_T&=\Bigl[H_T-\omega_+\mathbf1_4
-\zeta(k_x\rho_z\otimes\sigma_0+M\rho_x\otimes\sigma_x
-B_x\mathbf1_4)\Bigr]R_T,\nonumber\\
\partial_uR_T&=\Bigl[H_T+\omega_+\mathbf1_4
+\zeta(k_x\rho_z\otimes\sigma_0+M\rho_x\otimes\sigma_x
-B_x\mathbf1_4)\Bigr]J_T .
\label{eq:global-tilted-T-radial-flow}
\end{align}

The sector projectors commute with both coefficient matrices in
Eq.~\eqref{eq:global-tilted-T-radial-flow}. For $\eta>0$, regularity
selects the roots with positive real part in
Eq.~\eqref{eq:T-physical-zeta-decay}, giving the retarded Green matrix
in Eq.~\eqref{eq:global-tilted-Green}.
As $(M,k_x)\to(0,0)$, the two matrix fractions in
Eq.~\eqref{eq:global-tilted-Green} approach the same limit.
Their numerators coincide in the limit, and both squared denominators
tend to $k_y^2+k_z^2+B_x^2-(\omega_+-\zeta B_x)^2$, which is nonzero
for fixed $\eta>0$. The projectors are bounded and sum to $\mathbf1_4$,
so the full Green matrix has a unique limit even though the individual
projectors are undefined at $M=k_x=0$.

In each conserved sector $\tau$, the T-breaking row of
Eq.~\eqref{eq:tilt-sector-sign-data} gives the real frequency shift $a$
and spatial eigenvalues $\pm b$. The corresponding Green-function
eigenvalues are
\begin{equation*}
-\frac{\omega_++a\pm b}{\sqrt{b^2-(\omega_++a)^2}} .
\end{equation*}
Both signs occur in each sector. Since $\operatorname{Im}(\omega_++a)=\eta>0$,
the root with positive real part gives nonnegative spectral weight in each channel.

To isolate the effect of the compensating term, omit only
$\mp\zeta M\rho_x\otimes\sigma_x$ in
Eq.~\eqref{eq:global-tilted-T-radial-flow} and retain the temporal
contribution from $B_x$.
On the $k_x$ axis in the limit $\omega_+\to0$, the two radial
coefficients in the eigenspace of $\sigma_x$ with eigenvalue
$s_x=\pm1$ are $(s_x\mp\zeta)(k_x\rho_z-B_x\rho_0)+M\rho_x$.
At the original nodes, $k_x^2=B_x^2-M^2>0$, their determinants are
$M^2[(s_x\mp\zeta)^2-1]$. The product of the two
coefficients governs $\partial_u^2 J_T$ and has determinant
$M^4\zeta^2(\zeta^2-4)<0$ for $M\ne0$ and $0<|\zeta|<1$.
The two squared radial exponents thus have opposite signs. At the
original node momenta and zero frequency, neither exponent vanishes
and one mode is oscillatory. This calculation does not locate a new
crossing.

For comparison, omit $-\zeta m_T\rho_x\otimes\sigma_x$ in
Eq.~\eqref{eq:T-global-linear-tilt-new} while retaining $+\zeta b_T\mathbf1_4$.
For $b_T>|m_T|>0$ and $0<|\zeta|<1$, the two comparison bands that
cross on the $k_x$ axis have energies
$b_T(\zeta-s_x)+s_x\sqrt{m_T^2+(1-s_x\zeta)^2k_x^2}$, $s_x=\pm1$.
Equating them gives
\begin{equation*}
(b_T^2-k_x^2)(b_T^2-\zeta^2k_x^2)=b_T^2m_T^2,\qquad
\omega_\star=\zeta\,\frac{b_T^2-k_x^2}{b_T}.
\end{equation*}
Only the smaller root in $k_x^2$ satisfies the original crossing
condition for the two middle bands. This root is continuously connected
to the untilted pair and obeys
$0<k_x^2<b_T^2-m_T^2$. Both comparison crossings move toward the
origin and acquire the same nonzero energy.

\subsection{P-breaking model}
\label{app:P-pair-free-limit}

We write the spatial derivative terms in
Eq.~\eqref{eq:global-tilted-P-action} covariantly using the translation
vectors $\xi_i$ and their inverse norms $n_i$ from
Eq.~\eqref{eq:material-translation-definition}. The matrix coefficients
couple spin and flavor through the Clifford matrices and
$\rho_y\otimes\mathbf1_4$.
On the black brane the prescribed time direction $u\partial_t$ has
squared norm $-f$. Its metric dual is $u g_{Mt}\,dx^M=-(f/u)\,dt$.
In the static orthonormal frame the time component of this one-form is
$u E_{\underline t}{}^M g_{Mt}=-\sqrt f$, and the spatial components
of the translation one-forms are $(\xi_i)_{\underline j}=\delta_{ij}/u$.
The three contractions are
\begin{align}
-i n_xn_yE_{\underline A}{}^M E_{\underline B}{}^N
u g_{Mt}(\xi_y)_N
(\rho_y\otimes\Gamma^{\underline{AB}})
&=iu\sqrt f\,\rho_y\otimes\Gamma^{\underline{ty}},\nonumber\\
i n_xn_yE_{\underline A}{}^M E_{\underline B}{}^N
u g_{Mt}(\xi_x)_N
(\rho_y\otimes\Gamma^{\underline{AB}})
&=-iu\sqrt f\,\rho_y\otimes\Gamma^{\underline{tx}},\nonumber\\
\zeta g_B\mathcal B(n_x\xi_x,n_y\xi_y)
u E_{\underline A}{}^M g_{Mt}
(\rho_z\otimes\Gamma^{\underline A})
&=-\zeta u\sqrt f\,B_{xy}\rho_z\otimes\Gamma^{\underline t} .
\label{eq:P-tilt-material-contractions}
\end{align}
In the action of Eq.~\eqref{eq:complete-common-action}, the first two contractions
multiply $\overleftrightarrow{\mathcal L}{}^K_x$ and $\overleftrightarrow{\mathcal L}{}^K_y$,
respectively, with prefactor $-i\zeta/2$.
The third contraction already includes $\zeta$ and contributes to
$\mathcal V$. It therefore enters $S_{\rm int}$ with a minus sign,
as in Section~\ref{subsec:probe-action-data}.
At $f=1$ these terms reproduce Eq.~\eqref{eq:global-tilted-P-action}.
The two-form remains a neutral external field.

By Eq.~\eqref{eq:explicit-kosmann-completion}, the spinorial Lie
derivatives along $\xi_x$ and $\xi_y$ reduce to $\partial_x$ and
$\partial_y$ in the translation-invariant frame.
Since the coefficients depend only on $u$, their spatial derivatives
vanish when we integrate by parts in $x$ and $y$. The matrices
$(\rho_z\otimes\Gamma^{\underline t})(i\rho_y\otimes
\Gamma^{\underline{ti}})$ are Hermitian, as required by the
symmetrized derivative action. The coefficient of the time derivative
and the radial boundary variation are unchanged.
Under the time reversal of Eq.~\eqref{eq:TP-bulk-final-new},
$U_T^{\rm bulk}$ maps the complex conjugates of
$\rho_y\otimes\Gamma^{\underline{ti}}$ and
$\rho_z\otimes\Gamma^{\underline t}$ to the negatives of the original
matrices. The Dirac adjoint supplies a second minus sign, so all three
terms preserve time reversal.
As a spurion, the real tilt parameter $\zeta$ is odd under spatial
inversion and even under time reversal. At fixed nonzero $\zeta$ the
derivative interaction therefore breaks spatial inversion
$\cP_{\rm bulk}$ even when $B_{xy}=0$.

For $f=1$, variation and Fourier transformation give
\begin{align}
\partial_u\phi=(\rho_z\otimes\Gamma^{\underline u})
\Bigl[&i\omega_+(\rho_z\otimes\Gamma^{\underline t})
-ik_i(\rho_z\otimes\Gamma^{\underline i})+i\mathcal V_P/u\nonumber\\
&+\zeta\rho_y\otimes(k_x\Gamma^{\underline{ty}}
-k_y\Gamma^{\underline{tx}})
-i\zeta B_{xy}\rho_z\otimes\Gamma^{\underline t}\Bigr]\phi .
\label{eq:P-tilt-full-bulk-equation}
\end{align}
Here $\mathcal V_P$ is given by Eq.~\eqref{eq:P-action-vertex-s4}.
With the parameters in Eq.~\eqref{eq:bulk-comparison-parameter-dictionary},
the projected radial equations are
\begin{align}
\partial_uJ_P&=\Bigl[H_P-\omega_+\mathbf1_4
-\zeta\{\rho_x\otimes(k_x\sigma_y-k_y\sigma_x)
-B_{xy}\mathbf1_4\}\Bigr]R_P,\nonumber\\
\partial_uR_P&=\Bigl[H_P+\omega_+\mathbf1_4
+\zeta\{\rho_x\otimes(k_x\sigma_y-k_y\sigma_x)
-B_{xy}\mathbf1_4\}\Bigr]J_P .
\label{eq:global-tilted-P-radial}
\end{align}
For $k_\perp>0$, the projector representation follows
because $\rho_x\otimes(k_x\sigma_y-k_y\sigma_x)$ commutes with
the untilted spatial coefficient and squares to
$k_\perp^2\mathbf1_4$. At $k_\perp=0$,
\begin{equation}
G_P^R(k_z\hat{\mathbf z},\omega;\zeta)=
-\frac{(\omega_+-\zeta B_{xy})\mathbf1_4
+k_z\rho_z\otimes\sigma_z+B_{xy}\rho_y\otimes\sigma_z}
{\sqrt{k_z^2+B_{xy}^2-(\omega_+-\zeta B_{xy})^2}} .
\label{eq:P-tilt-axis-green}
\end{equation}
The root has positive real part. This full-matrix expression is regular
on the axis for $\eta>0$.

For $B_{xy}=M_{xy}=0$ and $k_\perp>0$, Eq.~\eqref{eq:tilt-sector-sign-data}
gives the massless Green function in sector $\tau$ with
$\omega_+\mapsto\omega_++\tau\zeta k_\perp$. The thresholds are
$\omega=-\tau\zeta k_\perp\pm|\mathbf k|$. Both shifts vanish as
$k_\perp\to0$.

\apptocmd{\thebibliography}{\setlength{\itemsep}{3pt plus 0.2ex minus 0.05ex}}{}{}
\FloatBarrier
\bibliographystyle{jhep}
\bibliography{references}
\end{document}